\pdfoutput=1
\documentclass[11pt,a4paper]{article}
\usepackage[margin=1in]{geometry}
\usepackage{amsmath,amssymb}
\usepackage{graphicx}
\usepackage{bm}
\usepackage{booktabs}
\usepackage{array}
\usepackage{tabularx}
\usepackage{placeins}
\usepackage[numbers,sort&compress]{natbib}
\usepackage[colorlinks=true,linkcolor=blue,citecolor=blue,urlcolor=blue]{hyperref}
\graphicspath{{figures/}}
\title{Flow4Spin: Primal--Dual \texorpdfstring{$\mathrm{SO}(3)$}{SO(3)}-Equivariant Riemannian Flow Matching and Exact Periodic Certification for Noncollinear and Frustrated Magnets}

\author{%
Shunbo Hu$^{1,\ast}$ and Tianhao Su$^{2,\ast}$\\[6pt]
\footnotesize $^{1}$Institute for the Conservation of Cultural Heritage,\\[-1pt]
\footnotesize School of Cultural Heritage and Information Management, Shanghai University, Shanghai 200444, China\\
\footnotesize $^{2}$Shanghai Xuanbo Technology Co., Ltd., Shanghai 200444, China\\[4pt]
\footnotesize $^{\ast}$Corresponding authors: \href{mailto:shunbohu@shu.edu.cn}{shunbohu@shu.edu.cn} (S.H.); \href{mailto:thsu0407@gmail.com}{thsu0407@gmail.com} (T.S.)%
}
\date{}

\begin{document}

\maketitle

\begin{abstract}
Predicting zero-temperature spin textures in frustrated interfaces, low-symmetry crystals, and patterned spintronic devices requires minimizing a bilinear spin-tensor Hamiltonian over $(S^2)^N$. Local Riemannian optimizers resolve bulk crystals accurately, yet competing exchange shells, quenched disorder, and inhomogeneous fields trap local updates on metastable plateaus. Simulated annealing can cross these barriers thermally, but sequential sweeps become prohibitively slow at mesoscopic scales, and existing solvers rarely combine rotational covariance with global optimality bounds. Here we introduce Flow4Spin, a primal--dual framework that couples $\mathrm{SO}(3)$-equivariant Riemannian flow matching on $(S^2)^N$ with an exact Bloch semidefinite lower bound over $\mathbb{Z}[i]$ on periodic supercells. By decoupling full-graph effective fields from sparse message passing, a single velocity network trained on small periodic lattices ($N \le 576$) transfers without retraining to disordered monolayers of up to $2.25\times 10^6$ spins. Across pinning-disordered films on a single GPU, geodesic transport escapes local-descent plateaus without lattice coloring, suppresses opposite-vorticity antiskyrmion jamming, and outpaces general sequential CPU simulated annealing by more than an order of magnitude at mesoscopic scales. Combined with local refinement, the solver writes defect-free skyrmion arrays under localized fields, outperforms local descent while certifying sub-percent bounds on periodic frustrated monolayers, and recovers the ground states across 15 first-principles crystal supercells, certifying vanishing optimality gaps on 14 of them.
\end{abstract}

\section{\label{sec:intro}Introduction}

Determining zero-temperature spin textures in chiral interfaces, frustrated crystals, and spintronic devices requires finding the global minimum of a spin-tensor Hamiltonian over $(S^2)^N$ \cite{dzyaloshinskii1958,moriya1960,kitaev2006,bogdanov1989,muhlbauer2009,romming2013,dupe2014,nagaosa2013}. Small unit cells and collinear magnets are straightforward to solve. By contrast, interfacial monolayers such as $\mathrm{Pd/Fe/Ir(111)}$ with competing $J_1$--$J_3$ exchange and Dzyaloshinskii--Moriya interaction (DMI) \cite{dupe2014,vonmalottki2017}, as well as aperiodic device geometries, span $N \sim 10^3$--$10^6$ coupled spins. At these scales, frustrated couplings, quenched disorder, and spatial confinement create exponentially many metastable basins.

Conventional solvers update spins through local moves. Representative approaches include simulated annealing Monte Carlo \cite{metropolis1953,kirkpatrick1983,buhrandt2013}, damped Landau--Lifshitz--Gilbert (LLG) precession \cite{landau1935,gilbert2004,skubic2008uppasd,evans2014vampire,muller2019}, and multi-start Riemannian descent using either two-point Barzilai--Borwein secant steps or limited-memory Broyden--Fletcher--Goldfarb--Shanno quasi-Newton updates \cite{barzilai1988,liu1989lbfgs,absil2008,wen2013}. Parallel Riemannian optimizers converge rapidly on periodic crystals and small supercells, but suffer kinetic arrest under multi-shell frustration, quenched disorder, or nonuniform fields. In frustrated chiral films, competing shells stabilize both skyrmions and opposite-vorticity antiskyrmions \cite{okubo2012prl,leonov2015natcommun,nagaosa2013,vonmalottki2017}, causing local nucleations to jam into metastable topological glasses under disorder \cite{reichhardt2015prl} that persist across random restarts. Sequential simulated annealing can escape these plateaus thermally, yet its runtime grows steeply with system size $N$.

Machine-learned spin potentials \cite{yu2024prb}, equivariant graph networks \cite{satorras2021,schutt2021,geiger2022}, variational neural spin samplers \cite{wu2019van}, and equivariant flow models \cite{li2020prx,klein2023equivariant} enable collective updates, yet two obstacles limit their application to quantum materials. First, magnetic-force-theorem exchange graphs from density-functional theory \cite{liechtenstein1987,he2021} routinely couple each spin to dozens or hundreds of neighbors. Passing vector messages across every bond exhausts memory and dilutes short-range correlations, whereas radial truncation or non-covariant layers violate $\mathrm{SO}(3)$ symmetry and distort the Hamiltonian. Second, both classical and neural optimizers yield only upper bounds. Existing Luttinger--Tisza analyses \cite{luttinger1946,lyons1960} and numerical semidefinite programming (SDP) relaxations \cite{goemans1995,briet2010,bandeira2016,wang2024prx} do not provide exact lower bounds for multi-sublattice exchange tensors under external fields, leaving global optimality on periodic spin Hamiltonians uncertified.

Here we present Flow4Spin, a primal--dual framework that overcomes local-descent plateaus without lattice coloring, accelerates mesoscopic relaxation on a single GPU relative to general sequential CPU annealing, and certifies global optimality on periodic crystals. On the primal leg, the model separates full-graph effective-field evaluation from sparse $\mathrm{SO}(3)$-equivariant flow matching \cite{lipman2023,albergo2023,liu2023} on Riemannian manifolds \cite{chen2024}. A deterministic geodesic ordinary differential equation (ODE) flow on $(S^2)^N$ transports uniform paramagnetic states into low-energy basins prior to local Riemannian refinement. On the dual leg, reciprocal-space Bloch block-diagonalization and division-free Bareiss elimination over $\mathbb{Z}[i]$ \cite{gershgorin1931,bareiss1968} establish exact lower bounds on periodic supercells. These bounds link the two legs directly: they audit the periodic reference states that supervise flow training while bounding optimality gaps on periodic frustrated monolayers and first-principles crystals, allowing a single pretrained network to transfer across mesoscopic disordered films, inhomogeneous fields, and crystal graphs.

\begin{figure}[!htb]
\centering
\includegraphics[width=\textwidth]{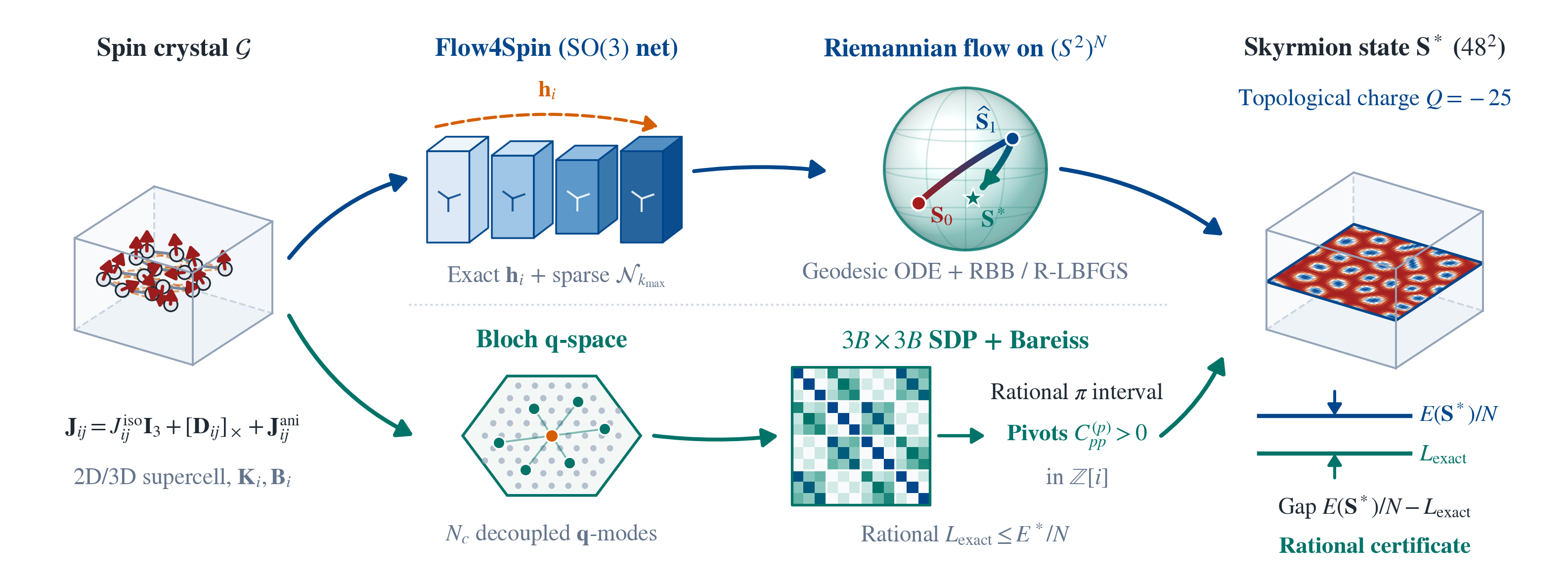}
\caption{\label{fig:overview}Primal--dual architecture of Flow4Spin. On a periodic spin graph $\mathcal{G}$ with $N_c$ unit cells and $B$ magnetic sublattices, the primal leg pairs full-graph effective fields $\mathbf{h}_i$ with sparse $\mathrm{SO}(3)$-equivariant message passing over $\mathcal{N}_{k_{\max}}$. Geodesic transport on $(S^2)^N$ followed by local Riemannian refinement yields an upper bound $E(\mathbf{S}^*)/N$. In parallel, the dual leg block-diagonalizes the periodic semidefinite relaxation in Bloch reciprocal space into $N_c$ decoupled $3B\times 3B$ Hermitian cones, where outward rational $\pi$ intervals and division-free Bareiss elimination over $\mathbb{Z}[i]$ certify an exact lower bound $L_{\mathrm{exact}} \le E^*/N$.}
\end{figure}

\section{\label{sec:methods}Methods}

\subsection{\label{sec:overview}Spin-Tensor Hamiltonian and Dual Certification}

The framework formulates zero-temperature magnetic structure prediction on the sphere product $\mathcal{M} = (S^2)^N$ by pairing neural geodesic transport with periodic lower-bound certification (Figure~\ref{fig:overview}). Consider $N = N_c B$ unit spins $\mathbf{S}_i \in S^2$ on an interaction graph $\mathcal{G} = (\mathcal{V}, \mathcal{E})$, where periodic supercells comprise $N_c = r_x r_y r_z$ unit cells and $B$ magnetic sublattices. We minimize the bilinear spin-tensor Hamiltonian
\begin{equation}
E(\mathbf{S}) = E_{\mathrm{offset}} + \sum_{(i,j)\in\mathcal{E}} \mathbf{S}_i^\top \mathbf{J}_{ij} \mathbf{S}_j - \sum_{i=1}^N \mathbf{S}_i^\top \mathbf{K}_i \mathbf{S}_i - \sum_{i=1}^N \mathbf{B}_i^\top \mathbf{S}_i,
\label{eq:hamiltonian}
\end{equation}
where $E_{\mathrm{offset}} \in \mathbb{R}$ is a constant energy offset and each undirected bond $(i,j)\in\mathcal{E}$ ($1\le i<j\le N$) carries a real coupling tensor $\mathbf{J}_{ij} \in \mathbb{R}^{3\times 3}$. Single-ion anisotropy is represented by a symmetric tensor $\mathbf{K}_i = \mathbf{K}_i^\top \in \mathbb{R}^{3\times 3}$ (which reduces to $K_{z,i}\hat{\mathbf{e}}_z\hat{\mathbf{e}}_z^\top$ in uniaxial magnets), and $\mathbf{B}_i\in\mathbb{R}^3$ denotes the local Zeeman field in energy units. Under global $\mathrm{SO}(3)$ rotations, each bond tensor decomposes into isotropic Heisenberg exchange, antisymmetric DMI, and symmetric traceless anisotropic exchange \cite{dzyaloshinskii1958,moriya1960,kitaev2006}:
\begin{equation}
\mathbf{J}_{ij} = J^{\mathrm{iso}}_{ij}\mathbf{I}_3 + [\mathbf{D}_{ij}]_\times + \mathbf{J}^{\mathrm{ani}}_{ij},
\label{eq:irreps}
\end{equation}
with $J^{\mathrm{iso}}_{ij} = \frac{1}{3}\operatorname{Tr}(\mathbf{J}_{ij})$, $([\mathbf{D}_{ij}]_\times)_{\alpha\beta} = \sum_{\gamma}\varepsilon_{\alpha\beta\gamma}D_{ij,\gamma}$ such that $\mathbf{S}_i^\top[\mathbf{D}_{ij}]_\times\mathbf{S}_j = \mathbf{D}_{ij}\cdot(\mathbf{S}_i\times\mathbf{S}_j)$, and $\mathbf{J}^{\mathrm{ani}}_{ij} = \frac{1}{2}(\mathbf{J}_{ij}+\mathbf{J}_{ij}^\top)-J^{\mathrm{iso}}_{ij}\mathbf{I}_3$. Integrating out nonmagnetic ligand or substrate orbitals via magnetic force theory \cite{liechtenstein1987,he2021} or Moriya symmetry reduction \cite{moriya1960} folds crystal geometry and spin--orbit coupling into $\mathbf{J}_{ij}$ and $\mathbf{K}_i$. Each graph node $i$ retains a one-to-one mapping to its magnetic Wyckoff coordinate for crystal reconstruction. Definitions of discrete observables (the Berg--L\"uscher topological charge $Q$, local charge density $\rho_Q(\mathbf{r})$, and static spin structure factor $\lvert S(\mathbf{q})\rvert^2$ \cite{berg1981,nagaosa2013,squires2012}) and the first-principles exchange export convention are provided in Supplementary Sec.~\ref{sec:s1}.

To keep local fields of order unity across diverse exchange scales and mean directed coordination numbers from $z=4$ to $\bar{d}>500$, each undirected bond is expanded into bidirectional neighborhoods $\mathcal{N}_{\mathrm{full}}(i)$ with $\mathbf{J}^{\mathrm{dir}}_{u\leftarrow v} = \mathbf{J}_{uv}$ and $\mathbf{J}^{\mathrm{dir}}_{v\leftarrow u} = \mathbf{J}_{uv}^\top$ ($u<v$). All couplings are normalized by the root-mean-square paramagnetic field scale $E_{\mathrm{scale}} = \big(\frac{1}{N}\sum_{i=1}^N \mathbb{E}_{\mathbf{S}\sim\operatorname{Unif}(S^2)^N}[\lVert\mathbf{h}^{\mathrm{raw}}_i(\mathbf{S})\rVert_2^2]\big)^{1/2}$ (closed form in Supplementary Sec.~\ref{sec:s2_1}). Introducing dimensionless parameters $(\tilde{\mathbf{J}}^{\mathrm{dir}}_{ij}, \tilde{\mathbf{K}}_i, \tilde{\mathbf{B}}_i) = (\mathbf{J}^{\mathrm{dir}}_{ij}, \mathbf{K}_i, \mathbf{B}_i)/E_{\mathrm{scale}}$ and $\tilde{E}(\mathbf{S}) = (E(\mathbf{S}) - E_{\mathrm{offset}})/E_{\mathrm{scale}}$ defines the full-graph effective field
\begin{equation}
\mathbf{h}_i(\mathbf{S}) = -\nabla_{\mathbf{S}_i}\tilde{E}(\mathbf{S}) = \tilde{\mathbf{B}}_i + 2\tilde{\mathbf{K}}_i \mathbf{S}_i - \sum_{j\in\mathcal{N}_{\mathrm{full}}(i)}\tilde{\mathbf{J}}^{\mathrm{dir}}_{ij}\mathbf{S}_j.
\label{eq:heff}
\end{equation}

Because Eq.~(\ref{eq:hamiltonian}) is nonconvex over $(S^2)^N$, any spin configuration $\mathbf{S}^*$ furnishes only an upper bound $E(\mathbf{S}^*)/N \ge E^*/N$. On periodic supercells, we pair this upper bound with a reciprocal-space Bloch semidefinite relaxation that incorporates sublattice-resolved trace multipliers and homogenized Zeeman terms \cite{goemans1995,briet2010,bandeira2016}. Solving the dual cutting-plane program \cite{helmberg2000} via dual-simplex linear programming \cite{huangfu2018} yields a numerical lower bound $L_{\mathrm{SDP}} \le E^*/N$ together with a single-$\mathbf{q}$ spiral projection from the softest Bloch eigenmode. Outward rational interval enclosures and division-free Bareiss elimination over $\mathbb{Z}[i]$ \cite{gershgorin1931,bareiss1968} then convert these multipliers into an exact rational lower bound $L_{\mathrm{exact}} \le E^*/N$ (Supplementary Sec.~\ref{sec:s3}).

\begin{figure}[!htb]
\centering
\includegraphics[width=\textwidth]{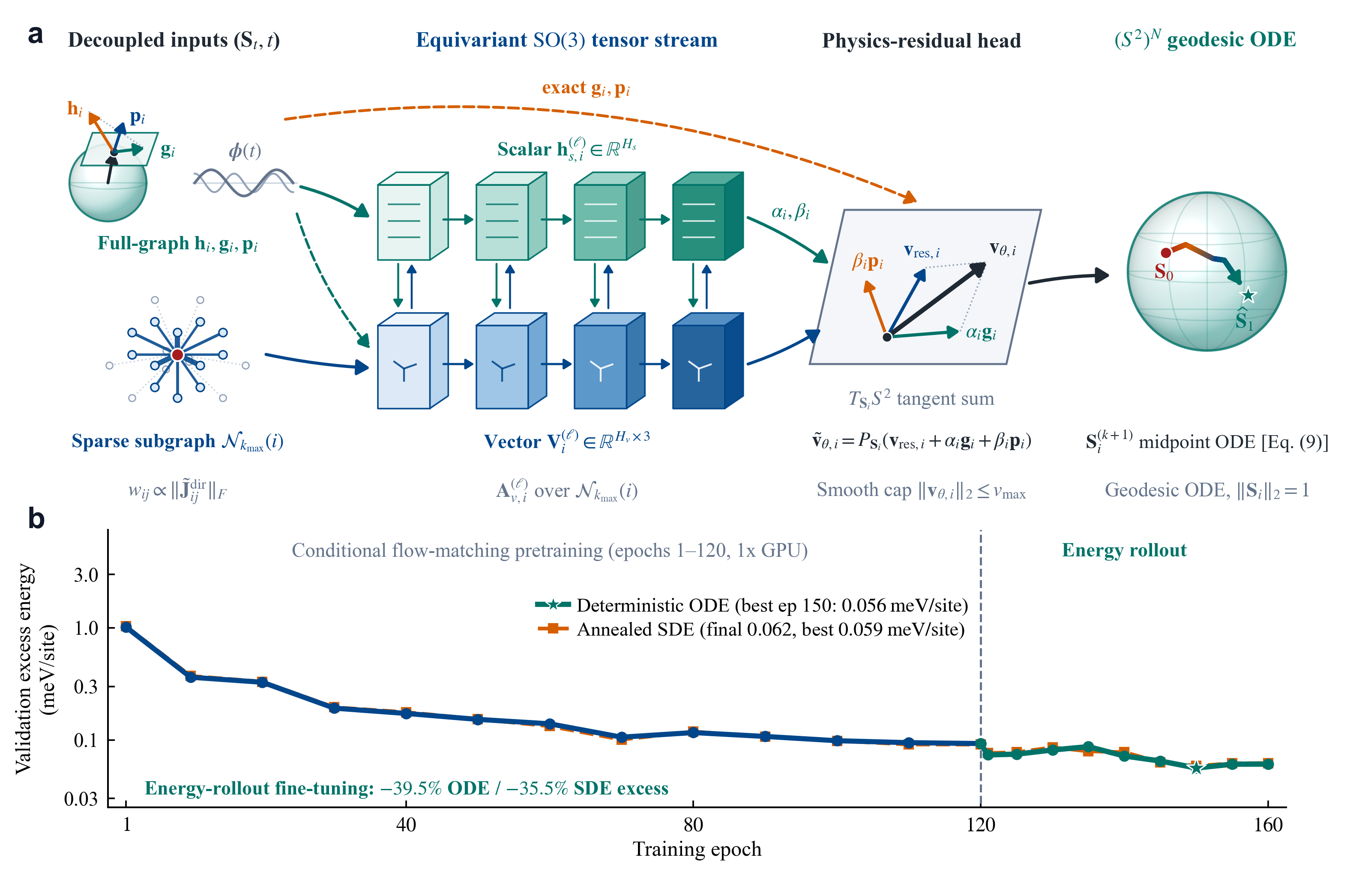}
\caption{\label{fig:arch}Equivariant velocity network and two-stage training dynamics. (a)~Dual-pathway velocity architecture: the physical pathway evaluates full-graph effective fields $\mathbf{h}_i$ over all bonds to construct orthogonal Gilbert damping ($\mathbf{g}_i$) and Larmor precession ($\mathbf{p}_i$) tangent vectors, while the sparse pathway applies $L$ $\mathrm{SO}(3)$-equivariant tensor layers over the top-$k_{\max}$ subgraph $\mathcal{N}_{k_{\max}}(i)$ to predict the residual $\mathbf{v}_{\mathrm{res},i}$ prior to radial velocity capping and geodesic midpoint integration. (b)~Validation excess-energy trajectory across conditional flow-matching pretraining and differentiable energy-rollout fine-tuning under deterministic geodesic ODE and annealed stochastic differential equation (SDE) integration.}
\end{figure}

\subsection{\label{sec:network}Riemannian Flow Matching and Equivariant Velocity Field}

Ground-state generation is modeled as probability transport on $\mathcal{M} = (S^2)^N$ \cite{absil2008,chen2024}. A learned tangent velocity field $\mathbf{v}_\theta(\mathbf{S}_t, t; \mathcal{G}) \in T_{\mathbf{S}_t}\mathcal{M}$ over $t \in [0, 1]$ evolves paramagnetic samples $\mathbf{S}_0 \sim p_0 = \operatorname{Unif}(S^2)^N$ toward aligned reference states $\tilde{\mathbf{S}}^{\mathrm{ref}}$. On periodic supercells, rotational and translational degeneracies between $\mathbf{S}_0$ and $\mathbf{S}^{\mathrm{ref}}$ are quotient-aligned prior to interpolation via global spin rotations and fast Fourier cross-correlation. Along each sitewise spherical geodesic, the interpolant $\mathbf{S}_{t,i}$ and target velocity $\mathbf{u}_{t,i}$ \cite{chen2024} take the form
\begin{equation}
\begin{aligned}
&\mathbf{S}_{t,i} = \exp_{\mathbf{S}_{0,i}}\!\big(t\log_{\mathbf{S}_{0,i}}(\tilde{\mathbf{S}}_i^{\mathrm{ref}})\big), \\
&\mathbf{u}_{t,i}(\mathbf{S}_t \mid \tilde{\mathbf{S}}^{\mathrm{ref}}) = \frac{\log_{\mathbf{S}_{t,i}}(\tilde{\mathbf{S}}_i^{\mathrm{ref}})}{1 - t},
\end{aligned}
\label{eq:cfm_vel}
\end{equation}
where each tangent space $T_{\mathbf{S}_i}S^2 = \{\mathbf{v}\in\mathbb{R}^3 : \mathbf{S}_i^\top\mathbf{v}=0\}$ carries the orthogonal projector $P_{\mathbf{S}_i}(\mathbf{x}) = \mathbf{x} - (\mathbf{S}_i^\top\mathbf{x})\mathbf{S}_i$. Network training combines conditional flow matching (CFM) with differentiable energy-rollout fine-tuning [Figure~\ref{fig:arch}(b)]:
\begin{equation}
\begin{aligned}
&\mathcal{L}_{\mathrm{CFM}}(\theta) = \mathbb{E}_{t,\mathbf{S}_0}\!\left[\frac{1}{3N}\sum_{i=1}^N \lVert\mathbf{v}_{\theta,i}(\mathbf{S}_t, t) - \mathbf{u}_{t,i}\rVert_2^2\right], \\
&\mathcal{L}_{\mathrm{rollout}}(\theta) = \frac{\mathbb{E}_{\mathbf{S}_0\sim p_0}\!\big[e(\widehat{\mathbf{S}}_1(\theta)) - e(\mathbf{S}^{\mathrm{ref}})\big]}{E_{\mathrm{scale}}} + \lambda_{\mathrm{CFM}}\,\mathcal{L}_{\mathrm{CFM}}(\theta),
\end{aligned}
\label{eq:loss}
\end{equation}
where $e(\mathbf{S}) \equiv E(\mathbf{S})/N$, $\widehat{\mathbf{S}}_1(\theta)$ is the terminal flow state, and $\lambda_{\mathrm{CFM}} > 0$ preserves geodesic transport regularity.

Because first-principles exchange graphs couple each spin to hundreds of neighbors, passing tensor messages over every bond is memory-prohibitive. We resolve this bottleneck through a dual-pathway architecture [Figure~\ref{fig:arch}(a)] that decouples full-graph field evaluation from sparse message passing.

In the full-graph pathway, evaluating Eq.~(\ref{eq:heff}) across all bonds yields two orthogonal tangent vectors in $T_{\mathbf{S}_i}S^2$:
\begin{equation}
\mathbf{g}_i(\mathbf{S}) = P_{\mathbf{S}_i}\!\big(\mathbf{h}_i(\mathbf{S})\big), \qquad
\mathbf{p}_i(\mathbf{S}) = \mathbf{S}_i \times \mathbf{h}_i(\mathbf{S}),
\label{eq:llg_basis}
\end{equation}
which represent Gilbert damping and Larmor precession \cite{landau1935,gilbert2004}. A bias-free linear layer maps the covariant triplet $[\mathbf{g}_i, \mathbf{p}_i, P_{\mathbf{S}_i}(\tilde{\mathbf{B}}_i)]$ into an equivariant vector stream $\mathbf{V}_i^{(0)}$. In parallel, $\mathrm{SO}(3)$-invariant contractions including $\operatorname{Tr}(\tilde{\mathbf{K}}_i)$, $\lVert\tilde{\mathbf{K}}_i\rVert_F$, and $\mathbf{S}_i^\top\tilde{\mathbf{K}}_i\mathbf{S}_i$ encode biaxial anisotropy without frame leakage; concatenated with a sinusoidal time embedding, they initialize an invariant scalar stream $\mathbf{h}_{s,i}^{(0)}$.

In the sparse pathway, $L$ equivariant interaction layers \cite{schutt2021} propagate multi-spin correlations over a directed subgraph $\mathcal{N}_{k_{\max}}(i) \subset \mathcal{N}_{\mathrm{full}}(i)$ retaining the $k_{\max}$ strongest incoming bonds ranked by $\lVert\mathbf{J}^{\mathrm{dir}}_{ij}\rVert_F$ (including symmetry-degenerate shell ties). At layer $\ell \in \{0,\dots,L-1\}$, incoming vector messages $\mathbf{A}_{v,i}^{(\ell)}$ are aggregated with coupling-proportional weights $w_{ij}$:
\begin{equation}
\begin{aligned}
&\mathbf{A}_{v,i}^{(\ell)} = \sum_{j\in\mathcal{N}_{k_{\max}}(i)} w_{ij}\Big[\mathbf{g}_{J,ij}^{(\ell)}\otimes(\tilde{\mathbf{J}}^{\mathrm{dir}}_{ij}\mathbf{S}_j) + \mathbf{g}_{V,ij}^{(\ell)}\odot\mathbf{V}_j^{(\ell)}\Big], \\
&w_{ij} = \frac{\lVert\tilde{\mathbf{J}}^{\mathrm{dir}}_{ij}\rVert_F}{\sum_{k\in\mathcal{N}_{k_{\max}}(i)}\lVert\tilde{\mathbf{J}}^{\mathrm{dir}}_{ik}\rVert_F},
\end{aligned}
\label{eq:message}
\end{equation}
where $\otimes$ denotes the outer product and $\odot$ scales each three-vector channel independently. The invariant edge gates $(\mathbf{g}_{J,ij}^{(\ell)}, \mathbf{g}_{V,ij}^{(\ell)})$ are generated from endpoint scalars and pairwise rotational invariants that separate signed symmetric exchange $\mathbf{S}_i^\top\tilde{\mathbf{J}}^{\mathrm{sym}}_{ij}\mathbf{S}_j$ from signed chiral DMI $\tilde{\mathbf{D}}_{ij}\cdot(\mathbf{S}_i\times\mathbf{S}_j)$. Because the message-passing degree remains bounded regardless of supercell volume or long-range coordination, activation memory scales linearly as $\mathcal{O}(k_{\max} N)$.

After $L$ layers, a physics-residual head combines the learned vector stream $\mathbf{V}_i^{(L)}$ (projected via bias-free weights $\mathbf{w}_{\mathrm{out}}$) with scalar-gated damping and precession, followed by radial saturation at $v_{\max}$:
\begin{equation}
\begin{aligned}
&\tilde{\mathbf{v}}_{\theta,i}(\mathbf{S}, t) = P_{\mathbf{S}_i}\!\Big(\big(\mathbf{V}_i^{(L)}\big)^\top\mathbf{w}_{\mathrm{out}} + \alpha_i(\mathbf{h}_{s,i}^{(L)})\,\mathbf{g}_i(\mathbf{S}) + \beta_i(\mathbf{h}_{s,i}^{(L)})\,\mathbf{p}_i(\mathbf{S})\Big), \\
&\mathbf{v}_{\theta,i}(\mathbf{S}, t) = v_{\max}\tanh\!\left(\frac{\lVert\tilde{\mathbf{v}}_{\theta,i}\rVert_2}{v_{\max}}\right)\frac{\tilde{\mathbf{v}}_{\theta,i}}{\lVert\tilde{\mathbf{v}}_{\theta,i}\rVert_2},
\end{aligned}
\label{eq:head}
\end{equation}
with $\alpha_i(\mathbf{h}_{s,i}^{(L)}) = \operatorname{softplus}(\cdot) > 0$ and $\beta_i(\mathbf{h}_{s,i}^{(L)}) \in \mathbb{R}$. When the learned tensor residual vanishes, Eq.~(\ref{eq:head}) reduces to damped-precessional LLG dynamics driven by the full-graph field; in frustrated or chiral magnets, the residual supplies cooperative forces across topological barriers.

\subsection{\label{sec:solver}Geodesic Transport and Local Riemannian Refinement}

At inference, the primal solver integrates $K$ paramagnetic initializations $\mathbf{S}^{(0)} = \mathbf{S}_0 \sim \operatorname{Unif}(S^2)^N$ in parallel over $K_{\mathrm{step}}$ uniform intervals $\Delta t = 1/K_{\mathrm{step}}$ ($t_k = k\Delta t$) via deterministic spherical midpoint integration \cite{absil2008,chen2024}:
\begin{equation}
\begin{aligned}
&\mathbf{S}_{\mathrm{mid},i}^{(k)} = \exp_{\mathbf{S}_i^{(k)}}\!\big(\tfrac{1}{2}\Delta t\,\mathbf{v}_{\theta,i}(\mathbf{S}^{(k)}, t_k)\big), \\
&\mathbf{S}_i^{(k+1)} = \exp_{\mathbf{S}_i^{(k)}}\!\Big(\Delta t\,P_{\mathbf{S}_i^{(k)}}\!\big(\mathbf{v}_{\theta,i}(\mathbf{S}_{\mathrm{mid}}^{(k)}, t_k+\tfrac{1}{2}\Delta t)\big)\Big).
\end{aligned}
\label{eq:sde}
\end{equation}
Ablations confirm that deterministic integration matches stochastic or field-guided samplers in final accuracy, indicating that $\mathbf{v}_\theta$ alone drives barrier crossing. Once geodesic transport places the terminal states $\widehat{\mathbf{S}}_1 = \mathbf{S}^{(K_{\mathrm{step}})}$ into low-energy basins, Riemannian optimization relaxes local angular residuals via either two-point secant retraction \cite{barzilai1988,wen2013} or limited-memory quasi-Newton descent \cite{liu1989lbfgs,absil2008} with Householder parallel transport and Armijo backtracking, and the lowest-energy trajectory is selected as $\mathbf{S}^*$. Throughout the text, Flow4Spin refers to this two-stage primal solver (using quasi-Newton refinement by default, or secant refinement in extended texture and scaling tests), whereas unrefined states $\widehat{\mathbf{S}}_1$ are referred to explicitly as geodesic transport; in figure legends and supplementary tables, unrefined 16-step transport is denoted Flow4Spin (16-step ODE) or $E_{\mathrm{Flow}}$, and the two-stage solver is denoted Flow4Spin + R-LBFGS or Flow4Spin + RBB. Layer equations, optimizer specifications, hardware environment, and ablation diagnostics are detailed in Supplementary Secs.~\ref{sec:s2} and \ref{sec:s7}.

\subsection{\label{sec:protocol}Training Dataset and Benchmark Protocol}

All benchmarks evaluate a single velocity network trained on 224 periodic Hamiltonians ($48 \le N \le 576$) spanning two-dimensional chiral square films, frustrated $J_1$--$J_3$ triangular monolayers with DMI, kagome antiferromagnets, and three-dimensional chiral cubic lattices. All neural training, geodesic flow inference, Riemannian manifold refinement, and lattice-colored parallel annealing controls run on a single NVIDIA RTX~4090~D GPU (24~GB VRAM), whereas general sequential simulated annealing baselines and Bloch--Bareiss lower-bound computations execute on the host CPU (with OpenMP parallelization of sequential annealing only across $K$ independent trajectories; Supplementary Sec.~\ref{sec:s2_3}). Every training reference state is generated by multi-solver optimization and audited against $\mathbb{Z}[i]$ Bareiss lower bounds (Supplementary Sec.~\ref{sec:s2_3} and Table~\ref{tab:s_curriculum}). Because the network parameterizes an intensive, translation- and $\mathrm{SO}(3)$-equivariant tangent operator anchored on the full-graph LLG residual [Eq.~(\ref{eq:head})], resampled paramagnetic initializations and global $\mathrm{SO}(3)$ rotations expose roughly $5\times 10^4$ local spin environments per epoch. Within the four-dimensional $J_1$-normalized triangular coupling domain, clean fcc-$\mathrm{Pd/Fe/Ir(111)}$ is excluded from the training set ($\ell_\infty$ separation $\ge 0.030$ from all training graphs; Supplementary Sec.~\ref{sec:s2_3}), with clean periodic benchmarks reported in Supplementary Sec.~\ref{sec:s5} and Table~\ref{tab:s_spirit}. Out-of-distribution generalization is evaluated along four axes: system size (exceeding training cells by up to $3.9\times 10^3$-fold), quenched disorder and site vacancies, inhomogeneous or tilted fields, and multi-sublattice first-principles crystals ($B \le 20$, $\bar{d} \le 539$). Across all comparisons, competing solvers start from identical paramagnetic draws at matched trajectory counts $K$ (or matched runtime budgets; Supplementary Secs.~\ref{sec:s4}--\ref{sec:s7}).

\section{\label{sec:results}Results and Discussion}

\subsection{\label{sec:frustrated}Frustrated Monolayers, Quenched Disorder, and Opposite-Vorticity Jamming}

\begin{figure}[!htb]
\centering
\includegraphics[width=\textwidth]{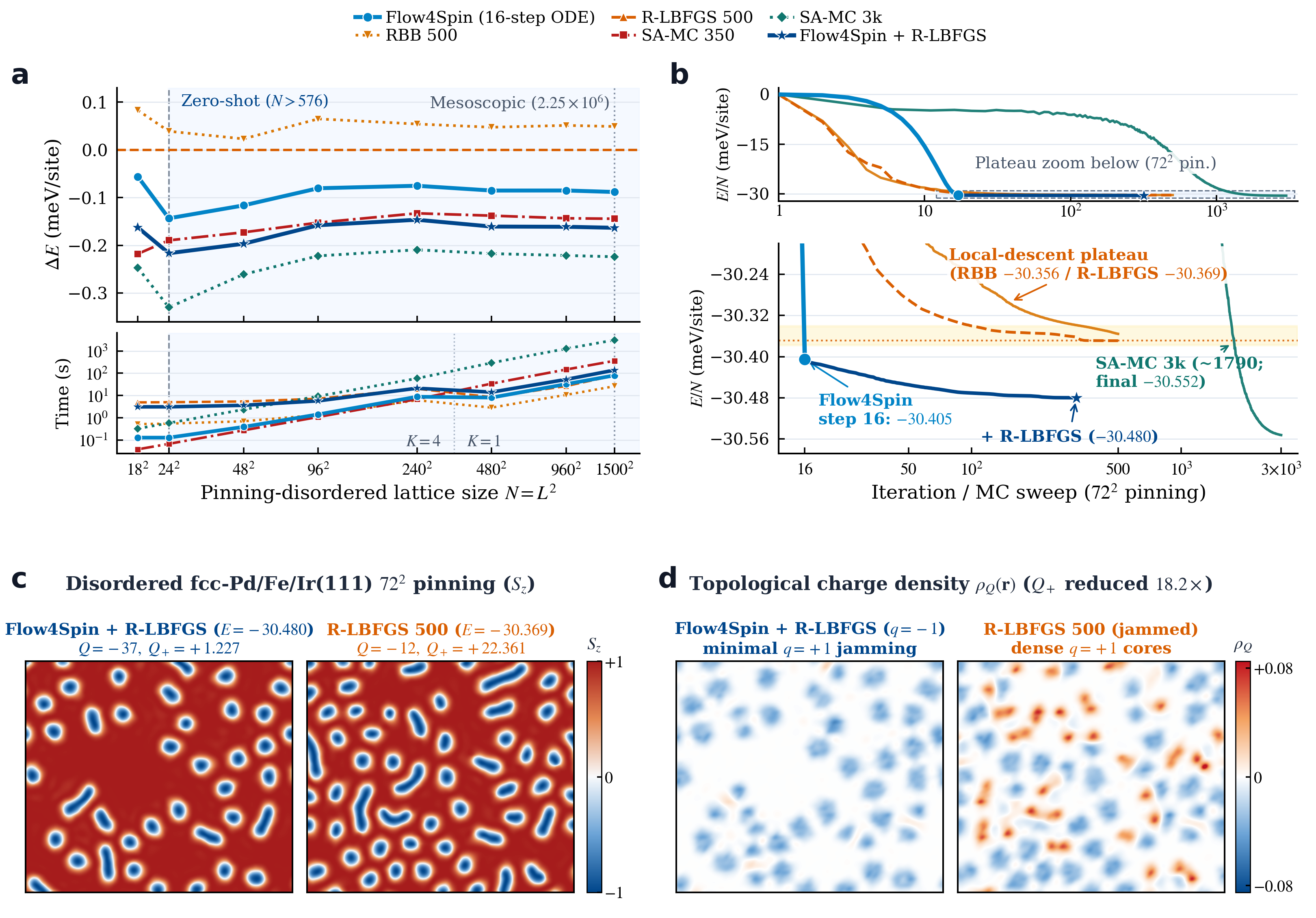}
\caption{\label{fig:frustrated}Microscopic-to-mesoscopic generalization across disordered $\mathrm{Pd/Fe/Ir(111)}$ monolayers. (a)~Scaling ladder on pinning-disordered lattices from $18^2$ to $1500^2$ comparing GPU-accelerated 16-step geodesic transport [Flow4Spin (16-step ODE)], 500-step secant and quasi-Newton descent (RBB~500 and R-LBFGS~500), sequential host-CPU simulated annealing at 350 and 3,000 sweeps (SA-MC~350 and SA-MC~3k, OpenMP-parallelized across $K$ trajectories), and the two-stage GPU solver (Flow4Spin + R-LBFGS). Top: mean energy relative to 500-step quasi-Newton descent. Bottom: wall-clock runtime on a logarithmic scale. (b)~Single-trajectory energy relaxation from a shared initialization $\mathbf{S}_0$ on pinning-disordered $72^2$ $\mathrm{Pd/Fe/Ir(111)}$ (top: full trajectory; bottom: magnified plateau window). (c)~Out-of-plane spin maps $S_z(\mathbf{r})$ in fcc(111) coordinates for the same $72^2$ trajectory comparing Flow4Spin and 500-step quasi-Newton descent. (d)~Corresponding Berg--L\"uscher topological charge density $\rho_Q(\mathbf{r})$, contrasting DMI-favored skyrmions ($q=-1$, blue) with opposite-vorticity antiskyrmion defects ($q=+1$, red).}
\end{figure}

We first test zero-shot transfer to the held-out multi-shell frustrated monolayer fcc-$\mathrm{Pd/Fe/Ir(111)}$ \cite{dupe2014,vonmalottki2017}, starting from clean periodic supercells where primal transport and dual certification act on the same Hamiltonian (Supplementary Sec.~\ref{sec:s5} and Table~\ref{tab:s_spirit}). Whereas Flow4Spin and runtime-matched quasi-Newton descent tie at $16^2$, size extrapolation opens a clear primal advantage alongside a tight exact lower bound: at $36^2$ ($N=1\,296$, $K=4$), $\mathbb{Z}[i]$ Bareiss elimination certifies $L_{\mathrm{exact}} = -30.748\ \mathrm{meV/site}$ (within $0.717\%$ of the primal minimum), while unrefined 16-step geodesic transport ($-30.493\ \mathrm{meV/site}$ best) and two-stage Flow4Spin ($-30.528\ \mathrm{meV/site}$ best, $-30.485\ \mathrm{meV/site}$ median) lower energy by $0.065$ and $0.100\ \mathrm{meV/site}$ in best energy (and $>0.21\ \mathrm{meV/site}$ in median) below runtime-matched $K=8$ quasi-Newton descent ($-30.428\ \mathrm{meV/site}$ best, $-30.244\ \mathrm{meV/site}$ median). Extrapolating to clean periodic $64^2$ ($N=4\,096$, $K=2$), the best-energy gain widens to $0.195\ \mathrm{meV/site}$ ($-30.470$ versus $-30.275\ \mathrm{meV/site}$).

Real interfacial films additionally exhibit quenched disorder that breaks translational symmetry and precludes Bloch diagonalization. We benchmark disordered fcc-$\mathrm{Pd/Fe/Ir(111)}$ supercells across a pinning-disordered scaling ladder spanning eight lattice sizes from $18^2$ ($N=324$) to $1500^2$ [$N=2.25\times 10^6$ spins, $2.025\times 10^7$ bonds; $K=4$ for $L \le 240$ and $K=1$ for $L \ge 480$; Figure~\ref{fig:frustrated}(a)], supplemented by multi-trajectory pinning runs at $48^2$ and $72^2$ and 10\% site-vacancy ensembles at $48^2$ ($K=8$, three realizations) and $96^2$ (Supplementary Sec.~\ref{sec:s4} and Table~\ref{tab:s_pdfeir_ladder}). GPU-accelerated geodesic transport (16 steps) and Flow4Spin (adding up to 300 quasi-Newton steps) are compared against GPU 500-step secant and quasi-Newton descent and sequential host-CPU simulated annealing with over-relaxation (350 and 3,000 sweeps). Across all ten pinning-disordered benchmarks, geodesic transport alone achieves lower mean energy than both local optimizers [Figure~\ref{fig:frustrated}(a), top]. At $1500^2$, geodesic transport reaches $-30.522\ \mathrm{meV/site}$, improving upon secant descent ($-30.385\ \mathrm{meV/site}$) by $0.137\ \mathrm{meV/site}$ and upon quasi-Newton descent ($-30.434\ \mathrm{meV/site}$) by $0.088\ \mathrm{meV/site}$, while local refinement lowers the Flow4Spin energy to $-30.597\ \mathrm{meV/site}$ (a $0.14$--$0.22\ \mathrm{meV/site}$ mean gain over 500-step quasi-Newton descent across all ten pinned lattices). Under 10\% site dilution at $48^2$, vacancies disrupt 18-neighbor coordination shells on $85\%$ of surviving sites and attenuate pairwise exchange frustration ($p^2 = 0.81$) more strongly than single-site Zeeman and anisotropy terms ($p = 0.90$), shifting the equilibrium texture toward sparse skyrmions in a polarized background; local refinement relaxes the $\sim 0.42\ \mathrm{meV/site}$ vacancy-edge strain of unrefined transport to reach statistical parity with 500-step quasi-Newton descent ($p = 0.078$--$0.383$, paired Wilcoxon test; Supplementary Table~\ref{tab:s_pdfeir_ladder}).

Relative to general sequential CPU simulated annealing, GPU geodesic transport scales favorably to mesoscopic sizes [Figure~\ref{fig:frustrated}(a), bottom; Supplementary Table~\ref{tab:s_pdfeir_ladder}]. As $N$ expands $977$-fold from $48^2$ to $1500^2$, cache spillover increases single-core per-trajectory CPU annealing time by $1.31\times 10^3$-fold. GPU parallel saturation simultaneously shifts geodesic transport from slightly slower than 4-thread CPU 350-sweep annealing at $48^2$ ($0.39$ versus $0.27\ \mathrm{s}$) to $4.2\times$--$4.5\times$ faster than single-core CPU 350-sweep annealing and $36\times$--$39\times$ faster than 3,000-sweep CPU annealing across $480^2$--$1500^2$ ($79.8\ \mathrm{s}$ versus $360.1\ \mathrm{s}$ and $3.08\times 10^3\ \mathrm{s}$ at $1500^2$). Including local GPU refinement, Flow4Spin ($137.9\ \mathrm{s}$ at $1500^2$) remains $2.4\times$--$2.8\times$ faster than sequential CPU 350-sweep annealing and $21\times$--$24\times$ faster than 3,000-sweep CPU annealing over $480^2$--$1500^2$, while 3,000-sweep CPU annealing lowers energy by an additional $\sim 0.06\ \mathrm{meV/site}$ across $480^2$--$1500^2$ ($-30.658\ \mathrm{meV/site}$ at $1500^2$, and $0.06$--$0.11\ \mathrm{meV/site}$ across all ten pinned lattices) at $21\times$--$24\times$ higher wall-clock cost ($>22\times$ at $1500^2$). Matched refinement and same-GPU parallel-annealing controls (Supplementary Table~\ref{tab:s_p002_parity}) clarify these hardware and post-processing trade-offs: appending GPU quasi-Newton refinement to 350-sweep sequential CPU annealing places its energy $0.006$--$0.053\ \mathrm{meV/site}$ below Flow4Spin across all nine measured pinned grids—and runs slightly faster up to $240^2$ where 4-thread CPU sweeps are inexpensive—while remaining $2.7\times$--$3.0\times$ slower across $480^2$--$960^2$ ($>407\ \mathrm{s}$ extrapolated at $1500^2$). Conversely, specialized nine-color GPU parallel annealing on three-shell triangular grids lags Flow4Spin in energy at 50 sweeps across all scales, matches or slightly improves upon its energy and overtakes its throughput for $L \ge 240$ at 350 sweeps with GPU refinement ($84.9\ \mathrm{s}$ at $1500^2$), and runs $1.9\times$--$3.2\times$ slower than Flow4Spin at $18^2$--$96^2$ while requiring a lattice-specific independent-set coloring inapplicable to general dense or multi-sublattice crystals.

To reveal why local descent stalls across every scale in Figure~\ref{fig:frustrated}(a), Figure~\ref{fig:frustrated}(b) tracks single-trajectory relaxation from a shared initialization $\mathbf{S}_0$ on pinning-disordered $72^2$ $\mathrm{Pd/Fe/Ir(111)}$. Both secant and quasi-Newton descent drop steeply over the first ten steps before freezing onto metastable plateaus at $-30.356$ and $-30.369\ \mathrm{meV/site}$, respectively, with the quasi-Newton trajectory drifting by only $1.7\times 10^{-4}\ \mathrm{meV/site}$ over its final 100 iterations. Geodesic transport crosses this plateau within 16 steps to $-30.405\ \mathrm{meV/site}$, and local refinement reaches $-30.480\ \mathrm{meV/site}$, whereas 3,000-sweep annealing requires roughly $1\,790$ sweeps merely to cross the local-descent plateau ($-30.369\ \mathrm{meV/site}$) and over $2\,000$ sweeps to match $-30.480\ \mathrm{meV/site}$ before cooling to $-30.552\ \mathrm{meV/site}$.

Out-of-plane spin maps $S_z(\mathbf{r})$ and Berg--L\"uscher charge densities $\rho_Q(\mathbf{r})$ for the same $72^2$ trajectory pinpoint the mechanism behind plateau escape [Figures~\ref{fig:frustrated}(c) and \ref{fig:frustrated}(d)]. Competing $J_1$--$J_3$ interactions locally stabilize both DMI-favored skyrmions ($q=-1$) and higher-energy opposite-vorticity antiskyrmions ($q=+1$) around pinning defects. Local gradient descent nucleates spin vortices independently across distant regions, locking the monolayer into a jammed glass with positive plaquette charge $Q_+ = +22.361$ at $72^2$ and $Q_+ = +8.235$ at $48^2$ [red cores in Figure~\ref{fig:frustrated}(d)]. Along the learned geodesic trajectory, long-wavelength chiral coherence emerges before local pinning freezes individual cores, suppressing opposite-vorticity jamming by $18.2\times$ at $72^2$ ($Q_+ = +1.227$) and $17.5\times$ at $48^2$ ($Q_+ = +0.470$).

\subsection{\label{sec:field}Magnetic Textures Under Inhomogeneous and Tilted Fields}

\begin{figure}[!htb]
\centering
\includegraphics[width=\textwidth]{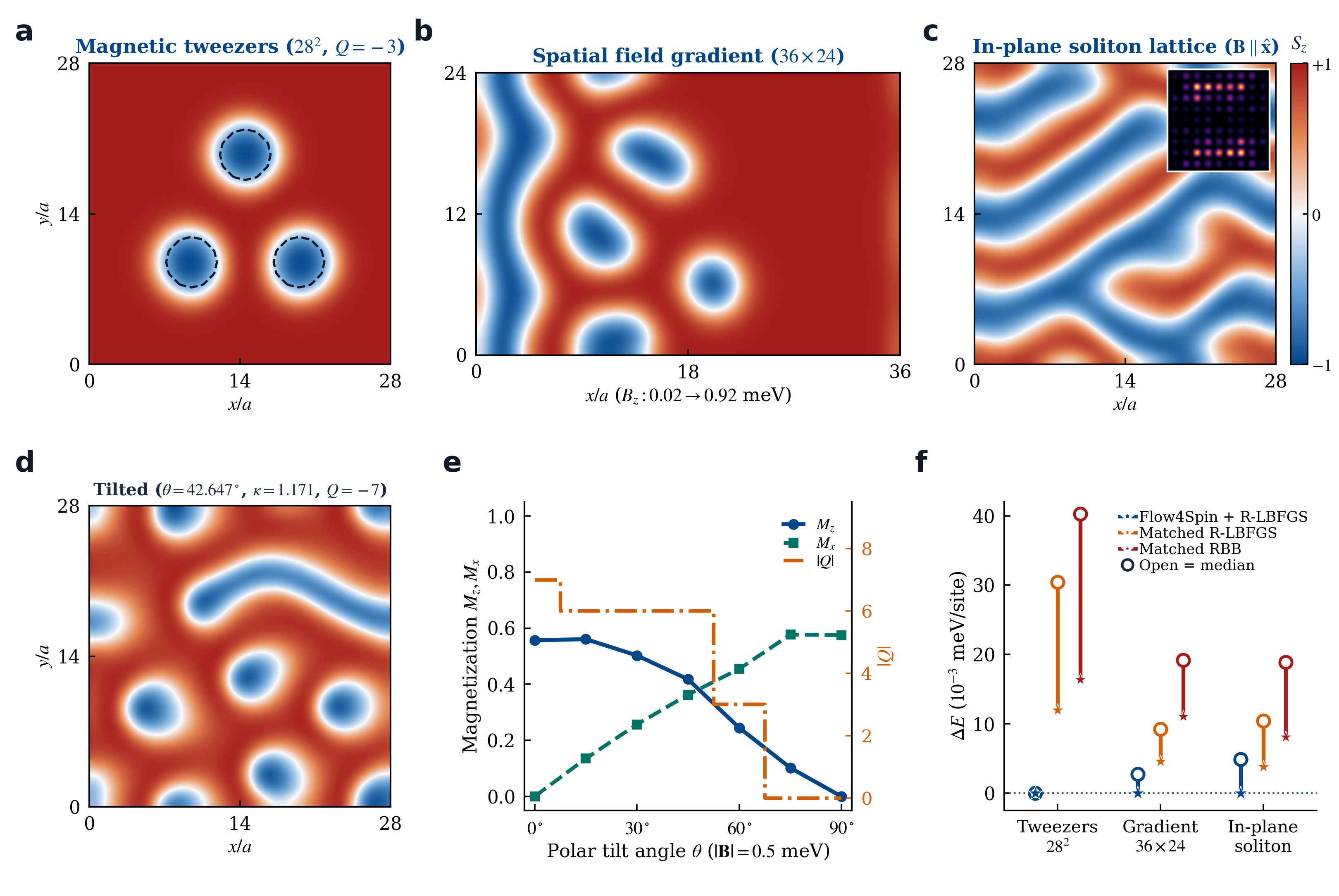}
\caption{\label{fig:field}Magnetic textures under inhomogeneous, in-plane, and tilted fields ($\mathbf{B}_i \in \mathbb{R}^3$). (a)~Three-tip magnetic tweezers on a $28\times 28$ chiral film (dashed circles mark potential wells), nucleating one skyrmion per well without spurious defects. (b)~Linear perpendicular-field gradient across a $36\times 24$ strip resolving stripe--skyrmion--ferromagnet coexistence. (c)~In-plane field on a $28\times 28$ film stabilizing a chiral soliton lattice, with reciprocal-space $\lvert S(\mathbf{q})\rvert^2$ inset. (d)~Elongated skyrmion crystal under an oblique field on a $28\times 28$ film. (e)~Polar tilt-angle phase diagram on a $24\times 24$ film showing magnetization components $(M_z, M_x)$ and quantized $\lvert Q\rvert$ plateaus. (f)~Best (stars) and median (circles) excess energy $\Delta E$ relative to Flow4Spin (Flow4Spin + R-LBFGS) against runtime-matched quasi-Newton (Matched R-LBFGS) and secant (Matched RBB) descent across the three inhomogeneous and in-plane configurations.}
\end{figure}

Inhomogeneous device fields and in-plane Zeeman fields define a second metastable regime absent from the uniform perpendicular-field training set. Because the velocity network projects local fields $\mathbf{B}_i \in \mathbb{R}^3$ covariantly onto each spin tangent plane, pretrained weights apply directly to arbitrary field profiles. We evaluated 16 non-oblique field configurations covering magnetic tweezers, linear gradients, perpendicular sweeps, in-plane soliton lattices, and uniform or sublattice-staggered fields on first-principles antiferromagnets, complemented by polar tilt-angle scans (Figure~\ref{fig:field}; Supplementary Sec.~\ref{sec:s6}).

Flow4Spin delivers its clearest advantages over runtime-matched quasi-Newton descent ($K=16$ versus $K=8$) under confined and in-plane fields [Figures~\ref{fig:field}(a)--\ref{fig:field}(c) and \ref{fig:field}(f); Supplementary Table~\ref{tab:s_fields}]. Under a three-tip magnetic tweezer profile on a $28\times 28$ chiral film, the solver writes one skyrmion per potential well with zero off-target defects ($Q=-3$), converging to $-2.705\ \mathrm{meV/site}$ in both best and median energy and improving upon the matched local baseline by $0.012\ \mathrm{meV/site}$ in best energy ($0.030\ \mathrm{meV/site}$ in median). Under a linear field gradient $B_z(x): 0.02 \to 0.92\ \mathrm{meV}$ across a $36\times 24$ strip [Figure~\ref{fig:field}(b)], it resolves stripe--skyrmion--ferromagnet coexistence at $-2.602\ \mathrm{meV/site}$, with its median energy ($-2.599\ \mathrm{meV/site}$) lying below the best trajectory of matched local descent ($-2.598\ \mathrm{meV/site}$). Under an in-plane field $\mathbf{B}=(0.42, 0, 0)\ \mathrm{meV}$ on $28\times 28$ [Figure~\ref{fig:field}(c)], it recovers a $Q=0$ chiral soliton lattice \cite{togawa2012prl} at $-2.518\ \mathrm{meV/site}$ (versus $-2.514\ \mathrm{meV/site}$ for the matched baseline), narrowing the unrounded gap to the lower bound $L_{\mathrm{exact}}=-2.544\ \mathrm{meV/site}$ by $12.6\%$.

The solver likewise tracks field-driven phase transitions under uniform, oblique, and staggered fields. Near perpendicular saturation ($B_z = 0.85\ \mathrm{meV}$ on $24\times 24$), both best and median trajectories reach the polarized ground state ($-2.850\ \mathrm{meV/site}$, $Q=0$), whereas quasi-Newton descent remains trapped in metastable skyrmion states at $-2.813\ \mathrm{meV/site}$. Rotating a fixed-magnitude field ($\lvert\mathbf{B}\rvert = 0.5\ \mathrm{meV}$ on $24\times 24$) across polar tilt angles captures $(M_z, M_x)$ canting, core elongation ($\kappa$ increasing from $1.147$ to $3.286$ between $0^\circ$ and $60^\circ$) \cite{lin2015prb}, and quantized plateaus from $\lvert Q\rvert = 7$ down to $0$ [Figure~\ref{fig:field}(e)], resolving an elongated $Q=-7$ skyrmion lattice ($\kappa = 1.171$) at tilt angle $\theta = 42.6^\circ$ on $28\times 28$ [Figure~\ref{fig:field}(d)]. On first-principles antiferromagnets $\mathrm{CrSBr}$ \cite{telford2020advmater} and $\mathrm{BiFeO_3}$ \cite{ederer2005prb}, primal--dual certification proves global optimality within $10^{-4}\%$ across zero-field, uniform canting, and sublattice-staggered N\'eel fields \cite{baltz2018rmp} (attaining staggered order $L_y \approx 1.000$ in $\mathrm{CrSBr}$ and $L_z \approx 1.000$ in $\mathrm{BiFeO_3}$ under sublattice-staggered fields). Across all 16 non-oblique configurations (Supplementary Figure~\ref{fig:s_field25}), collective flow provides the strongest gains under spatial confinement, in-plane fields, or near-saturation barriers while matching the ground states on bulk antiferromagnets.

\subsection{\label{sec:dftbench}Ground States and Lower Bounds in First-Principles Crystals}

\begin{figure}[!htb]
\centering
\includegraphics[width=\textwidth]{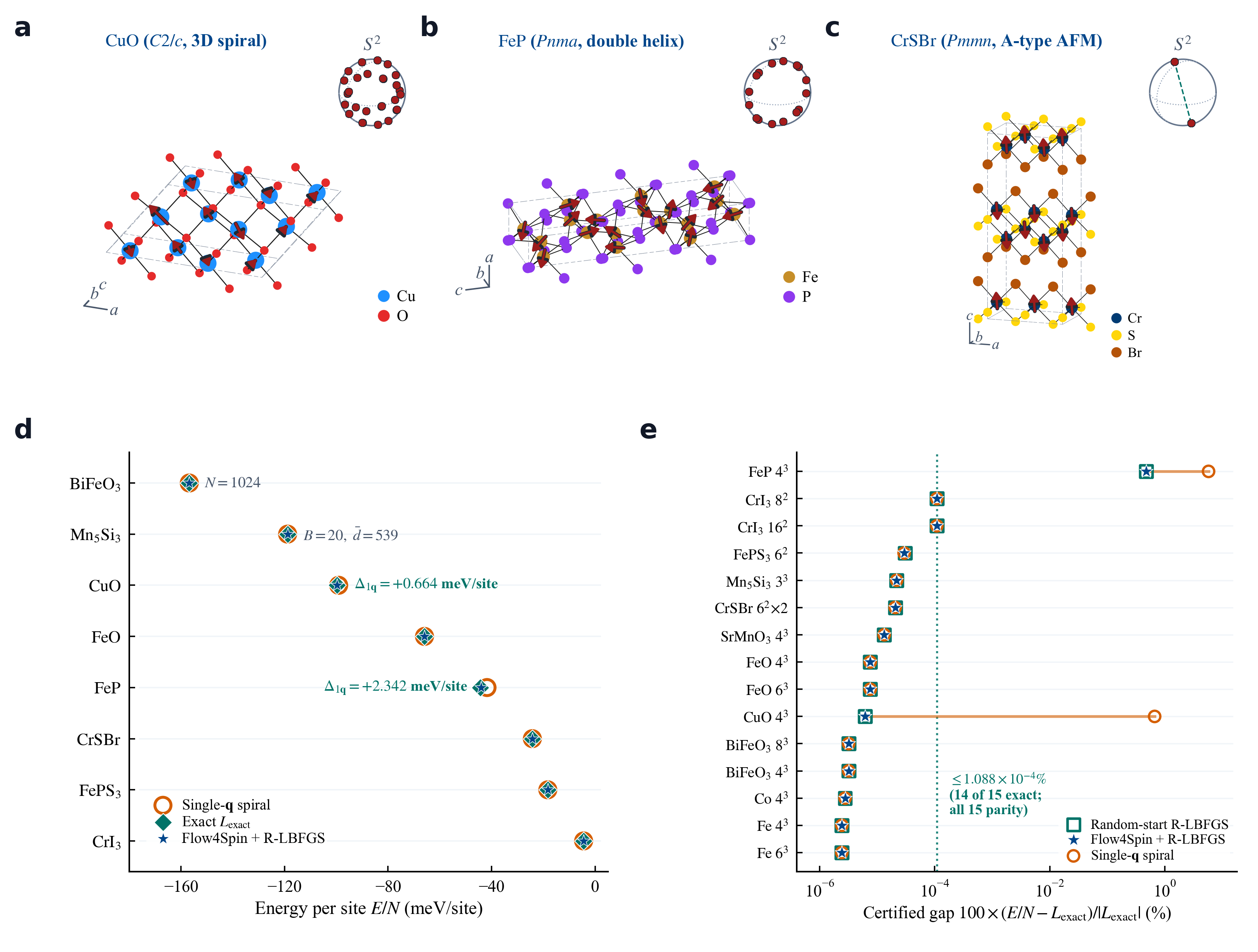}
\caption{\label{fig:dft_parity}Magnetic ground states and lower-bound certification across first-principles crystal supercells. (a--c)~Atomistic spin structures at crystal Wyckoff coordinates with $S^2$ unit-sphere insets for (a)~monoclinic multiferroic $\mathrm{CuO}$ ($C2/c$, noncoplanar spiral), (b)~orthorhombic helimagnet $\mathrm{FeP}$ ($Pnma$, $1\times 1\times 3$ cutout from the $4^3$ supercell showing a $\mathbf{c}$-axis double helix), and (c)~van der Waals A-type antiferromagnet $\mathrm{CrSBr}$ ($Pmmn$, $2\times 1\times 1$ cutout from the $6\times 6\times 2$ supercell). (d)~Per-site energy comparison across eight compounds for Flow4Spin (Flow4Spin + R-LBFGS, navy stars), Bareiss lower bounds $L_{\mathrm{exact}}$ (teal diamonds), and single-$\mathbf{q}$ spiral projections (vermilion circles), annotated with the single-$\mathbf{q}$ excess over the converged ground state $\Delta_{1\mathbf{q}} \equiv (E_{\mathrm{single\text{-}}\mathbf{q}} - E_{\mathrm{Flow4Spin}})/N$. (e)~Relative optimality gap $100\times(E/N - L_{\mathrm{exact}})/\lvert L_{\mathrm{exact}}\rvert$ across all 15 supercells comparing Flow4Spin, random-start quasi-Newton descent (Random-start R-LBFGS), and single-$\mathbf{q}$ spiral projections.}
\end{figure}

\begin{table}[!htb]
\centering
\caption{\label{tab:dft_main}Periodic lower bounds, magnetic orders, and optimality gaps across 11 first-principles compounds ($K=8$, ordered-pair exchange convention of He \textit{et al.} \cite{he2021}). Listed are magnetic sublattice count $B$, supercell spin count $N$, mean directed coordination $\bar{d}$, Bareiss lower bound $L_{\mathrm{exact}}$ ($\mathrm{meV/site}$), single-$\mathbf{q}$ spiral excess energy $\Delta E_{\mathrm{single\text{-}}\mathbf{q}} = E_{\mathrm{single\text{-}}\mathbf{q}}/N - L_{\mathrm{exact}}$ ($\mathrm{meV/site}$), and relative optimality gap $\mathrm{Gap}_{\mathrm{Flow}}\ (\%) = 100\times(E_{\mathrm{Flow4Spin}}/N - L_{\mathrm{exact}})/\lvert L_{\mathrm{exact}}\rvert$.}
\vspace{4pt}
\footnotesize
\begin{tabular*}{\textwidth}{@{\extracolsep{\fill}}llrrrrrr}
\toprule
Crystal (supercell) & Ground-state order & $B$ & $N$ & $\bar{d}$ & $L_{\mathrm{exact}}$ & $\Delta E_{\mathrm{single\text{-}}\mathbf{q}}$ & $\mathrm{Gap}_{\mathrm{Flow}}$ (\%) \\
\midrule
$\mathrm{hcp\ Co}$ ($4\times 4\times 4$) & Collinear FM & 2 & 128 & 127 & $-189.088$ & $5.236\times 10^{-6}$ & $2.769\times 10^{-6}$ \\
$\mathrm{SrMnO_3}$ ($4\times 4\times 4$) & Collinear G-AFM & 2 & 128 & 80 & $-37.726$ & $5.000\times 10^{-6}$ & $1.325\times 10^{-5}$ \\
$\mathrm{CrI_3}$ ($16\times 16\times 1$) & Collinear FM & 2 & 512 & 97 & $-4.427$ & $4.819\times 10^{-6}$ & $1.088\times 10^{-4}$ \\
$\mathrm{FeO}$ ($6\times 6\times 6$) & Collinear AFM & 2 & 432 & 247 & $-65.922$ & $5.000\times 10^{-6}$ & $7.585\times 10^{-6}$ \\
$\mathrm{BiFeO_3}$ ($8\times 8\times 8$) & Canted G-AFM & 2 & $1\,024$ & 26 & $-156.824$ & $5.011\times 10^{-6}$ & $3.196\times 10^{-6}$ \\
$\mathrm{FePS_3}$ ($6\times 6\times 1$) & Zigzag AFM & 8 & 288 & 98 & $-18.265$ & $5.375\times 10^{-6}$ & $2.960\times 10^{-5}$ \\
$\mathrm{CrSBr}$ ($6\times 6\times 2$) & A-type AFM & 4 & 288 & 167 & $-24.243$ & $4.989\times 10^{-6}$ & $2.058\times 10^{-5}$ \\
$\mathrm{CuO}$ ($4\times 4\times 4$) & 3D noncoplanar spiral & 8 & 512 & 340 & $-99.752$ & $0.664$ & $6.146\times 10^{-6}$ \\
$\mathrm{FeP}$ ($4\times 4\times 4$) & Double helix & 4 & 256 & 255 & $-44.320$ & $2.553$ & $0.477$ \\
$\mathrm{Mn_5Si_3}$ ($3\times 3\times 3$) & Collinear FM (export) & 20 & 540 & 539 & $-118.822$ & $2.591\times 10^{-5}$ & $2.180\times 10^{-5}$ \\
$\mathrm{bcc\ Fe}$ ($6\times 6\times 6$) & Collinear FM & 2 & 432 & 431 & $-205.976$ & $5.000\times 10^{-6}$ & $2.427\times 10^{-6}$ \\
\bottomrule
\end{tabular*}
\end{table}

We next evaluated Flow4Spin across 11 first-principles compounds comprising 15 periodic supercells with mean directed coordination numbers reaching $\bar{d} = 539$ (Figure~\ref{fig:dft_parity} and Table~\ref{tab:dft_main}). Bilinear exchange tensors were extracted via the TB2J magnetic-force-theorem package \cite{liechtenstein1987,he2021} from SIESTA \cite{soler2002siesta}, VASP+Wannier90 \cite{kresse1996vasp,pizzi2020wannier90}, Quantum ESPRESSO \cite{giannozzi2009qe}, and ABACUS \cite{chen2010abacus,li2016abacus} electronic structures. Four public single-axis exports ($\mathrm{bcc\ Fe}$, $\mathrm{hcp\ Co}$, $\mathrm{FeP}$, and $\mathrm{FePS_3}$) omit single-ion anisotropy and longitudinal spin--orbit blocks; completed algebraically in the transverse plane, they serve as dense-tensor optimization benchmarks (Supplementary Sec.~\ref{sec:s1_3}).

Because downfolded graph nodes map bijectively onto magnetic Wyckoff sites, converged spin configurations reconstruct directly into crystal spin structures [Figures~\ref{fig:dft_parity}(a)--\ref{fig:dft_parity}(c)]. In monoclinic multiferroic $\mathrm{CuO}$ ($B=8$, $\bar{d}=340$) \cite{kimura2008natmater} and orthorhombic helimagnet $\mathrm{FeP}$ ($B=4$, $\bar{d}=255$) \cite{felcher1971prb}, sublattice competition invalidates single-$\mathbf{q}$ spiral ans\"atze. Manifold optimization lowers the per-site energy by $0.664$ and $2.342\ \mathrm{meV/site}$ below the softest Bloch spiral projections [Figure~\ref{fig:dft_parity}(d)], recovering the noncoplanar spiral of $\mathrm{CuO}$ [Figure~\ref{fig:dft_parity}(a)] and the $\mathbf{c}$-axis double helix of $\mathrm{FeP}$ [Figure~\ref{fig:dft_parity}(b)]. In layered $\mathrm{CrSBr}$ ($B=4$, $\bar{d}=167$) [Figure~\ref{fig:dft_parity}(c)] and honeycomb $\mathrm{FePS_3}$ \cite{lancon2016prb}, the solver recovers the expected A-type and zigzag collinear antiferromagnetic orders.

Division-free $\mathbb{Z}[i]$ Bareiss elimination certifies lower bounds across all 15 supercells, including the 20-sublattice intermetallic $\mathrm{Mn_5Si_3}$ ($\bar{d}=539$, evaluated on a ferromagnetic-reference export distinct from the low-temperature experimental antiferromagnetic phase \cite{brown1992jpcm}). Fourteen supercells are certified within $1.088\times 10^{-4}\%$ relative optimality gap ($\le 2.960\times 10^{-5}\%$ on 12 supercells, with both $\mathrm{CrI_3}$ \cite{huang2017nature} supercells at the upper bound). Double-helix $\mathrm{FeP}$ carries a $0.477\%$ gap because its four inequivalent $\mathrm{Fe}$ sublattices prevent the softest Bloch eigenmode from satisfying unit spin length simultaneously across all sites, realizing a multi-sublattice Lyons--Kaplan spherical-constraint gap \cite{lyons1960}. Across all 15 supercells, Flow4Spin reaches the same energy as multi-start quasi-Newton descent ($\Delta E = 0.000\ \mathrm{meV/site}$) at comparable runtimes [Figure~\ref{fig:dft_parity}(e)], while maintaining degree-invariant activation memory past $\bar{d} > 500$ and $\mathrm{SO}(3)$ equivariance (Supplementary Sec.~\ref{sec:s7}).

\subsection{\label{sec:ultralarge}Extended Spin Textures and Operational Regimes}

\begin{figure}[!htb]
\centering
\includegraphics[width=\textwidth]{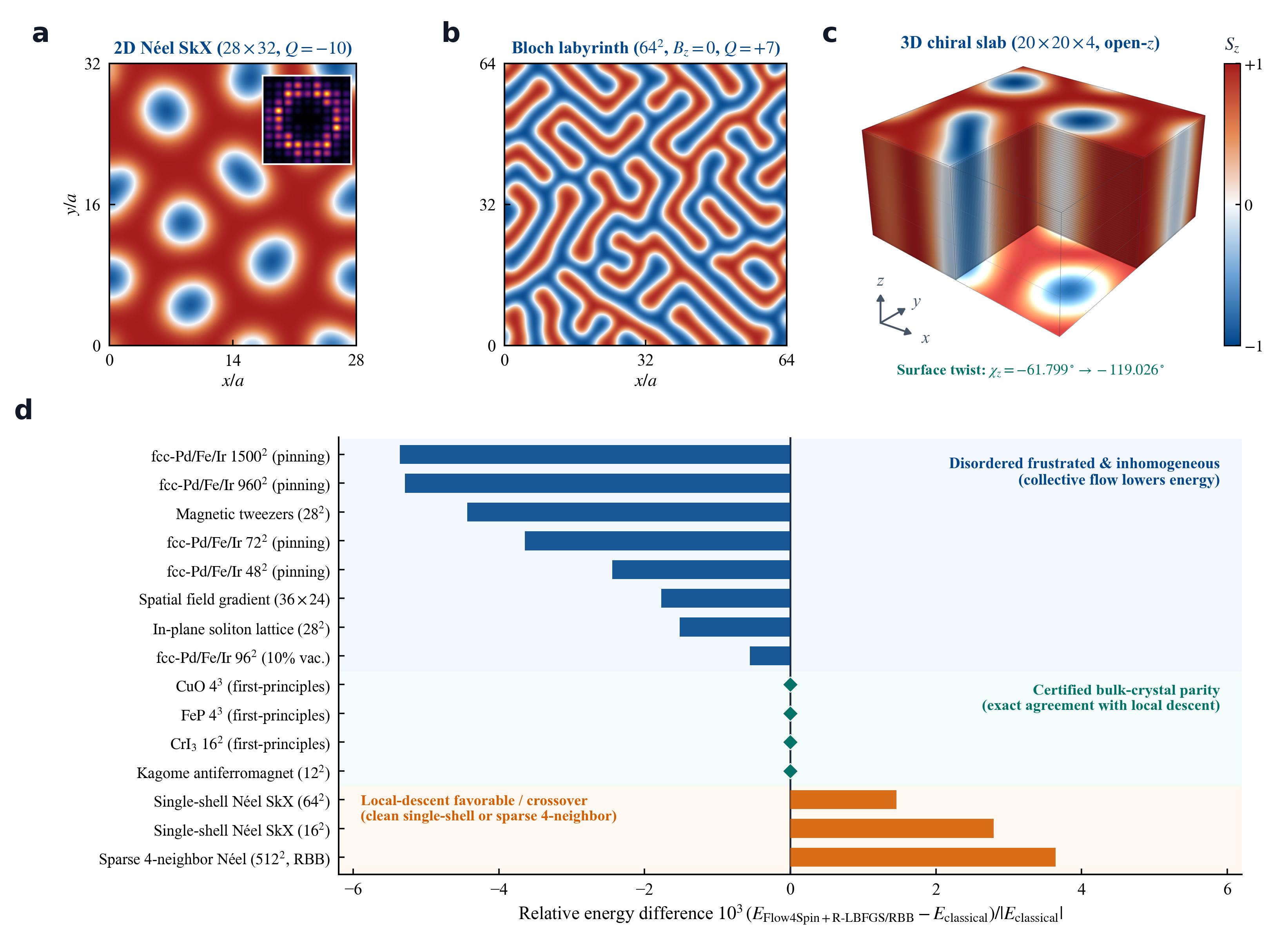}
\caption{\label{fig:regime}Two- and three-dimensional spin textures and operational regime map. (a--c)~Spin textures generated by Flow4Spin with secant refinement: (a)~commensurate two-dimensional N\'eel skyrmion crystal on a $28\times 32$ lattice ($Q=-10$) with sixfold Bragg diffraction $\lvert S(\mathbf{q})\rvert^2$ inset; (b)~zero-field Bloch labyrinthine domains on a $64\times 64$ film ($Q=+7$); and (c)~four-layer chiral skyrmion-tube slab ($20\times 20\times 4$, open-$z$ surfaces) exhibiting a depth-dependent surface twist. (d)~Operational regime map comparing best-of-$K$ relative per-site energy differences $10^3(E_{\mathrm{Flow4Spin}} - E_{\mathrm{classical}})/\lvert E_{\mathrm{classical}}\rvert$ across 15 benchmark systems (coinciding with ensemble means at $K=1$ for $960^2$ and $1500^2$, whereas $48^2$ and $72^2$ pinning display best-of-$K$ trajectories rather than the ensemble means in Supplementary Table~\ref{tab:s_pdfeir_ladder}), grouped into disordered frustrated and inhomogeneous-field advantage (blue), periodic bulk-crystal parity (teal), and single-shell local-descent-favorable (orange) regimes.}
\end{figure}

To assess generality across lattice symmetries, dimensionalities, and boundary conditions, we examined two- and three-dimensional chiral textures alongside mesoscopic scaling on single-shell lattices, and summarized all benchmarks in an operational regime map (Figure~\ref{fig:regime}).

Figures~\ref{fig:regime}(a)--\ref{fig:regime}(c) show three noncollinear textures obtained with secant refinement. On a commensurate $28\times 32$ four-neighbor N\'eel film ($D=1$, $B_z=0.45\ \mathrm{meV}$), the solver forms an ordered skyrmion crystal ($Q=-10$, $-2.535\ \mathrm{meV/site}$) displaying sixfold Bragg peaks in $\lvert S(\mathbf{q})\rvert^2$ [Figure~\ref{fig:regime}(a)]. At zero field on a $64\times 64$ Bloch chiral film, it resolves labyrinthine helical stripes with branching defects [$Q=+7$, $-2.417\ \mathrm{meV/site}$; Figure~\ref{fig:regime}(b)]. In a four-layer chiral slab with open-$z$ surfaces ($20\times 20\times 4$, $J_{\mathrm{FM}}=1$, $D=1$, $B_z=0.42\ \mathrm{meV}$), it recovers skyrmion tubes threading all four layers ($-3.322\ \mathrm{meV/site}$) \cite{rybakov2013prb}, whose helicity angle twists symmetrically by $\pm 29^\circ$ around the $-90^\circ$ Bloch interior from $\chi_z = -61.8^\circ$ at the bottom surface to $-119.0^\circ$ at the top [Figure~\ref{fig:regime}(c)]. Beyond GPU occupancy saturation ($N \approx 4\,096$), bounded message passing preserves linear runtime and memory scaling, relaxing a $512\times 512$ chiral lattice ($2.62\times 10^5$ spins) in $2.93\ \mathrm{s}$ (Supplementary Sec.~\ref{sec:s7_2}).

Taken together, Figure~\ref{fig:regime}(d) and Supplementary Secs.~\ref{sec:s4}--\ref{sec:s7} partition spin-optimization landscapes into three operational regimes. First, in frustrated, pinning-disordered, and inhomogeneous landscapes [blue in Figure~\ref{fig:regime}(d), covering pinning-disordered $\mathrm{Pd/Fe/Ir(111)}$ monolayers, magnetic tweezers, field gradients, in-plane soliton lattices, and a single $96^2$ 10\%-vacancy realization, alongside clean periodic $36^2/64^2$ $\mathrm{Pd/Fe/Ir(111)}$, $48^2$ Bloch helices, $24^3$ chiral helimagnets versus secant descent, and $24^2$ Edwards--Anderson $\pm J$ spin glasses in Supplementary Secs.~\ref{sec:s5} and \ref{sec:s7_2}], competing length scales or broken translational symmetry create metastable barriers where geodesic transport reaches lower energies than local descent (while $48^2$ vacancy ensembles and $16^3$ chiral helimagnets sit at statistical parity with quasi-Newton descent once refined). Second, in periodic bulk crystals and unfrustrated supercells (teal, covering all 15 first-principles supercells, kagome antiferromagnets, and small Bloch films), Flow4Spin matches local optimization while Bareiss lower bounds certify global optimality on zero-gap lattices. Third, on single-shell periodic lattices (orange, such as four-neighbor N\'eel films up to $512^2$), unfrustrated curvature favors multi-start or long-horizon local descent without neural transport overhead (Supplementary Secs.~\ref{sec:s5} and \ref{sec:s7_2}).

\section{\label{sec:summary}Conclusion}

Flow4Spin unites generative transport on $(S^2)^N$ with algebraic lower-bound certification on periodic spin graphs. Anchoring a bounded $\mathrm{SO}(3)$-equivariant message-passing residual on the full-graph effective field reconciles first-principles exchange fidelity with mesoscopic scalability, enabling cooperative barrier crossing on a GPU without graph coloring or retraining across system scales. In tandem, reciprocal-space Bloch block-diagonalization and division-free Bareiss elimination over $\mathbb{Z}[i]$ supply exact lower bounds that audit the training reference states, bound suboptimality across periodic frustrated films, and prove global optimality in multi-sublattice quantum materials.

The operational regime map clarifies when neural transport is warranted over classical solvers. Geodesic flow provides energetic and topological advantages when multi-shell exchange competition, quenched pinning, or confined fields arrest local optimizers, outpacing general sequential CPU annealing at mesoscopic scales, whereas Riemannian descent suffices on single-shell landscapes and lattice-colored GPU parallel annealing offers higher throughput on large, regularly colorable grids. Extending equivariant velocity fields to hypergraphs with higher-order multi-spin exchange \cite{heinze2011natphys} and longitudinal moment fluctuations, paired with higher-order moment relaxations \cite{lasserre2001,wang2024prx} capable of tightening multi-$\mathbf{q}$ spherical-constraint gaps, offers a systematic route toward ground-state and finite-temperature modeling of complex magnets.

\medskip
\noindent\textbf{Acknowledgments.} This work was supported by the Major Science and Technology Projects of Shanxi Province (Grant No.~202201150501024) and the Shanghai Technical Service Center of Science and Engineering Computing, Shanghai University.

\smallskip
\noindent\textbf{Author Contributions.} \textbf{Shunbo Hu}: Conceptualization, Formal analysis, Funding acquisition, Project administration, Supervision, Writing -- review \& editing. \textbf{Tianhao Su}: Data curation, Methodology, Software, Writing -- original draft.

\smallskip
\noindent\textbf{Data and Code Availability.} The training dataset, first-principles exchange parameters for all 11 compounds, benchmark and ablation data, pretrained weights, and Flow4Spin source code (MIT license) are publicly available at \url{https://github.com/SuthPhy2Ai/Flow4Spin}.

\clearpage
\setcounter{section}{0}
\setcounter{subsection}{0}
\setcounter{equation}{0}
\setcounter{figure}{0}
\setcounter{table}{0}
\renewcommand{\thesection}{S\arabic{section}}
\renewcommand{\thesubsection}{S\arabic{section}.\arabic{subsection}}
\renewcommand{\theequation}{S\arabic{equation}}
\renewcommand{\thefigure}{S\arabic{figure}}
\renewcommand{\thetable}{S\arabic{table}}
\renewcommand{\theHsection}{S\arabic{section}}
\renewcommand{\theHsubsection}{S\arabic{section}.\arabic{subsection}}
\renewcommand{\theHequation}{S\arabic{equation}}
\renewcommand{\theHfigure}{S\arabic{figure}}
\renewcommand{\theHtable}{S\arabic{table}}

\begin{center}
{\Large\bfseries Supplementary Information for ``Flow4Spin: Primal--Dual $\mathrm{SO}(3)$-Equivariant Riemannian Flow Matching and Exact Periodic Certification for Noncollinear and Frustrated Magnets''}\\[10pt]
{\normalsize Shunbo Hu$^{1,\ast}$ and Tianhao Su$^{2,\ast}$}\\[4pt]
{\footnotesize $^{1}$Institute for the Conservation of Cultural Heritage, School of Cultural Heritage and Information Management, Shanghai University, Shanghai 200444, China}\\
{\footnotesize $^{2}$Shanghai Xuanbo Technology Co., Ltd., Shanghai 200444, China}
\end{center}
\vspace{8pt}

\section{\label{sec:s1}Topological Observables, Sublattice Downfolding, and First-Principles Graphs}

\subsection{\label{sec:s1_1}Sublattice downfolding and crystal reconstruction}
In first-principles magnetic-force-theorem exchange models \cite{liechtenstein1987,he2021} and Moriya symmetry-reduced interfacial Hamiltonians \cite{moriya1960,dupe2014}, a three-dimensional crystal supercell $\mathcal{C}_{\mathrm{full}} = \mathcal{V}_{\mathrm{mag}} \sqcup \mathcal{V}_{\mathrm{lig}}$ contains $B$ magnetic Wyckoff sublattices $\{\boldsymbol{\tau}_b^{\mathrm{mag}}\}_{b=1}^B$ per primitive cell $(\mathbf{a}_1,\mathbf{a}_2,\mathbf{a}_3)$, together with $B_{\mathrm{lig}}$ nonmagnetic ligand or substrate sites $\{\boldsymbol{\tau}_\nu^{\mathrm{lig}}\}_{\nu=1}^{B_{\mathrm{lig}}}$. Integrating out the hybridized electronic states on $\mathcal{V}_{\mathrm{lig}}$ folds their crystal geometry and spin--orbit coupling into effective $3\times 3$ bilinear exchange tensors $\mathbf{J}_{ij}$ and single-ion anisotropy tensors $\mathbf{K}_i$ defined on the downfolded magnetic graph $\mathcal{G}_{\mathrm{mag}} = (\mathcal{V}_{\mathrm{mag}}, \mathcal{E})$ of $N = r_x r_y r_z B$ sites.

\begin{figure}[!htb]
\centering
\includegraphics[width=0.96\textwidth]{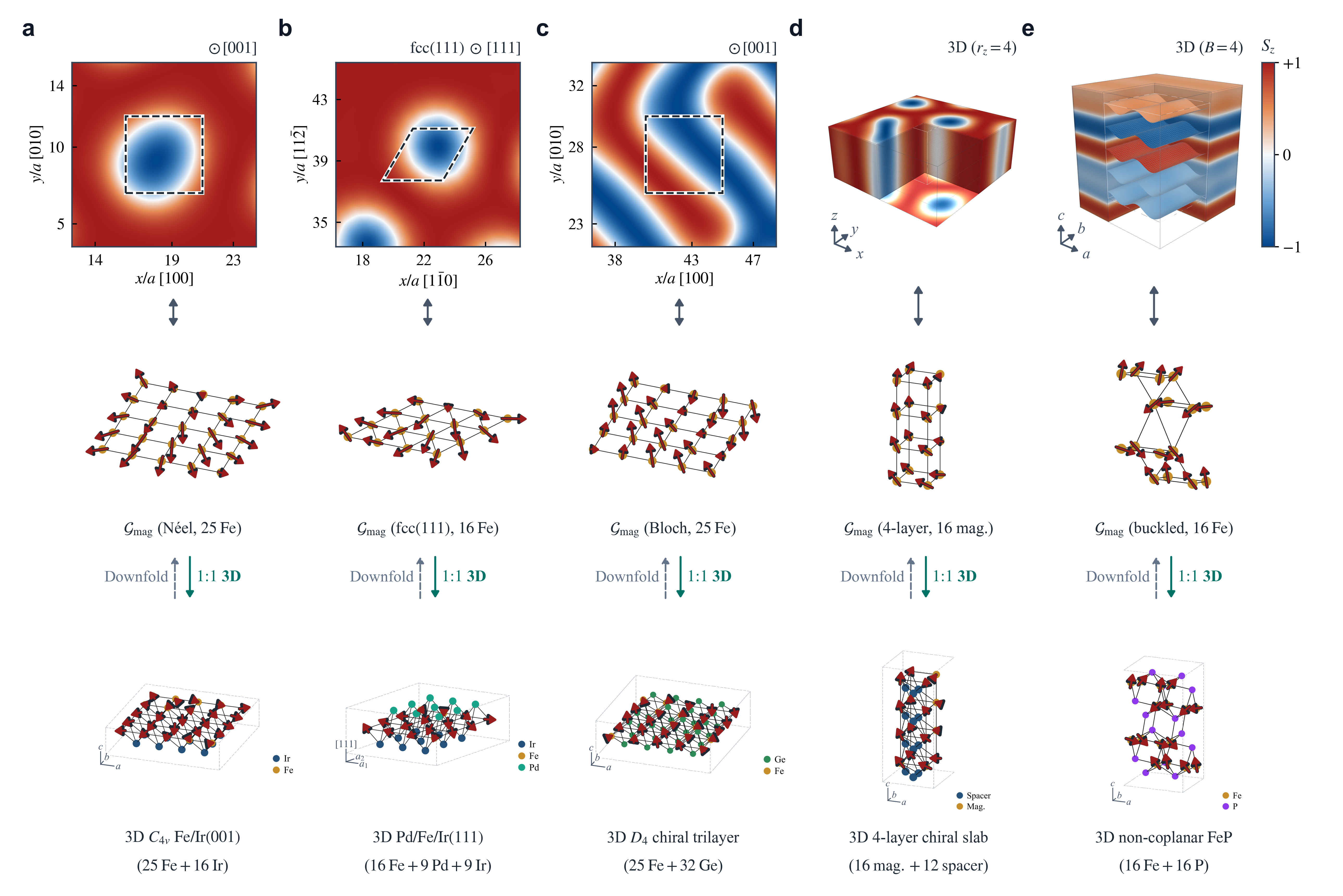}
\caption{\label{fig:s_downfold}Sublattice downfolding ($\mathcal{C}_{\mathrm{full}} \to \mathcal{G}_{\mathrm{mag}}$) and crystal reconstruction ($\mathcal{G}_{\mathrm{mag}} \to \mathcal{C}_{\mathrm{full}}$). Top row: out-of-plane spin maps $S_z$ with dashed cutout windows, showing planar slices in (a)--(c), a cutaway slab with $S_z=0$ skyrmion-tube isosurfaces in (d), and buckled sublattice sheets in (e). Middle row: downfolded magnetic graphs $\mathcal{G}_{\mathrm{mag}}$ with atomic spin vectors (red arrows). Bottom row: reconstructed crystal structures $\mathcal{C}_{\mathrm{full}}$ restoring nonmagnetic ligand or spacer sites for (a)~$C_{4v}$ $\mathrm{Fe/Ir(001)}$, (b)~fcc-stacked $\mathrm{Pd/Fe/Ir(111)}$, (c)~enantiomorphic $D_4$ $\mathrm{Fe/Ge}$ chiral trilayer, (d)~four-layer Bloch chiral slab, and (e)~buckled orthorhombic helimagnet $\mathrm{FeP}$ at Wyckoff coordinates.}
\end{figure}

Because downfolding eliminates only spinless sites without spatial coarse-graining, each graph index $i \in \{1,\dots,N\}$ maps bijectively onto a cell-and-sublattice tuple $(\mathbf{r}_i, b_i) \in (\mathbb{Z}_{r_x}\times\mathbb{Z}_{r_y}\times\mathbb{Z}_{r_z})\times\{1,\dots,B\}$ (where $\mathbb{Z}_m \equiv \{0,\dots,m-1\}$) and its Cartesian Wyckoff coordinate $\mathbf{R}_{\mathbf{r}_i, b_i}^{\mathrm{mag}}$:
\begin{equation}
\begin{aligned}
&i = \big((r_{i,1}\,r_y + r_{i,2})\,r_z + r_{i,3}\big)B + b_i \;\longleftrightarrow\; \mathbf{R}_{\mathbf{r}_i, b_i}^{\mathrm{mag}} = r_{i,1}\mathbf{a}_1 + r_{i,2}\mathbf{a}_2 + r_{i,3}\mathbf{a}_3 + \boldsymbol{\tau}_{b_i}^{\mathrm{mag}} \in \mathbb{R}^3, \\
&\mathcal{R}_{3\mathrm{D}}\!\big(\{\mathbf{S}_i^*\}_{i=1}^{N}\big) = \big\{\big(\mathbf{R}_{\mathbf{r}_i, b_i}^{\mathrm{mag}},\, \mu_{b_i}\mathbf{S}_i^*\big)\big\}_{i=1}^{N} \sqcup \big\{\big(\mathbf{R}_{\mathbf{r}, \nu}^{\mathrm{lig}},\, \mathbf{0}\big)\big\}_{(\mathbf{r},\nu)\in\mathcal{V}_{\mathrm{lig}}},
\end{aligned}
\label{eq:s_bijection}
\end{equation}
where $\mu_{b_i}$ denotes the local magnetic moment magnitude on sublattice $b_i$. Figure~\ref{fig:s_downfold} illustrates this bidirectional mapping across coplanar monolayers, three-dimensional bulk and thin-film chiral magnets \cite{buhrandt2013,rybakov2013prb}, and the buckled noncoplanar helimagnet $\mathrm{FeP}$ \cite{felcher1971prb}.

\subsection{\label{sec:s1_2}Topological charge, structure factor, core anisotropy, and staggered order}
On two-dimensional square lattices ($r_z = 1$), each elementary cell at $\mathbf{r} = (x, y) \in \mathbb{Z}_{r_x}\times\mathbb{Z}_{r_y}$ is triangulated into two positively oriented plaquettes, $\triangle_+(\mathbf{r}) = (\mathbf{r}, \mathbf{r}+\hat{\mathbf{e}}_x, \mathbf{r}+\hat{\mathbf{e}}_x+\hat{\mathbf{e}}_y)$ and $\triangle_-(\mathbf{r}) = (\mathbf{r}, \mathbf{r}+\hat{\mathbf{e}}_x+\hat{\mathbf{e}}_y, \mathbf{r}+\hat{\mathbf{e}}_y)$. On $60^\circ$ triangular lattices, each elementary rhombus is split along its nearest-neighbor diagonal into $(\mathbf{r}, \mathbf{r}+\hat{\mathbf{e}}_1, \mathbf{r}+\hat{\mathbf{e}}_2)$ and $(\mathbf{r}+\hat{\mathbf{e}}_1, \mathbf{r}+\hat{\mathbf{e}}_1+\hat{\mathbf{e}}_2, \mathbf{r}+\hat{\mathbf{e}}_2)$. From the signed spherical solid angle $\Omega_{ijk}$ subtended by unit spins $(\mathbf{S}_i, \mathbf{S}_j, \mathbf{S}_k)$ \cite{berg1981,nagaosa2013}, the local topological charge density $\rho_Q(\mathbf{r})$ and total Berg--L\"uscher charge $Q(\mathbf{S})$ (which takes integer values $Q \in \mathbb{Z}$ on closed periodic single-sublattice sheets) are evaluated as
\begin{equation}
\begin{aligned}
&\tan\!\left(\frac{\Omega_{ijk}}{2}\right) = \frac{\mathbf{S}_i\cdot(\mathbf{S}_j\times\mathbf{S}_k)}{1 + \mathbf{S}_i^\top\mathbf{S}_j + \mathbf{S}_j^\top\mathbf{S}_k + \mathbf{S}_k^\top\mathbf{S}_i}, \qquad \Omega_{ijk} \in (-2\pi, 2\pi], \\
&\rho_Q(\mathbf{r}) = \frac{\Omega_{\triangle_+(\mathbf{r})} + \Omega_{\triangle_-(\mathbf{r})}}{4\pi}, \qquad
Q(\mathbf{S}) = \sum_{\mathbf{r}} \rho_Q(\mathbf{r}) = \frac{1}{4\pi}\sum_{\triangle(i,j,k)} \Omega_{ijk},
\end{aligned}
\label{eq:s_topocharge}
\end{equation}
with the quadrant of $\Omega_{ijk}/2 \in (-\pi, \pi]$ determined jointly by the numerator and denominator signs. To measure opposite-vorticity ($q=+1$) antiskyrmion jamming independently of net topological winding, positive plaquette charges are summed over all unit cells (or over active four-site occupied rhombi $\mathcal{P}_{\mathrm{act}}$ on vacancy-diluted lattices):
\begin{equation}
Q_+(\mathbf{S}) = \sum_{\mathbf{r}} \max\!\big(\rho_Q(\mathbf{r}),\, 0\big), \qquad
Q_+^{\mathrm{act}}(\mathbf{S}) = \sum_{\mathbf{r}\in\mathcal{P}_{\mathrm{act}}} \max\!\big(\rho_Q(\mathbf{r}),\, 0\big).
\label{eq:s_qpos}
\end{equation}

Reciprocal-space ordering and skyrmion-lattice periodicity \cite{muhlbauer2009,buhrandt2013,reichhardt2015prl,huang2020natnano} are quantified by the mean-subtracted static spin structure factor \cite{squires2012}:
\begin{equation}
\lvert S(\mathbf{q})\rvert^2 = \frac{1}{N}\sum_{\alpha\in\{x,y,z\}} \left\lvert \sum_{\mathbf{r}} \big(S_\alpha(\mathbf{r}) - \bar{S}_\alpha\big)\,e^{-i\mathbf{q}\cdot\mathbf{r}} \right\rvert^2, \qquad
\bar{S}_\alpha = \frac{1}{N}\sum_{\mathbf{r}} S_\alpha(\mathbf{r}).
\label{eq:s_sq}
\end{equation}
For high-resolution diffraction insets [e.g., Figures~\ref{fig:field}(c) and \ref{fig:regime}(a) of the main text], the converged supercell is tiled $3\times 3$ or $4\times 4$ times after mean subtraction, multiplied by a separable two-dimensional Hann window, zero-padded to $256^2$ or $384^2$ with zero-frequency suppression, and normalized to unit peak intensity.

Under tilted or in-plane magnetic fields \cite{lin2015prb,togawa2012prl}, core elongation $\kappa \ge 1$ is evaluated translation-invariantly on the reversed-spin mask $M(\mathbf{r}) = \mathbb{I}[S_z(\mathbf{r}) < 0]$. When all four-connected domains $\mathcal{C}_c$ ($\lvert\mathcal{C}_c\rvert \ge 4$) remain isolated, $\kappa$ is obtained from the eigenvalue ratio of unwrapped real-space cluster covariance matrices $\boldsymbol{\Sigma}_c$; when domains percolate across the periodic torus, it is computed from the normalized two-dimensional Fourier power spectrum $w(\mathbf{q}) = \lvert\mathcal{F}[M - \bar{M}](\mathbf{q})\rvert^2 / \sum_{\mathbf{q}'\neq\mathbf{0}}\lvert\mathcal{F}[M - \bar{M}](\mathbf{q}')\rvert^2$:
\begin{equation}
\kappa = \begin{cases}
\operatorname{median}_c \sqrt{\dfrac{\nu_{\max}(\boldsymbol{\Sigma}_c)}{\nu_{\min}(\boldsymbol{\Sigma}_c)}}, & \text{isolated } S_z<0 \text{ cores}, \\[10pt]
\sqrt{\dfrac{\nu_{\max}(\boldsymbol{\Sigma}_k)}{\nu_{\min}(\boldsymbol{\Sigma}_k)}}, \quad \Sigma_{k,\mu\nu} = \displaystyle\sum_{\mathbf{q}\in[-\pi,\pi)^2\setminus\{\mathbf{0}\}} w(\mathbf{q})\,q_\mu q_\nu, & \text{torus-percolating domains},
\end{cases}
\label{eq:s_kappa}
\end{equation}
with $\kappa = 1$ whenever $S_z(\mathbf{r}) \ge 0$ everywhere. Uniform magnetization $\mathbf{M}$ and bipartite staggered N\'eel order $\mathbf{L}$ \cite{baltz2018rmp} are defined as
\begin{equation}
\mathbf{M} = \frac{1}{N}\sum_{i=1}^N \mathbf{S}_i, \qquad
\mathbf{L} = \frac{1}{N}\sum_{\mathbf{r}}\sum_{a=1}^B \varsigma_a\,\mathbf{S}_{\mathbf{r},a},
\label{eq:s_order_params}
\end{equation}
using sublattice signs $\varsigma = (+1, -1)$ on the two $\mathrm{Fe}$ sites of $\mathrm{BiFeO_3}$ \cite{ederer2005prb} and $\varsigma = (+1, -1, -1, +1)$ across the ferromagnetic $\mathrm{Cr}$ bilayers of $\mathrm{CrSBr}$ \cite{telford2020advmater}.

\subsection{\label{sec:s1_3}First-principles exchange-graph convention}
All 15 first-principles crystal supercells follow the ordered-pair bilinear-exchange convention of He \textit{et al.} \cite{he2021} implemented in the TB2J package, $E_{\mathrm{TB2J}}(\mathbf{S}) = -\sum_{i\neq j}\mathbf{S}_i^\top\!\big(J^{\mathrm{TB2J,iso}}_{i\to j}\mathbf{I}_3 + [\mathbf{D}^{\mathrm{TB2J}}_{i\to j}]_\times + \boldsymbol{\Gamma}^{\mathrm{TB2J}}_{i\to j}\big)\mathbf{S}_j$, where $\boldsymbol{\Gamma}^{\mathrm{TB2J}}_{i\to j}$ denotes the raw symmetric (generally non-traceless) spin--orbit exchange matrix. Defining $\mathbf{M}_{i\to j} = -J^{\mathrm{TB2J,iso}}_{i\to j}\mathbf{I}_3 - [\mathbf{D}^{\mathrm{TB2J}}_{i\to j}]_\times - \boldsymbol{\Gamma}^{\mathrm{TB2J}}_{i\to j}$ and summing conjugate ordered pairs maps distinct supercell sites $i<j$ to $\mathbf{J}_{ij} = \mathbf{M}_{i\to j} + \mathbf{M}_{j\to i}^\top$ in Eq.~(\ref{eq:hamiltonian}) of the main text, including periodic shell wrapping on the 11 supercells where $r_\mu < 2\max\lvert R_\mu\rvert + 1$. On the four supercells where long-range shells wrap onto periodic self-images $i=j$ ($\mathrm{FeP}$ $4^3$, $\mathrm{Mn_5Si_3}$ $3^3$, $\mathrm{CuO}$ $4^3$, and $\mathrm{FePS_3}$ $6\times 6\times 1$), the symmetric self-interaction $\mathbf{M}_{\mathrm{sym}} = \frac{1}{2}(\mathbf{M}_{i\to i}+\mathbf{M}_{i\to i}^\top)$ folds its isotropic trace $c_{\mathrm{iso}} = \frac{1}{3}\operatorname{Tr}(\mathbf{M}_{\mathrm{sym}})$ into $E_{\mathrm{offset}}$ and its traceless part $-\big(\mathbf{M}_{\mathrm{sym}} - c_{\mathrm{iso}}\mathbf{I}_3\big)$ into $\mathbf{K}_i$ (with $\mathbf{K}_i = \mathbf{0}$ otherwise, as explicit single-ion anisotropy is absent from these exports; subtracting this constant self-image offset from the denominator of $\mathrm{Gap}_{\mathrm{Flow}}$ in Table~\ref{tab:dft_main} of the main text shifts the $\mathrm{FeP}$ gap only slightly from $0.477\%$ to $0.480\%$).

Isotropic exports ($\mathrm{FeO}$, $\mathrm{SrMnO_3}$, and $\mathrm{CuO}$), three-axis merged spin--orbit exports ($\mathrm{BiFeO_3}$ and $\mathrm{CrI_3}$), and traceless three-dimensional spin--orbit exports ($\mathrm{CrSBr}$ and ferromagnetic-reference $\mathrm{Mn_5Si_3}$, whose exported Hamiltonian yields a collinear ferromagnetic ground state distinct from the experimental low-temperature antiferromagnetic phase \cite{brown1992jpcm}) are retained without modification. For the four public single-axis exports computed along a single quantization axis $\alpha \in \{x,y,z\}$ ($\mathrm{bcc\ Fe}$, $\mathrm{hcp\ Co}$, $\mathrm{FeP}$, and $\mathrm{FePS_3}$), we apply a fixed transverse algebraic completion on $\boldsymbol{\Gamma}^{\mathrm{TB2J}}$ by setting $\Gamma^{\mathrm{TB2J}}_{\alpha\alpha}=\frac{1}{2}(\Gamma^{\mathrm{TB2J}}_{\beta\beta}+\Gamma^{\mathrm{TB2J}}_{\gamma\gamma})$ [so that $J^{\mathrm{ani}}_{\alpha\alpha}=0$ in Eq.~(\ref{eq:irreps}) of the main text] and zeroing unmeasured longitudinal off-diagonals together with $D^{\mathrm{TB2J}}_\alpha$. Because $\mathbf{K}_i$ and longitudinal spin--orbit terms are absent from those single-axis files, these four systems serve strictly as fixed dense-tensor optimization benchmarks rather than symmetry-complete magnetocrystalline anisotropy models.

\FloatBarrier
\section{\label{sec:s2}Riemannian Geometry, Velocity Network, and Training Protocol}

\subsection{\label{sec:s2_1}Scale normalization, spherical geometry, and symmetry alignment}
Using the uniform second moment $\mathbb{E}_{\mathbf{S}_j\sim\operatorname{Unif}(S^2)}[\mathbf{S}_j\mathbf{S}_j^\top] = \frac{1}{3}\mathbf{I}_3$ over the bidirectional neighborhoods $\mathcal{N}_{\mathrm{full}}(i)$ introduced in Sec.~\ref{sec:overview} of the main text, the root-mean-square paramagnetic field scale evaluates in closed form to
\begin{equation}
E_{\mathrm{scale}} = \sqrt{\frac{1}{N}\sum_{i=1}^N \left[\frac{1}{3}\sum_{j\in\mathcal{N}_{\mathrm{full}}(i)}\lVert\mathbf{J}^{\mathrm{dir}}_{ij}\rVert_F^2 + \frac{4}{3}\lVert\mathbf{K}_i\rVert_F^2 + \lVert\mathbf{B}_i\rVert_2^2\right]},
\label{eq:s_escale}
\end{equation}
with $E_{\mathrm{scale}} = 1$ for identically zero Hamiltonians after symmetric pruning of numerically null bonds, preserving exact positive homogeneity $E_{\mathrm{scale}}(\alpha\mathcal{H}) = \alpha E_{\mathrm{scale}}(\mathcal{H})$.

On the unit sphere $S^2$ with tangent projector $P_{\mathbf{S}_i}(\mathbf{x}) = \mathbf{x} - (\mathbf{S}_i^\top\mathbf{x})\mathbf{S}_i$, the exponential map, logarithmic map, and minimal-geodesic Householder parallel transport \cite{absil2008,chen2024} are given by
\begin{equation}
\begin{aligned}
&\exp_{\mathbf{S}_i}(\mathbf{v}) = \cos(\lVert\mathbf{v}_T\rVert_2)\,\mathbf{S}_i + \operatorname{sinc}(\lVert\mathbf{v}_T\rVert_2)\,\mathbf{v}_T, \\
&\log_{\mathbf{S}_i}(\mathbf{S}_i') = \frac{\theta_i}{\sin\theta_i}\,P_{\mathbf{S}_i}(\mathbf{S}_i'), \qquad \theta_i = \operatorname{atan2}\!\big(\lVert\mathbf{S}_i\times\mathbf{S}_i'\rVert_2,\, \mathbf{S}_i^\top\mathbf{S}_i'\big) \in [0,\pi], \\
&\mathcal{T}_{\mathbf{S}_i\to\mathbf{S}_i'}(\mathbf{v}) = \mathbf{v}_T - 2\frac{\mathbf{u}_i^\top\mathbf{v}_T}{\lVert\mathbf{u}_i\rVert_2^2}\,\mathbf{u}_i, \qquad \mathbf{u}_i = \mathbf{S}_i + \mathbf{S}_i' \quad (\mathbf{S}_i' \neq -\mathbf{S}_i),
\end{aligned}
\label{eq:s_explog}
\end{equation}
where $\mathbf{v}_T = P_{\mathbf{S}_i}(\mathbf{v})$ and $\operatorname{sinc}(u) = \sin u / u$ with $\operatorname{sinc}(0)=1$. Small-angle Taylor expansions near $\theta_i = 0$ and a deterministic orthonormal tangent fallback at the antipodal cut locus $\mathbf{S}_i' = -\mathbf{S}_i$ ensure smooth gradients everywhere, while the conditional target velocity $\mathbf{u}_{t,i} = \frac{d}{dt}\mathbf{S}_{t,i}$ is evaluated analytically from the singularity-free spherical interpolation derivative.

On periodic supercells with repeat vector $\mathbf{L}_{\mathrm{sc}} = (r_x, r_y, r_z)$, each initial draw $\mathbf{S}_0 \sim \operatorname{Unif}(S^2)^N$ is aligned against the reference ground state $\mathbf{S}^{\mathrm{ref}}$ over discrete lattice translations and the continuous Hamiltonian spin-symmetry group $G_{\mathrm{spin}}$. Specifically, $G_{\mathrm{spin}}$ equals $\mathrm{SO}(3)$ for isotropic zero-field systems, $\mathrm{SO}(2)$ for uniaxial systems around their verified symmetry axis, and $\{\mathbf{I}_3\}$ otherwise. Optimal alignment maximizes the inner product
\begin{equation}
\big(\boldsymbol{\Delta}^*(\mathbf{S}_0),\, \mathbf{R}^*(\mathbf{S}_0)\big) = \underset{\substack{\boldsymbol{\Delta}\in\mathbb{Z}_{r_x}\times\mathbb{Z}_{r_y}\times\mathbb{Z}_{r_z} \\ \mathbf{R}\in G_{\mathrm{spin}}}}{\arg\max} \sum_{\mathbf{r}, b} \mathbf{S}_0(\mathbf{r}, b)^\top \mathbf{R}\,\mathbf{S}^{\mathrm{ref}}\big((\mathbf{r} + \boldsymbol{\Delta})\bmod \mathbf{L}_{\mathrm{sc}},\, b\big),
\label{eq:s_fftalign}
\end{equation}
which is solved globally in a single pass via batched three-dimensional fast Fourier cross-covariance tensors $\mathbf{C}(\boldsymbol{\Delta}) \in \mathbb{R}^{3\times 3}$ across all $N_c$ lattice shifts, followed by vectorized Kabsch singular-value decomposition for $\mathrm{SO}(3)$ or closed-form polar maximization for $\mathrm{SO}(2)$.

\subsection{\label{sec:s2_2}Time embedding and equivariant interaction layers}
Flow time $t \in [0, 1]$ is encoded by a 32-dimensional geometric-frequency sinusoidal vector:
\begin{equation}
\begin{aligned}
&\boldsymbol{\phi}(t) = \big[\sin(2\pi\omega_0 t),\dots,\sin(2\pi\omega_{15} t),\; \cos(2\pi\omega_0 t),\dots,\cos(2\pi\omega_{15} t)\big]^\top \in \mathbb{R}^{32}, \\
&\omega_m = 100^{m/15} \qquad (m=0,\dots,15).
\end{aligned}
\label{eq:s_time}
\end{equation}
Given $\mathbf{h}_i$, $\mathbf{g}_i$, and $\mathbf{p}_i$ from Eqs.~(\ref{eq:heff}) and (\ref{eq:llg_basis}) of the main text together with the projected field $\tilde{\mathbf{B}}_{T,i} = P_{\mathbf{S}_i}(\tilde{\mathbf{B}}_i)$, the scalar node stream $\mathbf{h}_{s,i}^{(0)} \in \mathbb{R}^{H_s}$ ($H_s=96$) and tangent vector stream $\mathbf{V}_i^{(0)} \in \mathbb{R}^{H_v\times 3}$ ($H_v=24$) are initialized as
\begin{equation}
\begin{aligned}
&\mathbf{h}_{s,i}^{(0)} = \Phi_{\mathrm{in}}\!\Big(\big[\mathbf{S}_i^\top\mathbf{h}_i,\; \lVert\mathbf{g}_i\rVert_2,\; \lVert\mathbf{h}_i\rVert_2,\; \operatorname{Tr}(\tilde{\mathbf{K}}_i),\; \lVert\tilde{\mathbf{K}}_i\rVert_F,\; \mathbf{S}_i^\top\tilde{\mathbf{K}}_i\mathbf{S}_i,\; \lVert\tilde{\mathbf{B}}_i\rVert_2,\; \tilde{\mathbf{B}}_i^\top\mathbf{S}_i,\; \boldsymbol{\phi}(t)^\top\big]\Big), \\
&\mathbf{V}_i^{(0)} = \mathbf{W}_{\mathrm{in}}\big[\mathbf{g}_i,\, \mathbf{p}_i,\, \tilde{\mathbf{B}}_{T,i}\big]^\top,
\end{aligned}
\label{eq:s_stem}
\end{equation}
where $\Phi_{\mathrm{in}}$ is a two-layer SiLU multilayer perceptron ($40 \to 96 \to 96$) and $\mathbf{W}_{\mathrm{in}} \in \mathbb{R}^{H_v\times 3}$ is bias-free.

On each sparse directed edge $i\leftarrow j \in \mathcal{N}_{k_{\max}}(i)$ ($k_{\max}=24$, retaining symmetry-degenerate coordination-shell ties within a $10^{-6}$ relative Frobenius-norm tolerance), we define $\mathbf{f}_{ij} = \tilde{\mathbf{J}}^{\mathrm{dir}}_{ij}\mathbf{S}_j$ and decompose $\tilde{\mathbf{J}}^{\mathrm{dir}}_{ij}$ into its symmetric part $\tilde{\mathbf{J}}^{\mathrm{sym}}_{ij} = \frac{1}{2}(\tilde{\mathbf{J}}^{\mathrm{dir}}_{ij} + (\tilde{\mathbf{J}}^{\mathrm{dir}}_{ij})^\top)$ and antisymmetric part $\tilde{\mathbf{J}}^{\mathrm{anti}}_{ij} = \frac{1}{2}(\tilde{\mathbf{J}}^{\mathrm{dir}}_{ij} - (\tilde{\mathbf{J}}^{\mathrm{dir}}_{ij})^\top)$. These quantities form eight pairwise $\mathrm{SO}(3)$ invariants:
\begin{equation}
\begin{aligned}
\mathbf{e}_{ij}(\mathbf{S}) = \Big[&\mathbf{S}_i^\top\mathbf{S}_j,\; \mathbf{S}_i^\top\mathbf{f}_{ij},\; \mathbf{S}_i^\top\tilde{\mathbf{J}}^{\mathrm{sym}}_{ij}\mathbf{S}_j,\; \mathbf{S}_i^\top\tilde{\mathbf{J}}^{\mathrm{anti}}_{ij}\mathbf{S}_j, \\
&\lVert\mathbf{f}_{ij}\rVert_2,\; \lVert\tilde{\mathbf{J}}^{\mathrm{dir}}_{ij}\rVert_F,\; \tfrac{1}{3}\operatorname{Tr}(\tilde{\mathbf{J}}^{\mathrm{dir}}_{ij}),\; \lVert\tilde{\mathbf{J}}^{\mathrm{dir}}_{ij} - (\tilde{\mathbf{J}}^{\mathrm{dir}}_{ij})^\top\rVert_F\Big] \in \mathbb{R}^8.
\end{aligned}
\label{eq:s_edgeinv}
\end{equation}
At interaction layer $\ell \in \{0,1,2,3\}$, an edge multilayer perceptron ($200 \to 96 \to 144$) maps $[\mathbf{h}_{s,i}^{(\ell)}, \mathbf{h}_{s,j}^{(\ell)}, \mathbf{e}_{ij}(\mathbf{S})]$ to scalar messages and vector gates $[\mathbf{m}_{s,ij}^{(\ell)}, \mathbf{g}_{J,ij}^{(\ell)}, \mathbf{g}_{V,ij}^{(\ell)}]$. Aggregating $\mathbf{A}_{s,i}^{(\ell)} = \sum_{j\in\mathcal{N}_{k_{\max}}(i)} w_{ij}\mathbf{m}_{s,ij}^{(\ell)}$ alongside $\mathbf{A}_{v,i}^{(\ell)}$ from Eq.~(\ref{eq:message}) of the main text updates both streams via
\begin{equation}
\begin{aligned}
&\mathbf{h}_{s,i}^{(\ell+1)} = \mathrm{LN}\!\Big(\mathbf{h}_{s,i}^{(\ell)} + \Phi_{\mathrm{node}}^{(\ell)}\!\big(\big[\mathbf{h}_{s,i}^{(\ell)},\; \mathbf{A}_{s,i}^{(\ell)},\; \lVert\mathbf{V}_i^{(\ell)}\rVert_{2,\mathrm{row}},\; \lVert\mathbf{A}_{v,i}^{(\ell)}\rVert_{2,\mathrm{row}}\big]\big)\Big), \\
&\widetilde{\mathbf{V}}_i^{(\ell+1)} = \mathbf{V}_i^{(\ell)} + \operatorname{sigm}\!\big(\mathbf{W}_{\mathrm{gate}}^{(\ell)}\mathbf{h}_{s,i}^{(\ell+1)} + \mathbf{b}_{\mathrm{gate}}^{(\ell)}\big) \odot \Big(\mathbf{W}_{\mathrm{self}}^{(\ell)}\mathbf{V}_i^{(\ell)} + \mathbf{W}_{\mathrm{agg}}^{(\ell)}\mathbf{A}_{v,i}^{(\ell)}\Big), \\
&\mathbf{V}_{i,c}^{(\ell+1)} = P_{\mathbf{S}_i}\!\big(\widetilde{\mathbf{V}}_{i,c}^{(\ell+1)}\big) \qquad (c = 1,\dots,H_v).
\end{aligned}
\label{eq:s_layer}
\end{equation}
Here $\lVert\mathbf{V}_i^{(\ell)}\rVert_{2,\mathrm{row}} \equiv \big(\lVert\mathbf{V}_{i,c}^{(\ell)}\rVert_2\big)_{c=1}^{H_v} \in \mathbb{R}^{H_v}$ (and similarly $\lVert\mathbf{A}_{v,i}^{(\ell)}\rVert_{2,\mathrm{row}} \in \mathbb{R}^{H_v}$) denotes the channel-wise Euclidean norm vector, $\mathrm{LN}(\cdot)$ is scalar layer normalization, $\Phi_{\mathrm{node}}^{(\ell)}$ is a two-layer SiLU node perceptron ($240 \to 96 \to 96$), $\operatorname{sigm}(x) = (1 + e^{-x})^{-1}$, and $\mathbf{W}_{\mathrm{self}}^{(\ell)}, \mathbf{W}_{\mathrm{agg}}^{(\ell)} \in \mathbb{R}^{H_v\times H_v}$ are bias-free linear maps. Finally, the scalar modulation readout $(\alpha_i, \beta_i)$ in Eq.~(\ref{eq:head}) of the main text uses a two-layer SiLU head ($96 \to 48 \to 2$) initialized with zero terminal weights and $[0.5, 0.0]$ output bias, giving $295\,634$ trainable parameters in total.

\subsection{\label{sec:s2_3}Manifold optimization, hardware environment, and training dataset}
Following geodesic transport, $K$ terminal states are refined in parallel on $(S^2)^N$ along the full-graph projected gradient $\mathbf{g}_i^{(m)} = P_{\mathbf{S}_i^{(m)}}(\mathbf{h}_i(\mathbf{S}^{(m)}))$ using one of two scale-invariant Riemannian optimizers:
\begin{enumerate}
\item \textbf{Riemannian Barzilai--Borwein secant descent (abbreviated RBB in table headers and plot legends).} Starting from $\eta_0 = 0.35$, each trajectory executes two-point secant steps followed by spherical retraction \cite{barzilai1988,wen2013}:
\begin{equation}
\eta_m = \frac{\sum_{i=1}^N \lVert\mathbf{S}_i^{(m)} - \mathbf{S}_i^{(m-1)}\rVert_2^2}{\sum_{i=1}^N (\mathbf{S}_i^{(m)} - \mathbf{S}_i^{(m-1)})^\top (\mathbf{g}_i^{(m-1)} - \mathbf{g}_i^{(m)})}, \qquad
\mathbf{S}_i^{(m+1)} = \frac{\mathbf{S}_i^{(m)} + \eta_m\mathbf{g}_i^{(m)}}{\lVert\mathbf{S}_i^{(m)} + \eta_m\mathbf{g}_i^{(m)}\rVert_2},
\label{eq:s_rbb}
\end{equation}
for $80$--$200$ iterations (or 500 iterations in the disordered monolayer baseline) with monotone Armijo backtracking, safeguarded step bounds, and secant-history reset upon line-search rejection.
\item \textbf{Riemannian limited-memory quasi-Newton descent (abbreviated R-LBFGS in table headers and plot legends).} A batched two-loop quasi-Newton optimizer ($m_{\mathrm{hist}} = 10$) maintains per-trajectory curvature pairs transported via the Householder operator $\mathcal{T}$ [Eq.~(\ref{eq:s_explog})], coupled with Armijo backtracking, steepest-descent fallback upon rejection, and per-trajectory early stopping once $\big(\frac{1}{N}\sum_{i=1}^N \lVert\mathbf{g}_i^{(m)}\rVert_2^2\big)^{1/2} < \mathrm{tol}$. Iteration limits are set to 80 in scaling tests, 120 in crystal, external-field, and ablation tests, and 300 (for two-stage Flow4Spin) or 500 (for the standalone local-descent baseline) on the disordered monolayer suite.
\end{enumerate}

All network training, geodesic flow integration, Riemannian manifold optimization, and lattice-colored parallel annealing controls reported in this work were executed on a single NVIDIA RTX~4090~D GPU (24~GB VRAM), while sequential simulated annealing baselines and host-side Bloch--Bareiss lower-bound computations were executed in compiled C and Python/HiGHS on the host CPU (parallelized via OpenMP only across $K$ independent trajectories).

The 224-system training dataset ($190$ training and $34$ validation supercells, $48 \le N \le 576$; Table~\ref{tab:s_curriculum}) comprises 60 skyrmion-bearing lattices, 64 collinear ferromagnets, and 100 helical, kagome, or three-dimensional chiral supercells. Each reference ground state was obtained through multi-solver optimization combining uniform ferromagnetic alignment, single-$\mathbf{q}$ Bloch spiral projection, 32-start 500-iteration quasi-Newton descent, and multi-color simulated annealing ($1\,500$--$4\,000$ sweeps) across all 224 cells, augmented by periodic subcell tiling on 94 larger supercells (21 of which also include Eisenstein $C_6$ skyrmion-crystal seeds on frustrated triangular cells). Every reference state is audited against $\mathbb{Z}[i]$ Bareiss lower bounds and satisfies scale-normalized stationarity $\lVert\nabla_{\mathcal{M}} E\rVert_\infty / E_{\mathrm{scale}} \le 5.899\times 10^{-7}$.

\begin{table}[!htb]
\centering
\caption{\label{tab:s_curriculum}Composition of the training and validation dataset ($190$ training and $34$ validation supercells, $N \le 576$), listing instance counts, supercell geometries, physical interactions, reference-solver pools, and instances audited against $\mathbb{Z}[i]$ Bareiss lower bounds ($L_{\mathrm{exact}}$).}
\vspace{4pt}
\footnotesize
\begin{tabularx}{\textwidth}{>{\raggedright\arraybackslash}p{2.7cm}c>{\raggedright\arraybackslash}p{3.6cm}>{\raggedright\arraybackslash}X>{\raggedright\arraybackslash}p{3.5cm}c}
\toprule
Lattice family & Inst. & Supercells ($N$; count) & Physical interactions & Reference solvers & $L_{\mathrm{exact}}$ \\
\midrule
Two-dimensional chiral magnets & 80 & $12^2$ ($144$; 48), $16^2$ ($256$; 32) & 2D FM + Bloch or N\'eel DMI + $K_z$ + $B_z$ & Four-/five-solver (+ subcell tiling on $16^2$) & 80 \\
Frustrated triangular (small) & 60 & $12^2$ ($144$; 30), $18^2$ ($324$; 30) & Held-out $J_1$--$J_3$ + interfacial DMI & Four-/five-/six-solver (+ tiling, Eisenstein $C_6$ SkX on 18) & 60 \\
Frustrated triangular ($24^2$) & 32 & $24^2$ ($576$; 32) & Held-out multi-skyrmion $J_1$--$J_3$ + DMI & Five-/six-solver (+ tiling; Eisenstein $C_6$ SkX on 3) & 32 \\
Kagome antiferromagnets & 24 & $4^2\times 3$ ($48$; 16), $6^2\times 3$ ($108$; 8) & Kagome AFM frustration + DMI & Four-solver optimization & 24 \\
Three-dimensional chiral magnets & 28 & $6^3$ ($216$; 8), $8^3$ ($512$; 20) & Noncollinear 3D conical, bobber, and helices & Four-solver optimization & 28 \\
\bottomrule
\end{tabularx}
\end{table}

To ensure leak-free generalization on frustrated monolayers, the 92 triangular training Hamiltonians sample the four-dimensional $J_1$-normalized coupling box $\mathbf{r} = (J_2/J_1, J_3/J_1, D_1/J_1, K_z/J_1)$ over $[-0.30,-0.08]\times[-0.28,-0.08]$ $\times\,[0.04,0.16]\times[0.02,0.08]$ while excluding an $\ell_\infty \ge 0.025$ neighborhood around benchmark monolayer parameters (achieving a minimum distance $\min \ell_\infty = 0.030$ from fcc-$\mathrm{Pd/Fe/Ir(111)}$ at $\mathbf{r} = (-0.172,-0.187,0.069,0.049)$). Architectural and training hyperparameters are summarized in Table~\ref{tab:s_arch}.

\begin{table}[!htb]
\centering
\caption{\label{tab:s_arch}Flow4Spin velocity-network architecture, two-stage training schedule, and inference hyperparameters.}
\vspace{4pt}
\footnotesize
\begin{tabularx}{\textwidth}{>{\raggedright\arraybackslash}p{2.2cm}>{\raggedright\arraybackslash}p{2.6cm}>{\raggedright\arraybackslash}X>{\raggedright\arraybackslash}p{3.8cm}}
\toprule
Module category & Parameter or channel & Mathematical specification & Functional role \\
\midrule
Network capacity & Widths \& depth & $H_s=96$, $H_v=24$, $L=4$ ($295\,634$ trainable parameters) & Fixed-width backbone transferring up to $1500^2$ ($2.25\times 10^6$ spins) \\
Node scalar stem & $8 + 32 = 40$ scalars & $\mathbf{S}_i^\top\mathbf{h}_i$, $\lVert\mathbf{g}_i\rVert_2$, $\lVert\mathbf{h}_i\rVert_2$, $\operatorname{Tr}(\tilde{\mathbf{K}}_i)$, $\lVert\tilde{\mathbf{K}}_i\rVert_F$, $\mathbf{S}_i^\top\tilde{\mathbf{K}}_i\mathbf{S}_i$, $\lVert\tilde{\mathbf{B}}_i\rVert_2$, $\tilde{\mathbf{B}}_i^\top\mathbf{S}_i$ plus 32-dim $\boldsymbol{\phi}(t)$ & $\mathrm{SO}(3)$-invariant local energy, field, biaxial anisotropy, and Zeeman features \\
Node tangent stem & 3 tangent bases & $[\mathbf{g}_i,\, \mathbf{p}_i,\, P_{\mathbf{S}_i}(\tilde{\mathbf{B}}_i)] \mapsto \mathbf{V}_i^{(0)} \in \mathbb{R}^{24\times 3}$ (bias-free linear map) & Supplies Gilbert damping, Larmor precession, and tangent field \\
Sparse edge gates & 8 invariants on $\mathcal{N}_{24}$ & Dynamic $[\mathbf{S}_i^\top\mathbf{S}_j,\, \mathbf{S}_i^\top\mathbf{f}_{ij},\, \mathbf{S}_i^\top\tilde{\mathbf{J}}^{\mathrm{sym}}_{ij}\mathbf{S}_j$, $\mathbf{S}_i^\top\tilde{\mathbf{J}}^{\mathrm{anti}}_{ij}\mathbf{S}_j,\, \lVert\mathbf{f}_{ij}\rVert_2]$ and static $[\lVert\tilde{\mathbf{J}}^{\mathrm{dir}}_{ij}\rVert_F$, $\frac{1}{3}\operatorname{Tr}(\tilde{\mathbf{J}}^{\mathrm{dir}}_{ij}),\, \lVert\tilde{\mathbf{J}}^{\mathrm{dir}}_{ij}-(\tilde{\mathbf{J}}^{\mathrm{dir}}_{ij})^\top\rVert_F]$ & Separates signed symmetric exchange from signed chiral DMI energy \\
Two-stage training & Flow matching + rollout & Pretraining: 120 epochs, $t\sim\operatorname{Unif}(0,0.99)$, AdamW \cite{loshchilov2019} learning rate $2\times 10^{-3}\to 10^{-4}$, $K=16$; Energy rollout: 40 epochs, learning rate $3\times 10^{-4}\to 3\times 10^{-5}$, $K=6$ ($K=3$ for $N\ge 400$), 12 geodesic steps, $\lambda_{\mathrm{CFM}}=0.15$; $\operatorname{Unif}(S^2)^N$ + global $\mathrm{SO}(3)$ augmentation & Checkpoint selected at epoch 150 (rollout epoch 30; normalized validation excess $2.398\times 10^{-3}$, unrefined flow excess $0.056\ \mathrm{meV/site}$; total training time $\sim 58\ \mathrm{min}$ [$3\,487\ \mathrm{s}$]) \\
Inference \& refinement & 16 geodesic steps + local descent & $\Delta t = 1/16$; radial cap $v_{\max}=12$; batched secant (80--200 iterations) or quasi-Newton ($m_{\mathrm{hist}}=10$, 80--120 iterations on scaling/crystal/field suites; 300/500 iterations on disordered suite) refinement & Crosses topological barriers via learned velocity and relaxes local angular residuals \\
\bottomrule
\end{tabularx}
\end{table}

\begin{figure}[!htb]
\centering
\includegraphics[width=0.90\textwidth]{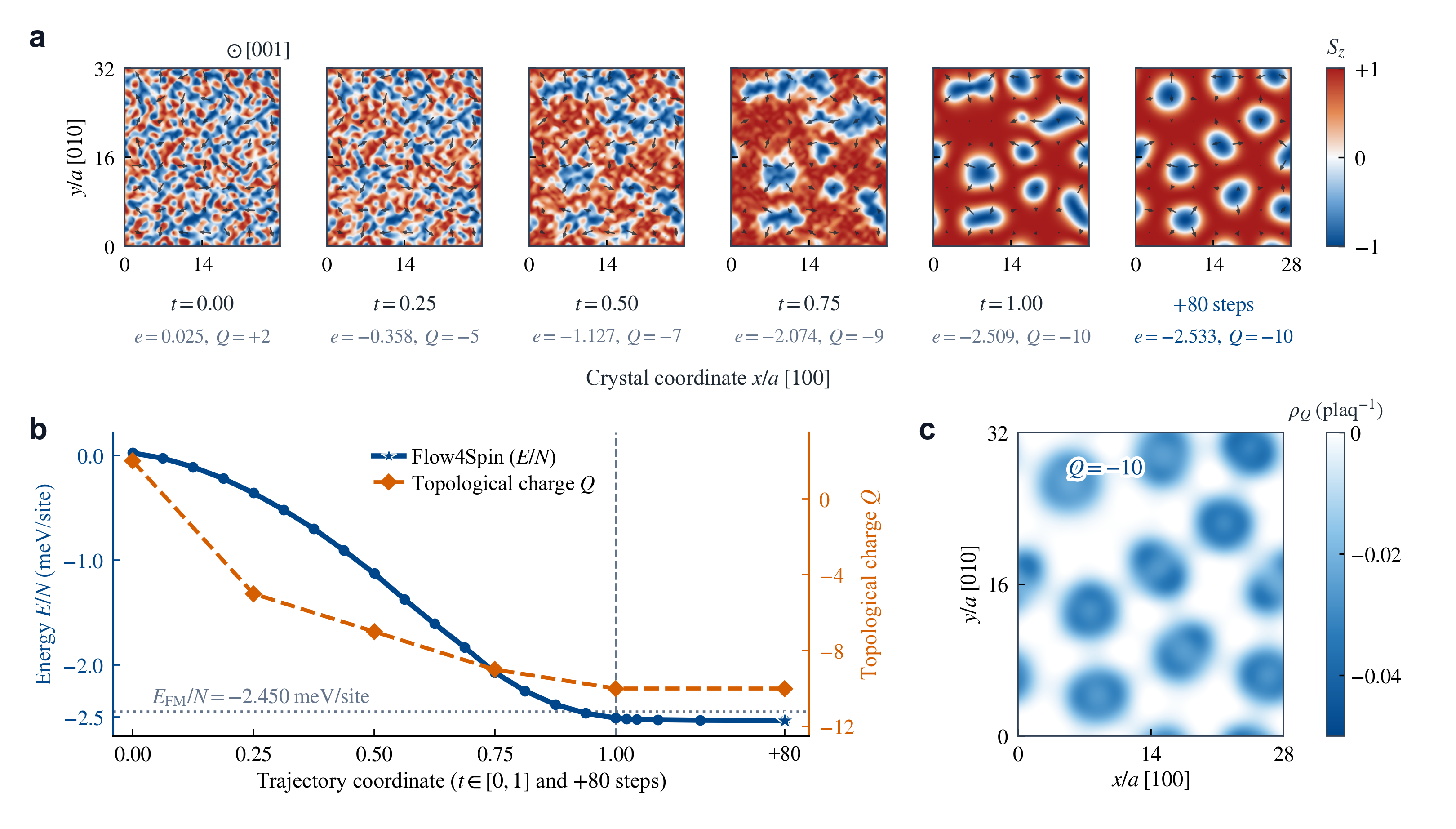}
\caption{\label{fig:s_evo}Geodesic transport from a paramagnetic initialization into a commensurate skyrmion crystal on a $28\times 32$ chiral N\'eel film ($D=1$, $B_z=0.45\ \mathrm{meV}$, $N=896$). (a)~Snapshots of out-of-plane magnetization $S_z(\mathbf{r})$ across the 16 geodesic steps ($t=0 \to 1$) and subsequent 80-step secant refinement. (b)~Evolution of per-site energy $E(t)/N$ and Berg--L\"uscher topological charge $Q(t)$. (c)~Topological charge density $\rho_Q(\mathbf{r})$.}
\end{figure}

Figure~\ref{fig:s_evo} illustrates the resulting 16-step geodesic transport and subsequent 80-step secant refinement from a paramagnetic draw into an ordered skyrmion crystal on a commensurate $28\times 32$ chiral N\'eel film.

\FloatBarrier
\section{\label{sec:s3}Bloch Semidefinite Relaxation, \texorpdfstring{$\mathbb{Z}[i]$}{Z[i]} Bareiss Certification, and Cluster Diagnostics}

\subsection{\label{sec:s3_1}Bloch semidefinite relaxation and single-\texorpdfstring{$\mathbf{q}$}{q} spiral projection}
To construct a solver-independent lower bound on the global minimum $E^*$, we extend Max-Cut and orthogonal Grothendieck semidefinite relaxations \cite{goemans1995,briet2010,bandeira2016} to three-dimensional vector spins coupled to arbitrary cell-periodic Zeeman fields. Stack the spin configuration and local fields as $\mathbf{s} = [\mathbf{S}_1^\top,\dots,\mathbf{S}_N^\top]^\top \in \mathbb{R}^{3N}$ and $\mathbf{b} = [\mathbf{B}_1^\top,\dots,\mathbf{B}_N^\top]^\top \in \mathbb{R}^{3N}$, and assemble the $3N\times 3N$ coupling matrix $\mathbf{Q}$ with off-diagonal blocks $\mathbf{Q}_{ij} = \mathbf{J}_{ij}$, $\mathbf{Q}_{ji} = \mathbf{J}_{ij}^\top$ ($i<j$) and diagonal blocks $\mathbf{Q}_{ii} = -2\mathbf{K}_i$. Introducing a homogenizing scalar $s_0 \in \{\pm 1\}$ and lifting $[s_0;\mathbf{s}]$ to the positive semidefinite cone $\widetilde{\mathbf{X}} = [s_0;\mathbf{s}][s_0;\mathbf{s}]^\top \succeq 0$ subject to $\widetilde{X}_{00}=1$ and per-site spherical trace constraints $\operatorname{Tr}(\mathbf{X}_{ii}) = 1$ generalizes Luttinger--Tisza \cite{luttinger1946} and Lyons--Kaplan \cite{lyons1960} theory to multi-sublattice tensors in external fields. For any dual multipliers $(\boldsymbol{\lambda}\in\mathbb{R}^N, \mu\in\mathbb{R})$, enforcing $\sum_{i=1}^N \lambda_i\lVert\mathbf{S}_i\rVert_2^2 = \sum_{i=1}^N \lambda_i$ yields the Lagrangian identity
\begin{equation}
E(\mathbf{S}) - \left(E_{\mathrm{offset}} + \frac{1}{2}\sum_{i=1}^N \lambda_i + \mu\right) = \frac{1}{2}\begin{bmatrix} 1 \\ \mathbf{s} \end{bmatrix}^\top \begin{bmatrix} -2\mu & -\mathbf{b}^\top \\ -\mathbf{b} & \mathbf{Q} - \operatorname{Diag}(\boldsymbol{\lambda})\otimes\mathbf{I}_3 \end{bmatrix} \begin{bmatrix} 1 \\ \mathbf{s} \end{bmatrix}.
\label{eq:s_duality}
\end{equation}

On a periodic supercell ($N = N_c B$, $\mathbf{L}_{\mathrm{sc}} = (r_x,r_y,r_z)$) with pairwise translation kernels $\boldsymbol{\mathcal{J}}_{ab}(\mathbf{d}) \in \mathbb{R}^{3\times 3}$ normalized such that $E_{\mathrm{pair}}(\mathbf{S}) = \frac{1}{2}\sum_{\mathbf{r},a,b,\mathbf{d}}\mathbf{S}_{\mathbf{r},a}^\top\boldsymbol{\mathcal{J}}_{ab}(\mathbf{d})\mathbf{S}_{\mathbf{r}+\mathbf{d},b}$ and a cell-periodic field $\mathbf{b} = \mathbf{1}_{N_c}\otimes\mathbf{b}_{\mathrm{cell}}$, translational invariance restricts the site multipliers to sublattice-dependent constants $\lambda_{\mathbf{r},a} = \lambda_a$. Applying the unitary Bloch transform over wavevectors $\mathbf{q} \in \mathcal{Q} = \mathbb{Z}_{r_x}\times\mathbb{Z}_{r_y}\times\mathbb{Z}_{r_z}$ block-diagonalizes $\mathbf{Q}$ into $N_c$ independent $3B\times 3B$ Hermitian blocks:
\begin{equation}
\widehat{\mathbf{Q}}_{ab}(\mathbf{q}) = \frac{1}{2}\sum_{\mathbf{d}\in\Lambda}\Big[\boldsymbol{\mathcal{J}}_{ab}(\mathbf{d})e^{i2\pi\mathbf{q}\cdot(\mathbf{d}\oslash\mathbf{L}_{\mathrm{sc}})} + \boldsymbol{\mathcal{J}}_{ba}^\top(\mathbf{d})e^{-i2\pi\mathbf{q}\cdot(\mathbf{d}\oslash\mathbf{L}_{\mathrm{sc}})}\Big] - 2\delta_{ab}\mathbf{K}_a,
\label{eq:s_bloch_q}
\end{equation}
where $\mathbf{d}\oslash\mathbf{L}_{\mathrm{sc}} \equiv (d_x/r_x, d_y/r_y, d_z/r_z)^\top$. Because $\mathbf{b}_{\mathrm{cell}}$ couples exclusively to the $\mathbf{q}=\mathbf{0}$ sector, Eq.~(\ref{eq:s_duality}) reduces to a dual semidefinite program over only $B+1$ scalar multipliers $(\boldsymbol{\lambda}\in\mathbb{R}^B, \mu\in\mathbb{R})$:
\begin{equation}
\begin{aligned}
&L_{\mathrm{SDP}}^{\mathrm{tot}} = \max_{\boldsymbol{\lambda},\mu}\; E_{\mathrm{offset}} + \frac{N_c}{2}\sum_{a=1}^B \lambda_a + \mu \\
&\text{subject to}\quad
\begin{bmatrix}
-2\mu & -\sqrt{N_c}\,\mathbf{b}_{\mathrm{cell}}^\top \\
-\sqrt{N_c}\,\mathbf{b}_{\mathrm{cell}} & \widehat{\mathbf{Q}}(\mathbf{0}) - \operatorname{Diag}(\boldsymbol{\lambda})\otimes\mathbf{I}_3
\end{bmatrix} \succeq 0, \\
&\phantom{\text{subject to}\quad}
\widehat{\mathbf{Q}}(\mathbf{q}) - \operatorname{Diag}(\boldsymbol{\lambda})\otimes\mathbf{I}_3 \succeq 0 \qquad (\forall\,\mathbf{q} \in \mathcal{Q}\setminus\{\mathbf{0}\}).
\end{aligned}
\label{eq:s_sdp}
\end{equation}
We solve Eq.~(\ref{eq:s_sdp}) via minimum-eigenvalue cutting planes using the dual-simplex solver HiGHS \cite{helmberg2000,huangfu2018} to obtain $L_{\mathrm{SDP}}^{\mathrm{tot}} \le E^*$ and $L_{\mathrm{SDP}} \equiv L_{\mathrm{SDP}}^{\mathrm{tot}}/N \le E^*/N$ (for $B=1$, Schur-complement elimination of $\mu$ simplifies Eq.~(\ref{eq:s_sdp}) to a one-dimensional concave maximization over $\lambda$). Projecting the softest Bloch eigenmode $\operatorname{Re}(e^{i 2\pi\mathbf{q}^*\cdot(\mathbf{r}\oslash\mathbf{L}_{\mathrm{sc}})}\boldsymbol{\psi}_{0,a})$ onto $S^2$, with conical canting along $\hat{\mathbf{b}}_a$ when $\mathbf{b}_{\mathrm{cell}}\neq\mathbf{0}$, defines the analytical single-$\mathbf{q}$ spiral baseline.

\subsection{\label{sec:s3_2}Rational interval enclosures and Bareiss verification}
Numerical dual multipliers $(\boldsymbol{\lambda},\mu)$ from the cutting-plane solver are converted into an exact rational lower bound through three algebraic steps:
\begin{enumerate}
\item \textbf{Dyadic rationalization and $\ell_1$ quantization bound.} Every numerical entry of $\boldsymbol{\mathcal{J}}_{ab}(\mathbf{d})$, $\mathbf{K}_a$, and $\mathbf{b}_{\mathrm{cell}}$ is lifted to its exact dyadic rational value in $\mathbb{Q}$ and quantized over an integer denominator $S_{\mathrm{q}}$ (default $S_{\mathrm{q}} = 10^6$) alongside inward-shifted integer multipliers $(\hat{\lambda}_a, \hat{\mu}) \in \mathbb{Z}^B\times\mathbb{Z}$. Because $\lvert S_i^\alpha S_j^\beta\rvert \le 1$ and $\lvert S_i^\alpha\rvert \le 1$, the maximum quantization discrepancy per unit cell is bounded rigorously by
\begin{equation}
\begin{aligned}
\varepsilon_{\mathrm{quant}} ={}& \frac{1}{2}\sum_{\mathbf{d},a,b,\alpha,\beta}\!\left\lvert\mathcal{J}_{a\alpha,b\beta}^{\mathbb{Q}}(\mathbf{d}) - \frac{\hat{\mathcal{J}}_{a\alpha,b\beta}(\mathbf{d})}{S_{\mathrm{q}}}\right\rvert \\
&+ \sum_{a=1}^B\sum_{\alpha,\beta=1}^3\!\left\lvert K_{a,\alpha\beta}^{\mathbb{Q}} - \frac{\hat{K}_{a,\alpha\beta}}{S_{\mathrm{q}}}\right\rvert + \sum_{a=1}^B\sum_{\alpha=1}^3\!\left\lvert B_{a,\alpha}^{\mathbb{Q}} - \frac{\hat{B}_{a,\alpha}}{S_{\mathrm{q}}}\right\rvert.
\end{aligned}
\label{eq:s_qerr}
\end{equation}
\item \textbf{Outward rational trigonometric enclosures and Gershgorin shift.} Using a 35-digit rational bracket of $\pi$ and alternating Taylor remainder bounds at denominator $T_2 = 2T_{\mathrm{trig}} = 2\times 10^9$, all Bloch phase factors and $\sqrt{N_c}$ are enclosed within integer midpoint-radius intervals. Scaling each quantized block by $S_{\mathrm{q}}T_2$ produces a Gaussian-integer matrix $\widehat{\mathbf{M}}_{\mathbf{q}} \in \mathbb{Z}[i]^{d_{\mathbf{q}}\times d_{\mathbf{q}}}$ ($d_{\mathbf{q}} \in \{3B, 3B+1\}$) together with directed row and column uncertainty radii $R_u^{\mathrm{row}}(\mathbf{q})$ and $R_u^{\mathrm{col}}(\mathbf{q})$. Shifting the Hermitian sum $\widehat{\mathbf{M}}_{2,\mathbf{q}} = \widehat{\mathbf{M}}_{\mathbf{q}} + \widehat{\mathbf{M}}_{\mathbf{q}}^\dagger$ inward by $\rho_{\mathbf{q}} = \max_u\big(R_u^{\mathrm{row}}(\mathbf{q}) + R_u^{\mathrm{col}}(\mathbf{q})\big) + 1$ defines $\mathbf{C}^{(1)} = \widehat{\mathbf{M}}_{2,\mathbf{q}} - \rho_{\mathbf{q}}\mathbf{I}_{d_{\mathbf{q}}}$. By Gershgorin's circle theorem \cite{gershgorin1931}, $\mathbf{C}^{(1)} \succ 0$ implies strict positive definiteness of the exact irrational Bloch matrix.
\item \textbf{Division-free Bareiss elimination over $\mathbb{Z}[i]$.} Strict positive definiteness of $\mathbf{C}^{(1)}$ is certified purely in unbounded integer arithmetic via division-free Bareiss elimination \cite{bareiss1968}:
\begin{equation}
C_{uv}^{(p+1)} = \frac{C_{pp}^{(p)} C_{uv}^{(p)} - C_{up}^{(p)} C_{pv}^{(p)}}{C_{p-1,p-1}^{(p-1)}} \in \mathbb{Z}[i] \quad (p < u, v \le d_{\mathbf{q}}), \qquad C_{pp}^{(p)} > 0 \quad (p=1,\dots,d_{\mathbf{q}}),
\label{eq:s_bareiss}
\end{equation}
initialized with $C_{0,0}^{(0)} := 1$ ($\mathcal{O}(B^3)$ exact integer operations per wavevector). Positivity of every real integer pivot $C_{pp}^{(p)} > 0$ across all $\mathbf{q} \in \mathcal{Q}$ certifies by weak duality the exact rational lower bound
\begin{equation}
L_{\mathrm{exact}}^{\mathrm{tot}} = E_{\mathrm{offset}}^{\mathbb{Q}} + \frac{N_c}{2S_{\mathrm{q}}}\sum_{a=1}^B \hat{\lambda}_a + \frac{\hat{\mu}}{S_{\mathrm{q}}} - N_c\,\varepsilon_{\mathrm{quant}} - \varepsilon_{\mathrm{edge}} \le E^*,
\label{eq:s_lexact}
\end{equation}
where $\varepsilon_{\mathrm{edge}} \ge 0$ accounts for any graph-versus-kernel discrepancy ($\varepsilon_{\mathrm{edge}} = 0$ on exact periodic supercells). Rounding $L_{\mathrm{exact}} \equiv L_{\mathrm{exact}}^{\mathrm{tot}}/N$ outward toward $-\infty$ yields the guaranteed per-site lower bound, carrying a nominal offset of $\approx 5\times 10^{-6}\ \mathrm{meV/site}$ due to the $10^{-5}\ \mathrm{meV}$ safety shift on the dual multipliers.
\end{enumerate}

\subsection{\label{sec:s3_3}Local-cluster relaxation diagnostics}
Finite-field multi-$\mathbf{q}$ skyrmion crystals (Secs.~\ref{sec:s5} and \ref{sec:s6}), clean periodic frustrated $\mathrm{Pd/Fe/Ir(111)}$, and zero-field multi-sublattice $\mathrm{FeP}$ exhibit residual sub-percent to one-percent primal--dual gaps because superpositions of multiple Bloch modes or inequivalent sublattice amplitudes cannot simultaneously satisfy unit-length constraints on every site. To test whether local multi-spin constraints tighten these bounds, we evaluated a convex Hamiltonian-splitting bound parameterized by $\zeta \in [0, 1]$ over translated $m$-spin clusters $\mathcal{C}$ ($m \le 4$):
\begin{equation}
E^* \ge L_{\mathrm{SDP}}^{\mathrm{tot}}\!\big(E - \zeta E_{\mathrm{tiled}}\big) + \zeta N_c E_{\mathrm{RLT}}(\mathcal{C}),
\label{eq:s_rlt}
\end{equation}
where $E_{\mathrm{RLT}}(\mathcal{C})$ solves a $(3m+1)\times(3m+1)$ cluster semidefinite program via Clarabel \cite{goulart2024} augmented with $\mathrm{SO}(3)$-covariant first-order reformulation--linearization inequalities $(1 \pm \hat{\mathbf{u}}^\top\mathbf{S}_i)(1 \pm \hat{\mathbf{u}}^\top\mathbf{S}_j) \ge 0$ along intrinsic Hamiltonian axes $\hat{\mathbf{u}}$. Although this composite bound strictly tightens finite-field frustrated $J_1$--$J_2$ plaquette models ($\zeta^* > 0$), first-order pairwise cuts remain inactive at zero field ($\mathrm{FeP}$) and yield $\zeta^* = 0$ on finite-field skyrmion crystals and $\mathrm{Pd/Fe/Ir(111)}$. Closing multi-$\mathbf{q}$ spherical-constraint gaps therefore requires higher-order moment relaxations \cite{lasserre2001} over multi-cell clusters.

\FloatBarrier
\section{\label{sec:s4}Disordered Frustrated Monolayer Benchmarks}

This section compiles the disordered-monolayer benchmarks, matched refinement and parallel-annealing controls, and trajectory diagnostics supporting Figure~\ref{fig:frustrated} and Sec.~\ref{sec:frustrated} of the main text. All disordered lattices retain toroidal boundary conditions on the Bravais grid while breaking translational invariance. Two disorder protocols are studied on fcc-$\mathrm{Pd/Fe/Ir(111)}$: (i)~random pinning disorder, combining $\pm 15\%$ Gaussian bond dispersion (clipped to $[0.4, 1.6]$), sitewise uniaxial anisotropy ($\sigma_{K_z} = 0.350\ \mathrm{meV}$), and local perpendicular fields ($\sigma_{B_z} = 0.400\ \mathrm{meV}$); and (ii)~10\% random site vacancies, removing 10\% of magnetic atoms together with incident bonds and local fields while retaining $1/N$ per-site energy normalization ($0.9N$ active spins).

Table~\ref{tab:s_pdfeir_ladder} reports mean energies and runtimes across 13 six-solver benchmark graphs, alongside the $96^2$ vacancy benchmark included in Figure~\ref{fig:regime}(d) of the main text. Five baselines (unrefined 16-step geodesic transport, 500-step secant and quasi-Newton descent on GPU, and sequential host-CPU simulated annealing budgeted at 350 and 3,000 sweeps with two over-relaxation sweeps per temperature step under a logarithmic quench $T_{\mathrm{start}} = 1.5 E_{\mathrm{scale}} \to T_{\mathrm{end}} = 10^{-4} E_{\mathrm{scale}}$ on compressed-sparse-row graphs) are compared alongside two-stage Flow4Spin (16 geodesic steps plus up to 300 quasi-Newton iterations on GPU).

\begin{table}[!htb]
\centering
\caption{\label{tab:s_pdfeir_ladder}Quenched-disorder fcc-$\mathrm{Pd/Fe/Ir(111)}$ monolayer benchmarks across 13 six-solver graphs. Entries report ensemble mean energy in $\mathrm{meV/site}$ (nominal $1/N$ normalization) followed in parentheses by total wall-clock runtime in seconds from matched uniform initializations for GPU unrefined 16-step geodesic transport ($E_{\mathrm{Flow}}$), two-stage GPU Flow4Spin with quasi-Newton refinement ($E_{\mathrm{Flow+RL}}$, runtime including graph construction), GPU 500-step secant descent ($E_{\mathrm{RBB}}$), GPU 500-step quasi-Newton descent ($E_{\mathrm{RL}}$), and 350- or 3,000-sweep sequential host-CPU simulated annealing ($E_{\mathrm{MC350}}$ and $E_{\mathrm{MC3k}}$).}
\vspace{4pt}
\scriptsize
\setlength{\tabcolsep}{3pt}
\resizebox{\textwidth}{!}{%
\begin{tabular}{@{}lrrrrrr@{}}
\toprule
System ($K$) & $E_{\mathrm{Flow}}$ (s) & $E_{\mathrm{Flow+RL}}$ (s) & $E_{\mathrm{RBB}}$ (s) & $E_{\mathrm{RL}}$ (s) & $E_{\mathrm{MC350}}$ (s) & $E_{\mathrm{MC3k}}$ (s) \\
\midrule
\multicolumn{7}{@{}l}{\textit{Microscopic-to-mesoscopic pinning-disordered fcc-$\mathrm{Pd/Fe/Ir(111)}$ scaling ladder ($18^2$--$1500^2$, $N=324$--$2.250\times 10^6$)}} \\
$18^2$ pin. ($4$) & $-30.921$ ($0.129$) & $-31.028$ ($3.100$) & $-30.782$ ($0.522$) & $-30.865$ ($4.919$) & $-31.083$ ($0.039$) & $-31.112$ ($0.328$) \\
$24^2$ pin. ($4$) & $-30.607$ ($0.129$) & $-30.680$ ($3.109$) & $-30.425$ ($0.550$) & $-30.464$ ($5.007$) & $-30.653$ ($0.068$) & $-30.793$ ($0.581$) \\
$48^2$ pin. ($4$) & $-30.414$ ($0.391$) & $-30.494$ ($3.632$) & $-30.275$ ($0.699$) & $-30.298$ ($5.417$) & $-30.470$ ($0.274$) & $-30.558$ ($2.353$) \\
$96^2$ pin. ($4$) & $-30.510$ ($1.423$) & $-30.588$ ($5.762$) & $-30.365$ ($1.342$) & $-30.430$ ($7.186$) & $-30.582$ ($1.090$) & $-30.652$ ($9.341$) \\
$240^2$ pin. ($4$) & $-30.546$ ($8.818$) & $-30.617$ ($21.203$) & $-30.417$ ($6.162$) & $-30.471$ ($20.177$) & $-30.604$ ($6.817$) & $-30.680$ ($58.389$) \\
$480^2$ pin. ($1$) & $-30.522$ ($8.088$) & $-30.597$ ($14.195$) & $-30.389$ ($2.871$) & $-30.436$ ($8.454$) & $-30.574$ ($34.218$) & $-30.654$ ($293.419$) \\
$960^2$ pin. ($1$) & $-30.521$ ($32.560$) & $-30.597$ ($52.832$) & $-30.384$ ($10.750$) & $-30.436$ ($26.631$) & $-30.579$ ($147.455$) & $-30.657$ ($1265.094$) \\
$1500^2$ pin. ($1$) & $-30.522$ ($79.815$) & $-30.597$ ($137.931$) & $-30.385$ ($26.056$) & $-30.434$ ($79.189$) & $-30.578$ ($360.117$) & $-30.658$ ($3083.084$) \\
\midrule
\multicolumn{7}{@{}l}{\textit{Independent 10\%-vacancy realizations on $48^2$ fcc-$\mathrm{Pd/Fe/Ir(111)}$ ($K=8$)}} \\
$48^2$ 10\% vac., R1 ($8$) & $-25.274$ ($0.578$) & $-25.734$ ($3.890$) & $-25.707$ ($0.738$) & $-25.724$ ($5.530$) & $-25.728$ ($0.248$) & $-25.742$ ($2.120$) \\
$48^2$ 10\% vac., R2 ($8$) & $-25.275$ ($0.577$) & $-25.728$ ($3.901$) & $-25.688$ ($0.738$) & $-25.715$ ($5.498$) & $-25.718$ ($0.247$) & $-25.738$ ($2.118$) \\
$48^2$ 10\% vac., R3 ($8$) & $-25.330$ ($0.576$) & $-25.747$ ($3.887$) & $-25.721$ ($0.724$) & $-25.744$ ($5.553$) & $-25.738$ ($0.247$) & $-25.766$ ($2.119$) \\
\midrule
\multicolumn{7}{@{}l}{\textit{Extended multi-trajectory pinning benchmarks on fcc-$\mathrm{Pd/Fe/Ir(111)}$ ($48^2$ and $72^2$)}} \\
$48^2$ pin., ext. ($8$) & $-30.467$ ($0.694$) & $-30.536$ ($4.103$) & $-30.360$ ($0.751$) & $-30.399$ ($5.719$) & $-30.524$ ($0.275$) & $-30.617$ ($2.351$) \\
$72^2$ pin., ext. ($4$) & $-30.391$ ($0.808$) & $-30.472$ ($4.529$) & $-30.280$ ($0.967$) & $-30.328$ ($6.188$) & $-30.475$ ($0.612$) & $-30.559$ ($5.254$) \\
\bottomrule
\end{tabular}}
\end{table}

\begin{itemize}
\item \textbf{Mesoscopic pinning ladder (rows 1--8):} Across eight pinning-disordered lattices from $18^2$ ($N=324$) to $1500^2$ ($N = 2.25\times 10^6$), geodesic transport alone achieves lower mean energy than both 500-step local optimizers at every scale. Because $K=4$ trajectories run concurrently across four host CPU threads for $L \le 240$ whereas $K=1$ is used for $L \ge 480$, sequential CPU annealing time equals single-trajectory sweep time at both $48^2$ and $1500^2$ (growing $>1\,300$-fold as cache spillover sets in), while GPU neural transport time drops across the $K=4 \to 1$ transition between $240^2$ and $480^2$. Flow4Spin also attains lower mean energy than unpolished 350-sweep sequential CPU annealing on seven of eight scales ($24^2$--$1500^2$) while running $2.4\times$--$2.8\times$ faster across $480^2$--$1500^2$.
\item \textbf{10\%-vacancy realizations (rows 9--11):} Across three $48^2$ vacancy masks ($K=8$), 10\% site dilution breaks $1 - 0.9^{18} = 85\%$ of 18-neighbor coordination shells and weakens pairwise exchange frustration ($p^2 = 0.81$) relative to single-site Zeeman and anisotropy terms ($p = 0.90$). Quasi-Newton refinement relaxes the $\sim 0.42\ \mathrm{meV/site}$ vacancy-boundary strain of unrefined transport, reaching statistical parity with 500-step quasi-Newton descent (paired Wilcoxon $p = 0.250, 0.078,$ and $0.383$) and with $+z$ ferromagnetic initialization followed by quasi-Newton relaxation ($-25.730, -25.724,$ and $-25.761\ \mathrm{meV/site}$ on Real.~1--3, $-25.750\ \mathrm{meV/site}$ at $72^2$, and $-25.753\ \mathrm{meV/site}$ at $96^2$).
\item \textbf{Multi-trajectory pinning diagnostics (rows 12--13):} Higher-statistics pinning runs at $48^2$ ($K=8$) and $72^2$ ($K=4$) provide the relaxation curves and topological-charge maps in Figures~\ref{fig:frustrated}(b)--\ref{fig:frustrated}(d) of the main text, confirming energetic gains over both 500-step local baselines.
\end{itemize}

Table~\ref{tab:s_p002_parity} isolates post-processing and parallel-hardware effects from identical initial spin configurations $\mathbf{S}_0$ by appending 300-iteration GPU quasi-Newton refinement to (i)~350-sweep sequential host-CPU annealing (re-run from $\mathbf{S}_0$ with an independent thermal random-number stream) and (ii)~nine-color GPU parallel annealing on three-shell triangular grids (at 50, 350, and 3,000 sweeps). Polishing 350-sweep sequential CPU annealing removes $\sim 0.024$--$0.040\ \mathrm{meV/site}$ of finite-temperature fluctuation across $48^2$--$960^2$ (with small-size thermal-seed variance from the independent annealing stream accounting for the $+0.009\ \mathrm{meV/site}$ upward shift at $18^2$ and $-0.080\ \mathrm{meV/site}$ drop at $24^2$ relative to Table~\ref{tab:s_pdfeir_ladder}), placing its energy slightly below Flow4Spin while running slightly faster up to $240^2$ and $2.7\times$--$3.0\times$ slower across $480^2$--$960^2$. On the GPU, nine-color parallel annealing exploits the exact independent-set decomposition $(x\bmod 3)+3(y\bmod 3)$ of three-shell triangular Bravais lattices: 50 sweeps with refinement remains higher in energy than Flow4Spin across all eight scales, 350 sweeps with refinement matches or slightly lowers Flow4Spin energy and runs faster for $L \ge 240$ while remaining slower for $L \le 96$, and 3,000 sweeps with refinement reaches deeper pinned minima at roughly $2.7\times$ the extrapolated $1500^2$ runtime. Unlike lattice-colored annealing, the learned velocity field requires no independent-set decomposition and applies unchanged to multi-sublattice crystals ($\bar{d}\le 539$) and irregular device graphs.

\begin{table}[!htb]
\centering
\caption{\label{tab:s_p002_parity}Hardware- and post-processing-matched simulated-annealing parity controls from identical initial spins $\mathbf{S}_0$. All columns append 300-iteration GPU quasi-Newton refinement (``+RL'') to 350-sweep sequential host-CPU annealing (CPU MC~350 + RL, re-run with an independent thermal RNG stream from $\mathbf{S}_0$) or specialized nine-color GPU parallel triangular-lattice annealing (9c GPU MC at 50, 350, and 3,000 sweeps). Entries give ensemble mean energy ($\mathrm{meV/site}$) with total wall-clock runtime ($\mathrm{s}$) in parentheses; ``est.'' denotes runtimes linearly extrapolated from 5-sweep per-step timings plus measured refinement overhead.}
\vspace{4pt}
\scriptsize
\setlength{\tabcolsep}{3pt}
\begin{tabular*}{\textwidth}{@{}l@{\extracolsep{\fill}}rrrr@{}}
\toprule
Disordered system ($K$) & CPU MC~350 + RL & 9c GPU MC~50 + RL & 9c GPU MC~350 + RL & 9c GPU MC~3k + RL \\
\midrule
$18^2$ pin. ($4$) & $-31.074$ ($3.032$) & $-31.023$ ($3.929$) & $-31.024$ ($9.770$) & $-31.129$ ($59.278$) \\
$24^2$ pin. ($4$) & $-30.733$ ($3.060$) & $-30.673$ ($3.992$) & $-30.722$ ($9.551$) & $-30.796$ ($59.860$) \\
$48^2$ pin. ($4$) & $-30.510$ ($3.517$) & $-30.475$ ($4.198$) & $-30.477$ ($9.924$) & $-30.572$ ($60.137$) \\
$96^2$ pin. ($4$) & $-30.612$ ($5.400$) & $-30.529$ ($5.268$) & $-30.592$ ($11.004$) & $-30.665$ ($61.253$) \\
$240^2$ pin. ($4$) & $-30.639$ ($18.980$) & $-30.570$ ($13.164$) & $-30.628$ ($19.058$) & $-30.695$ ($70.556$) \\
$480^2$ pin. ($1$) & $-30.605$ ($39.019$) & $-30.534$ ($6.157$) & $-30.598$ ($11.989$) & $-30.668$ ($63.760$) \\
$960^2$ pin. ($1$) & $-30.603$ ($160.724$) & $-30.538$ ($18.769$) & $-30.600$ ($30.595$) & $-30.670$ ($136.116$) \\
$1500^2$ pin. ($1$) & est. ($>407$) & $-30.538$ ($54.508$) & $-30.602$ ($84.870$) & est. ($367.6$) \\
\midrule
$48^2$ 10\% vac., Real.~1 ($8$) & --- & --- & $-25.743$ ($10.050$) & $-25.747$ ($60.436$) \\
$48^2$ 10\% vac., Real.~2 ($8$) & --- & --- & $-25.731$ ($9.902$) & $-25.740$ ($60.822$) \\
$48^2$ 10\% vac., Real.~3 ($8$) & --- & --- & $-25.758$ ($10.056$) & $-25.767$ ($60.637$) \\
fcc-$\mathrm{Pd/Fe/Ir}$ $48^2$ pin. ($8$) & $-30.583$ ($3.682$) & --- & $-30.580$ ($10.054$) & $-30.636$ ($60.462$) \\
fcc-$\mathrm{Pd/Fe/Ir}$ $72^2$ pin. ($4$) & $-30.487$ ($4.300$) & --- & $-30.494$ ($10.368$) & $-30.572$ ($60.603$) \\
\bottomrule
\end{tabular*}
\end{table}

\begin{figure}[!htb]
\centering
\includegraphics[width=0.96\textwidth]{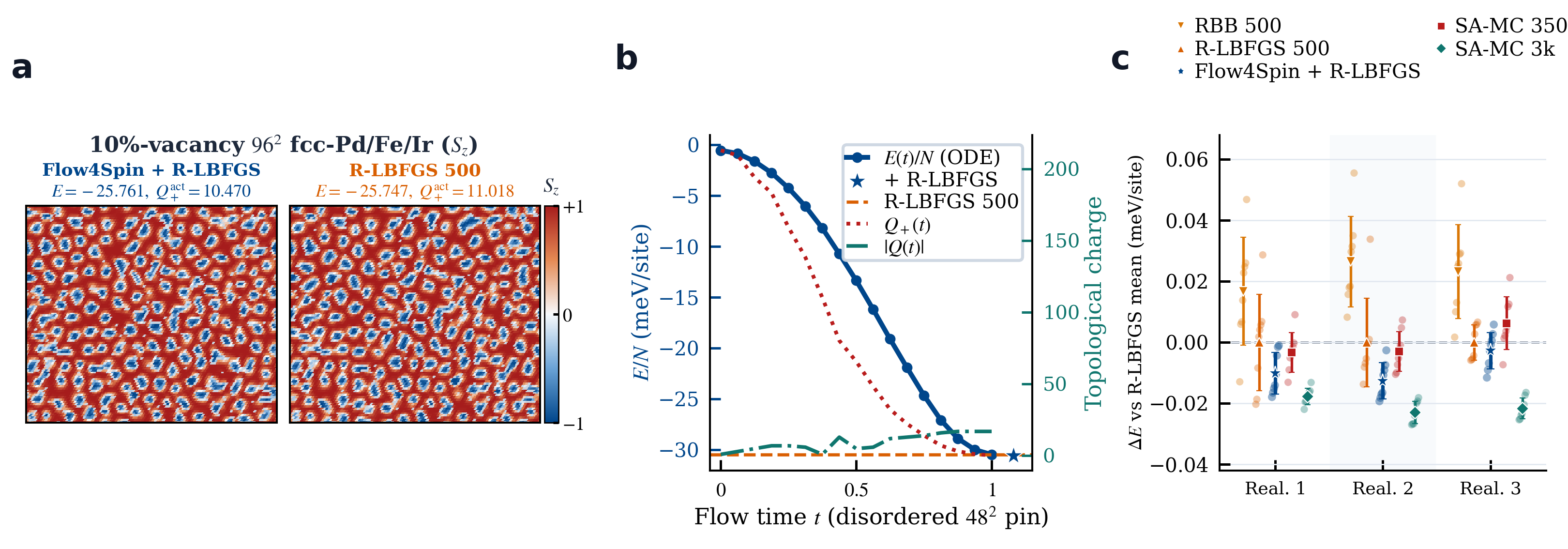}
\caption{\label{fig:s_pdfeir_ext}Extended quenched-disorder textures, geodesic flow dynamics, and vacancy-ensemble distributions on $\mathrm{Pd/Fe/Ir(111)}$. (a)~Real-space $S_z(\mathbf{r})$ maps in $60^\circ$ fcc(111) Cartesian coordinates on a 10\%-vacancy $96^2$ supercell (vacant sites shaded gray) comparing Flow4Spin (Flow4Spin + R-LBFGS) and 500-step quasi-Newton descent (R-LBFGS~500), annotated with active-plaquette positive charge $Q_+^{\mathrm{act}}$. (b)~Evolution of per-site energy $E(t)/N$, net winding $\lvert Q(t)\rvert$, and positive-vorticity charge $Q_+(t)$ across 16 geodesic steps and local refinement for a single (best-of-8) trajectory on pinning-disordered $48^2$ $\mathrm{Pd/Fe/Ir(111)}$. (c)~Trajectory energy differences $\Delta E$ relative to the 500-step quasi-Newton mean (dots) with ensemble means and $\pm 1\ \mathrm{SD}$ whiskers across three independent $48^2$ 10\%-vacancy realizations ($K=8$).}
\end{figure}

Figure~\ref{fig:s_pdfeir_ext} presents spatial and trajectory diagnostics. On 10\%-vacancy $96^2$ $\mathrm{Pd/Fe/Ir(111)}$ [Figure~\ref{fig:s_pdfeir_ext}(a)], Flow4Spin lowers energy relative to 500-step quasi-Newton descent ($-25.761$ versus $-25.747\ \mathrm{meV/site}$) while suppressing active-plaquette positive charge $Q_+^{\mathrm{act}}$. Along the 16 geodesic steps on pinning-disordered $48^2$ $\mathrm{Pd/Fe/Ir(111)}$ [Figure~\ref{fig:s_pdfeir_ext}(b), best-of-8 trajectory], per-site energy crosses below the 500-step quasi-Newton plateau during flow integration as net skyrmion winding $\lvert Q(t)\rvert$ nucleates without $Q_+(t)$ defect accumulation. Trajectory distributions across the three $48^2$ vacancy realizations are shown in Figure~\ref{fig:s_pdfeir_ext}(c).

\FloatBarrier
\section{\label{sec:s5}Periodic Frustrated, Chiral, and Kagome Benchmarks}

Table~\ref{tab:s_spirit} summarizes equal-$K$ and runtime-matched benchmarks across nine periodic frustrated, chiral, and kagome supercells, reported via $\mathbb{Z}[i]$ Bareiss lower bounds $L_{\mathrm{exact}}$ and lower-bound gaps $\Delta E = E/N - L_{\mathrm{exact}}$ (with secant-refined Flow4Spin completing in $0.264$--$0.537\ \mathrm{s}$). Clean periodic fcc-$\mathrm{Pd/Fe/Ir(111)}$ probes primal transport alongside dual certification on the held-out frustrated Hamiltonian prior to introducing quenched disorder. While Flow4Spin and matched quasi-Newton descent tie on the $16^2$ cell ($\Delta E = 0.181\ \mathrm{meV/site}$), size extrapolation opens a widening advantage for geodesic transport. On the $36^2$ supercell ($N=1\,296$, $K=4$), $\mathbb{Z}[i]$ Bareiss elimination certifies a lower bound $L_{\mathrm{exact}} = -30.748\ \mathrm{meV/site}$ (within $0.717\%$ of the primal minimum), where 16-step geodesic transport ($-30.493\ \mathrm{meV/site}$ best, $-30.463\ \mathrm{meV/site}$ median) and Flow4Spin ($-30.528\ \mathrm{meV/site}$ best, $-30.485\ \mathrm{meV/site}$ median) lower the best energy by $0.065$ and $0.100\ \mathrm{meV/site}$, respectively, relative to runtime-matched $K=8$ quasi-Newton descent ($-30.428\ \mathrm{meV/site}$ best, $-30.244\ \mathrm{meV/site}$ median). Extrapolating to $64^2$ ($N=4\,096$, $K=2$), Flow4Spin reaches $-30.470\ \mathrm{meV/site}$ best ($-30.465\ \mathrm{meV/site}$ median in $1.216\ \mathrm{s}$; 16-step geodesic transport reaches $-30.458\ \mathrm{meV/site}$ in $0.365\ \mathrm{s}$), compared with $-30.275\ \mathrm{meV/site}$ best ($-30.258\ \mathrm{meV/site}$ median in $1.696\ \mathrm{s}$) for matched $K=4$ quasi-Newton descent.

\begin{table}[!htb]
\centering
\caption{\label{tab:s_spirit}Equal-$K$ and wall-clock-matched accuracy benchmarks across nine periodic frustrated, chiral, and kagome supercells ($L_{\mathrm{exact}}$ and lower-bound gaps $\Delta E = E/N - L_{\mathrm{exact}}$ in $\mathrm{meV/site}$). Columns compare unrefined 16-step geodesic transport ($\Delta E_{\mathrm{ODE}}$), Flow4Spin with 200-step secant refinement ($\Delta E_{\mathrm{Flow+RBB}}$) or quasi-Newton refinement ($\Delta E_{\mathrm{Flow+RL}}$), wall-clock-matched extended-step secant descent ($\Delta E_{\mathrm{m\text{-}RBB}}$), and wall-clock-matched doubled-$K$ quasi-Newton descent ($\Delta E_{\mathrm{m\text{-}RL}}$).}
\vspace{4pt}
\scriptsize
\setlength{\tabcolsep}{2pt}
\begin{tabular*}{\textwidth}{@{}l@{\extracolsep{\fill}}rrrrrr@{}}
\toprule
Model system ($N, K$) & $L_{\mathrm{exact}}$ & $\Delta E_{\mathrm{ODE}}$ & $\Delta E_{\mathrm{Flow+RBB}}$ & $\Delta E_{\mathrm{Flow+RL}}$ & $\Delta E_{\mathrm{m\text{-}RBB}}$ & $\Delta E_{\mathrm{m\text{-}RL}}$ \\
\midrule
Chiral N\'eel $16^2$ ($256, 4$, train) & $-2.551$ & $0.033$ & $0.024$ & $0.020$ & $0.013$ & $0.013$ \\
Chiral Bloch $16^2$ ($256, 4$, train) & $-2.280$ & $0.016$ & $0.014$ & $0.014$ & $0.015$ & $0.014$ \\
Kagome $6^2$ ($108, 4$, train) & $-1.260$ & $7.292\times 10^{-4}$ & $4.879\times 10^{-6}$ & $4.879\times 10^{-6}$ & $4.879\times 10^{-6}$ & $4.879\times 10^{-6}$ \\
Clean $\mathrm{Pd/Fe/Ir}$ $16^2$ ($256, 4$, held-out) & $-30.746$ & $0.207$ & $0.201$ & $0.181$ & $0.435$ & $0.181$ \\
Clean $\mathrm{Pd/Fe/Ir}$ $36^2$ ($1\,296, 4$, extrap.) & $-30.748$ & $0.255$ & $0.231$ & $0.220$ & $0.419$ & $0.320$ \\
Chiral N\'eel $48^2$ ($2\,304, 4$, extrap.) & $-2.561$ & $0.043$ & $0.030$ & $0.028$ & $0.028$ & $0.023$ \\
Chiral N\'eel $64^2$ ($4\,096, 4$, extrap.) & $-2.561$ & $0.043$ & $0.029$ & $0.026$ & $0.028$ & $0.022$ \\
Chiral N\'eel $128^2$ ($16\,384, 1$, extrap.) & $-2.562$ & $0.047$ & $0.032$ & --- & $0.030$ & --- \\
Kagome $12^2$ ($432, 4$, extrap.) & $-1.260$ & $0.058$ & $0.003$ & $4.879\times 10^{-6}$ & $4.879\times 10^{-6}$ & $4.879\times 10^{-6}$ \\
\bottomrule
\end{tabular*}
\end{table}

\begin{figure}[!htb]
\centering
\includegraphics[width=0.90\textwidth]{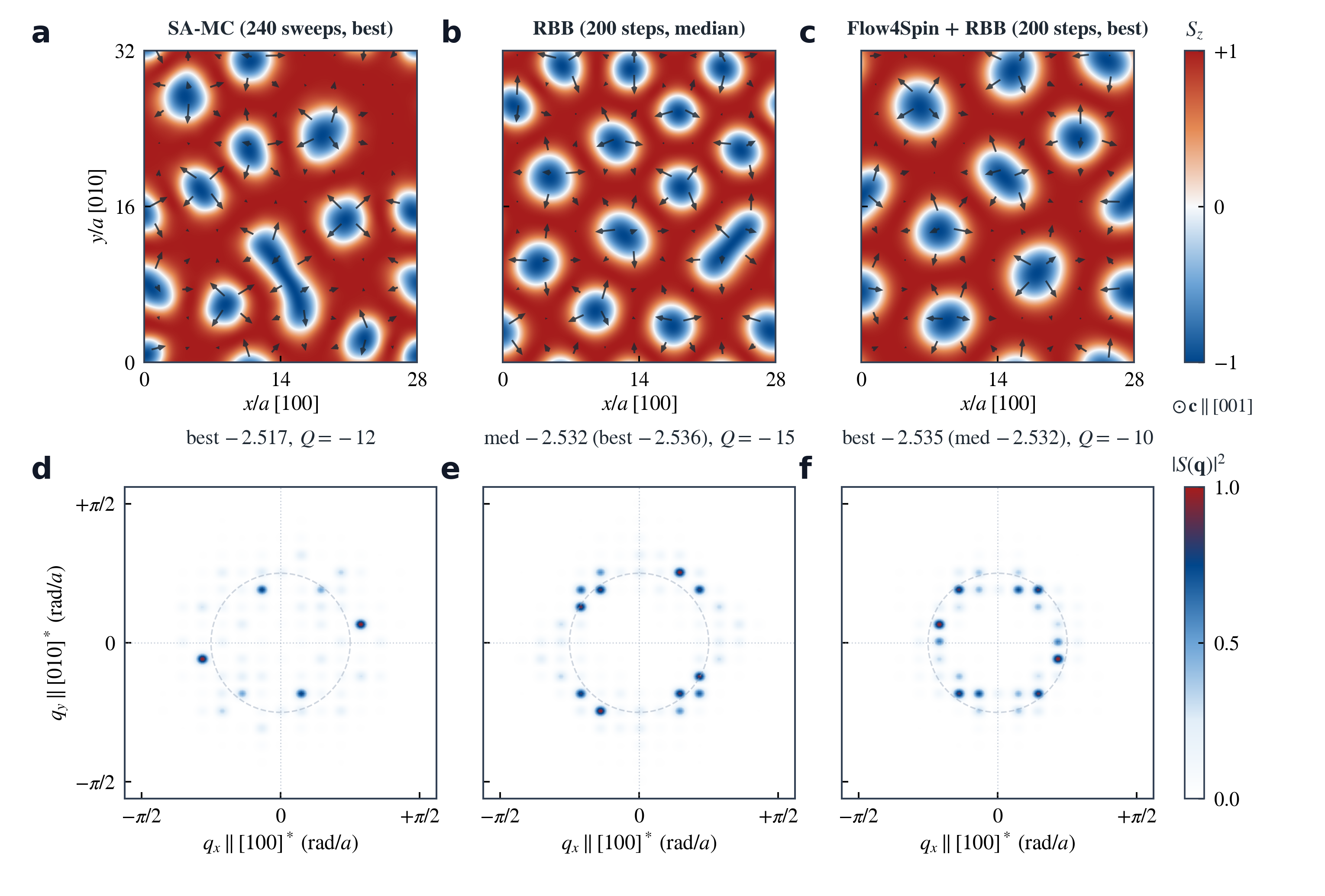}
\caption{\label{fig:s_anatomy}Real-space $S_z(\mathbf{r})$ maps (a--c) and static spin structure factors $\lvert S(\mathbf{q})\rvert^2$ (d--f) at matched trajectory count ($K=8$) on the commensurate $28\times 32$ chiral N\'eel magnet ($D=1$, $B_z=0.45\ \mathrm{meV}$) for (a,d)~best 240-sweep simulated annealing trajectory, (b,e)~median 200-iteration secant descent trajectory, and (c,f)~best secant-refined Flow4Spin trajectory.}
\end{figure}

On $16^2$ Bloch films and both $6^2$ and $12^2$ kagome antiferromagnets, Flow4Spin matches quasi-Newton descent, attaining the kagome ground state ($-1.260\ \mathrm{meV/site}$, within $4.879\times 10^{-6}\ \mathrm{meV/site}$ of $L_{\mathrm{exact}}$). On the commensurate $28\times 32$ four-neighbor N\'eel skyrmion-crystal benchmark ($N=896$, $K=8$, $L_{\mathrm{exact}}=-2.561\ \mathrm{meV/site}$; Figure~\ref{fig:s_anatomy}), Flow4Spin reaches $-2.535\ \mathrm{meV/site}$ ($Q=-10$) in $0.403\ \mathrm{s}$ with secant refinement and $-2.536\ \mathrm{meV/site}$ in $1.252\ \mathrm{s}$ with quasi-Newton refinement, improving upon parallel-tempering over-relaxation ($-2.533\ \mathrm{meV/site}$ in $25.389\ \mathrm{s}$) and 240-sweep simulated annealing ($-2.517\ \mathrm{meV/site}$).

\FloatBarrier
\section{\label{sec:s6}External-Field Benchmarks}

This section details the 16 non-oblique external-field benchmarks accompanying Figure~\ref{fig:field} and Sec.~\ref{sec:field} of the main text (excluding the seven-point polar tilt-angle scan in Figure~\ref{fig:field}(e) of the main text). Each configuration evaluates $K=8$ trajectories of Flow4Spin against equal-$K$ 200-iteration secant descent and runtime-matched quasi-Newton descent. Under a batch-doubling rule, the matched quasi-Newton baseline is granted $K=16$ trajectories (approximately $1.8\times$ the Flow4Spin runtime) whenever Flow4Spin runtime exceeds $K=8$ local descent, and $K=8$ otherwise. The 16 benchmarks comprise four groups: (i)~perpendicular and in-plane fields on $28^2$ chiral films; (ii)~five zero-field, uniform canting, and sublattice-staggered N\'eel-field configurations on first-principles antiferromagnets $\mathrm{CrSBr}$ and $\mathrm{BiFeO_3}$; (iii)~two inhomogeneous device profiles on toroidally wrapped grids ($36\times 24$ linear field gradient and $28^2$ three-tip magnetic tweezers); and (iv)~a seven-point perpendicular field sweep ($B_z = 0.00$--$1.20\ \mathrm{meV}$ on $24^2$). Table~\ref{tab:s_fields} lists energies, solver differences, $\mathbb{Z}[i]$ Bareiss lower bounds, and observables across nine configurations.

\begin{table}[!htb]
\centering
\caption{\label{tab:s_fields}Non-oblique external-field ($\mathbf{B}_i \in \mathbb{R}^3$) benchmarks and exact $\mathbb{Z}[i]$ Bareiss lower bounds under pretrained weights ($K=8$, energies in $\mathrm{meV/site}$). Listed are Flow4Spin per-site energy ($E_{\mathrm{Flow+RL}}$), signed differences relative to equal-$K$ secant descent ($\Delta E_{\mathrm{RBB}} = E_{\mathrm{Flow+RL}} - E_{\mathrm{RBB}}$) and wall-clock-matched quasi-Newton descent ($\Delta E_{\mathrm{m\text{-}RL}}$, negative favoring Flow4Spin), exact periodic lower bounds $L_{\mathrm{exact}}$, and order or topological observables (relative Bareiss gap in parentheses).}
\vspace{4pt}
\scriptsize
\setlength{\tabcolsep}{3.5pt}
\resizebox{\textwidth}{!}{%
\begin{tabular}{@{}lrrrrrl@{}}
\toprule
System and field ($\mathrm{meV}$) & $N$ & $E_{\mathrm{Flow+RL}}$ & $\Delta E_{\mathrm{RBB}}$ & $\Delta E_{\mathrm{m\text{-}RL}}$ & $L_{\mathrm{exact}}$ & Order and topology \\
\midrule
\multicolumn{7}{@{}l}{\textit{Uniform perpendicular and in-plane fields (chiral 2D $28^2$)}} \\
Perp., $\mathbf{B}=(0,0,0.48)$ & 784 & $-2.551$ & $+0.001$ & $+0.005$ & $-2.575$ & $Q=-8, \kappa=1.142$ \\
In-plane ($90^\circ$), $\mathbf{B}=(0.42,0,0)$ & 784 & $-2.518$ & $-0.008$ & $-0.004$ & $-2.544$ & $M_x=+0.463, Q=0, \kappa=1.355$ \\
\midrule
\multicolumn{7}{@{}l}{\textit{First-principles antiferromagnets (zero, uniform canting, and staggered N\'eel fields)}} \\
$\mathrm{CrSBr}$ $4\times 4\times 2$, $\mathbf{B}=\mathbf{0}$ & 128 & $-24.243$ & $-0.018$ & $0.000$ & $-24.243$ & $\lVert\mathbf{M}\rVert_2=7.10\times 10^{-7}$ ($2.06\times 10^{-5}\%$) \\
$\mathrm{CrSBr}$ $4\times 4\times 2$, $B_z=3$ & 128 & $-27.223$ & $0.000$ & $0.000$ & $-27.223$ & $1-M_z=8.05\times 10^{-5}$ ($1.97\times 10^{-5}\%$) \\
$\mathrm{CrSBr}$ $4\times 4\times 2$, $\pm B_y=1.5$ & 128 & $-25.675$ & $0.000$ & $0.000$ & $-25.675$ & $1-L_y=2.39\times 10^{-4}$ ($2.12\times 10^{-5}\%$) \\
$\mathrm{BiFeO_3}$ $4^3$, $B_x=4$ & 128 & $-156.842$ & $-0.019$ & $0.000$ & $-156.842$ & Gap $9.19\times 10^{-6}$ ($5.86\times 10^{-6}\%$) \\
$\mathrm{BiFeO_3}$ $4^3$, $\pm B_z=3$ & 128 & $-159.798$ & $-1.99\times 10^{-4}$ & $0.000$ & $-159.798$ & $1-L_z=6.97\times 10^{-5}$ ($5.03\times 10^{-6}\%$) \\
\midrule
\multicolumn{7}{@{}l}{\textit{Translation-symmetry-breaking spatially inhomogeneous fields}} \\
Chiral $36\times 24$, $B_z(x): 0.02\to 0.92$ & 864 & $-2.602$ & $-0.013$ & $-0.005$ & --- & Stripes $\to$ skyrmion $\to$ FM \\
Chiral $28^2$, 3 tweezers ($B_{\mathrm{bg}}=0.72$) & 784 & $-2.705$ & $-0.016$ & $-0.012$ & --- & 3 pinned, zero spurious ($Q=-3$) \\
\bottomrule
\end{tabular}}
\end{table}

\begin{figure}[!htb]
\centering
\includegraphics[width=0.86\textwidth]{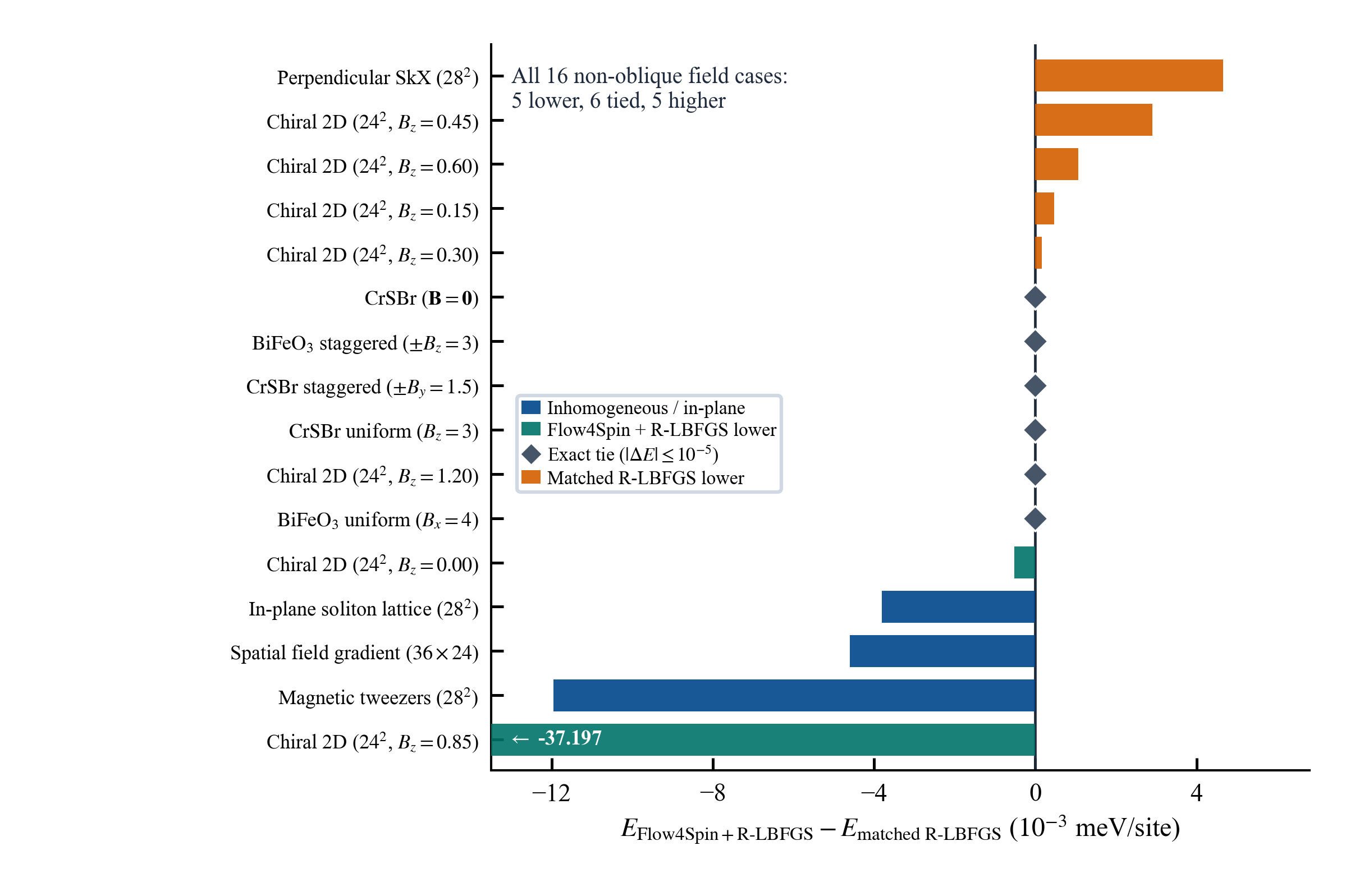}
\caption{\label{fig:s_field25}Sorted per-site energy differences between Flow4Spin (Flow4Spin + R-LBFGS) and wall-clock-matched quasi-Newton descent across all 16 non-oblique external-field benchmarks. Slate diamonds mark configurations with exact agreement ($\lvert\Delta E\rvert \le 10^{-5}\ \mathrm{meV/site}$), and the truncated left bar indicates the near-saturation transition at $B_z = 0.85\ \mathrm{meV}$.}
\end{figure}

Figure~\ref{fig:s_field25} ranks per-site energy differences relative to matched quasi-Newton descent across all 16 tests, partitioning the configurations into three outcomes.

\begin{itemize}
\item \textbf{Lower energy with Flow4Spin (5 configurations, left bars):} encompasses both inhomogeneous profiles (magnetic tweezers and linear gradient), the in-plane chiral soliton lattice, zero-field $24^2$, and the near-saturation boundary at $B_z = 0.85\ \mathrm{meV}$, where geodesic transport locates the $Q=0$ polarized ground state ($37.197\times 10^{-3}\ \mathrm{meV/site}$ below metastable local descent).
\item \textbf{Equal energy (6 configurations, central diamonds):} encompasses all five periodic first-principles antiferromagnetic tests on $\mathrm{CrSBr}$ and $\mathrm{BiFeO_3}$ (certified to $<10^{-4}\%$ optimality) together with the saturated $B_z = 1.20\ \mathrm{meV}$ ferromagnet.
\item \textbf{Slightly lower energy with doubled-start local descent (5 configurations, right bars):} restricted to uniform single-shell $24^2$ and $28^2$ chiral films inside the skyrmion-crystal phase ($\Delta E \le 4.658\times 10^{-3}\ \mathrm{meV/site}$), where doubling multi-start descent is advantageous in the absence of spatial confinement or multi-shell frustration.
\end{itemize}

\FloatBarrier
\section{\label{sec:s7}Inference Ablations, Equivariance Verification, and Scaling Diagnostics}

\subsection{\label{sec:s7_1}Inference ablations}
\begin{figure}[!htb]
\centering
\includegraphics[width=0.90\textwidth]{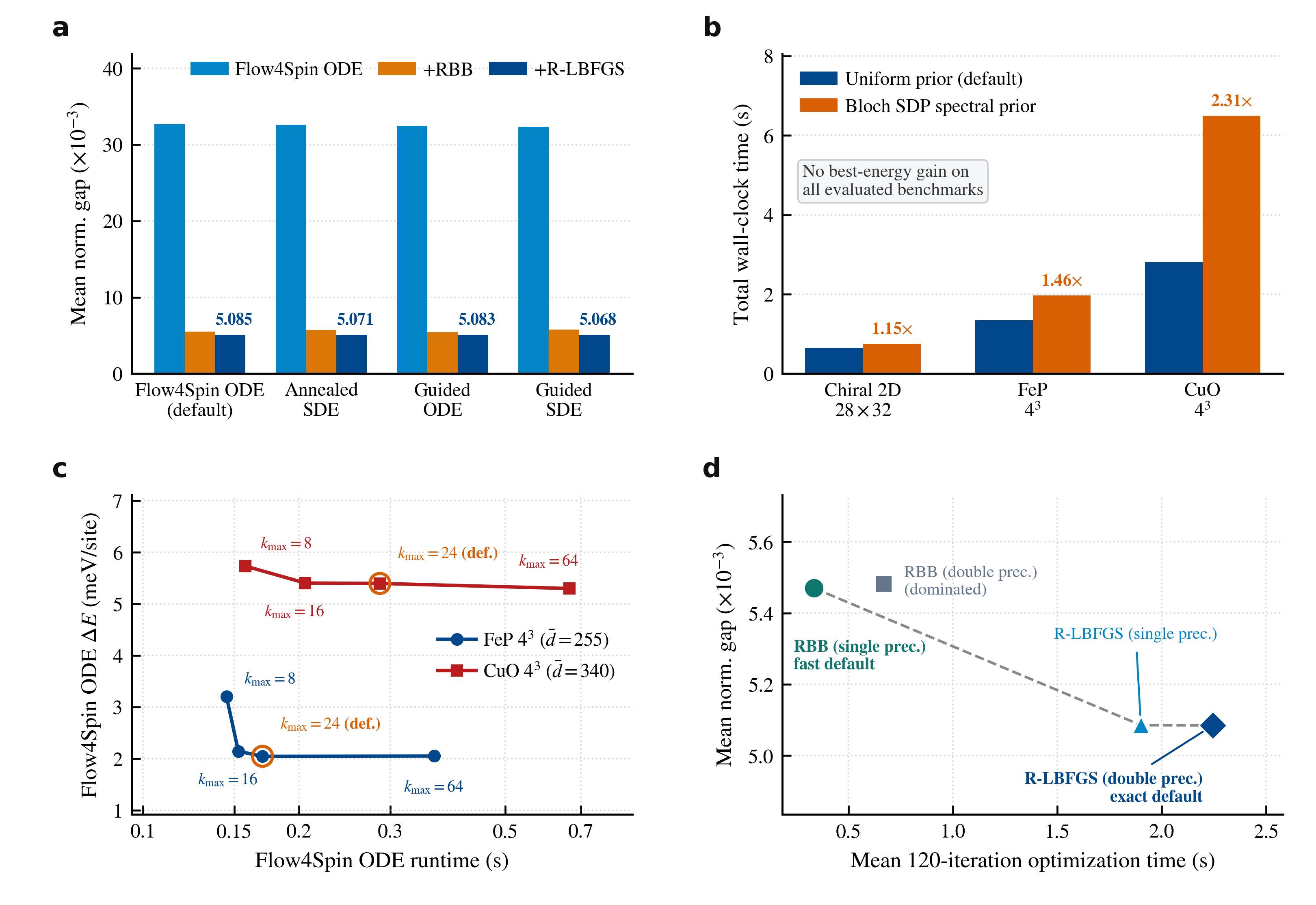}
\caption{\label{fig:s_ablations}Inference ablations from matched paramagnetic initializations ($K=8$). (a)~Mean scale-normalized optimality gap $(E/N - L_{\mathrm{exact}})/E_{\mathrm{scale}}$ (in units of $10^{-3}$) across stochastic diffusion ($\sigma_0$) and late-field guidance ($\gamma_0$) variants for geodesic transport (Flow4Spin ODE) and two-stage refinement (Flow4Spin + RBB and Flow4Spin + R-LBFGS). (b)~Runtime comparison between the uniform paramagnetic prior and Bloch soft-mode spectral-prior initialization. (c)~Trade-off between sparse cutoff $k_{\max} \in \{8, 16, 24, 64\}$ (default $k_{\max}=24$ circled), flow runtime, and unrefined excess energy on $\mathrm{FeP}$ and $\mathrm{CuO}$. (d)~Accuracy--runtime Pareto frontier across 120-iteration secant (RBB) and quasi-Newton (R-LBFGS) refinement variants.}
\end{figure}

Figure~\ref{fig:s_ablations} summarizes four inference ablations of the pretrained velocity network from shared paramagnetic initializations ($K=8$ across Chiral 2D $28\times 32$, training-scale $\mathrm{Pd/Fe/Ir(111)}$ $24^2$, $\mathrm{FeP}$ $4^3$, and $\mathrm{CuO}$ $4^3$).

\begin{enumerate}
\item \textbf{Sampler stochasticity, late-field guidance, and spectral prior [Figures~\ref{fig:s_ablations}(a) and \ref{fig:s_ablations}(b)].} Augmenting Eq.~(\ref{eq:sde}) of the main text with annealed tangent diffusion and late-stage effective-field guidance,
\begin{equation}
\begin{aligned}
\mathbf{S}_i^{(k+1)} = \exp_{\mathbf{S}_i^{(k)}}\!\Big(&\Delta t\,P_{\mathbf{S}_i^{(k)}}\!\big(\mathbf{v}_{\theta,i}(\mathbf{S}_{\mathrm{mid}}^{(k)}, t_k+\tfrac{1}{2}\Delta t)\big) \\
&+ \sigma(t_k)\sqrt{\Delta t}\,P_{\mathbf{S}_i^{(k)}}(\boldsymbol{\xi}_i^{(k)}) + \gamma(t_k)\Delta t\,\mathbf{g}_i(\mathbf{S}^{(k)})\Big),
\end{aligned}
\label{eq:s_sde_ablation}
\end{equation}
where $\boldsymbol{\xi}_i^{(k)} \sim \mathcal{N}(\mathbf{0}, \mathbf{I}_3)$, $\sigma(t) = \sigma_0 \sin(\pi t/0.7)\,\mathbb{I}[t < 0.7]$ ($\sigma_0=0.25$), and $\gamma(t) = \gamma_0 (t - 0.45)\,\mathbb{I}[t \ge 0.5]$ ($\gamma_0=0.15$), produces virtually identical post-refinement normalized gaps ($5.068\times 10^{-3}$--$5.085\times 10^{-3}$) to the default deterministic geodesic integrator ($\sigma_0=\gamma_0=0$). Initializing half of the trajectories from a $0.35$-weighted Bloch soft-mode spiral prior increases total runtime by $1.15\times$--$2.31\times$ ($0.751$--$6.493\ \mathrm{s}$ versus $0.651$--$2.811\ \mathrm{s}$) without lowering final energy.
\item \textbf{Sparse cutoff $k_{\max}$ and local-refinement arithmetic [Figures~\ref{fig:s_ablations}(c) and \ref{fig:s_ablations}(d)].} Varying the inference message-passing degree $k_{\max} \in \{8, 16, 24, 64\}$ under fixed $k_{\max}=24$ weights on dense $\mathrm{FeP}$ ($\bar{d}=255$) and $\mathrm{CuO}$ ($\bar{d}=340$) monotonically reduces unrefined geodesic transport excess energy up to the default $k_{\max}=24$ ($2.049$ and $5.396\ \mathrm{meV/site}$ under the ablation initialization seed, compared with $1.389$ and $4.696\ \mathrm{meV/site}$ under the Table~\ref{tab:dft_main} evaluation seed; both seeds converge to identical quasi-Newton minima), while running $2.15\times$--$2.33\times$ faster than $k_{\max}=64$. Across matched 120-iteration local-refinement budgets [Figure~\ref{fig:s_ablations}(d)], single-precision secant refinement ($0.334\ \mathrm{s}$, mean normalized gap $5.470\times 10^{-3}$) dominates double-precision secant refinement ($0.670\ \mathrm{s}$, $5.482\times 10^{-3}$), whereas double-precision quasi-Newton refinement ($2.244\ \mathrm{s}$, $5.085\times 10^{-3}$; used for $N \le 4\,096$ and across the quenched-disorder suite, with single precision used elsewhere) drives $\mathrm{CuO}$ down to $6.131\times 10^{-6}\ \mathrm{meV/site}$.
\end{enumerate}

\subsection{\label{sec:s7_2}Rotational equivariance, crystal timings, and mesoscopic scaling}
\begin{figure}[!htb]
\centering
\includegraphics[width=0.96\textwidth]{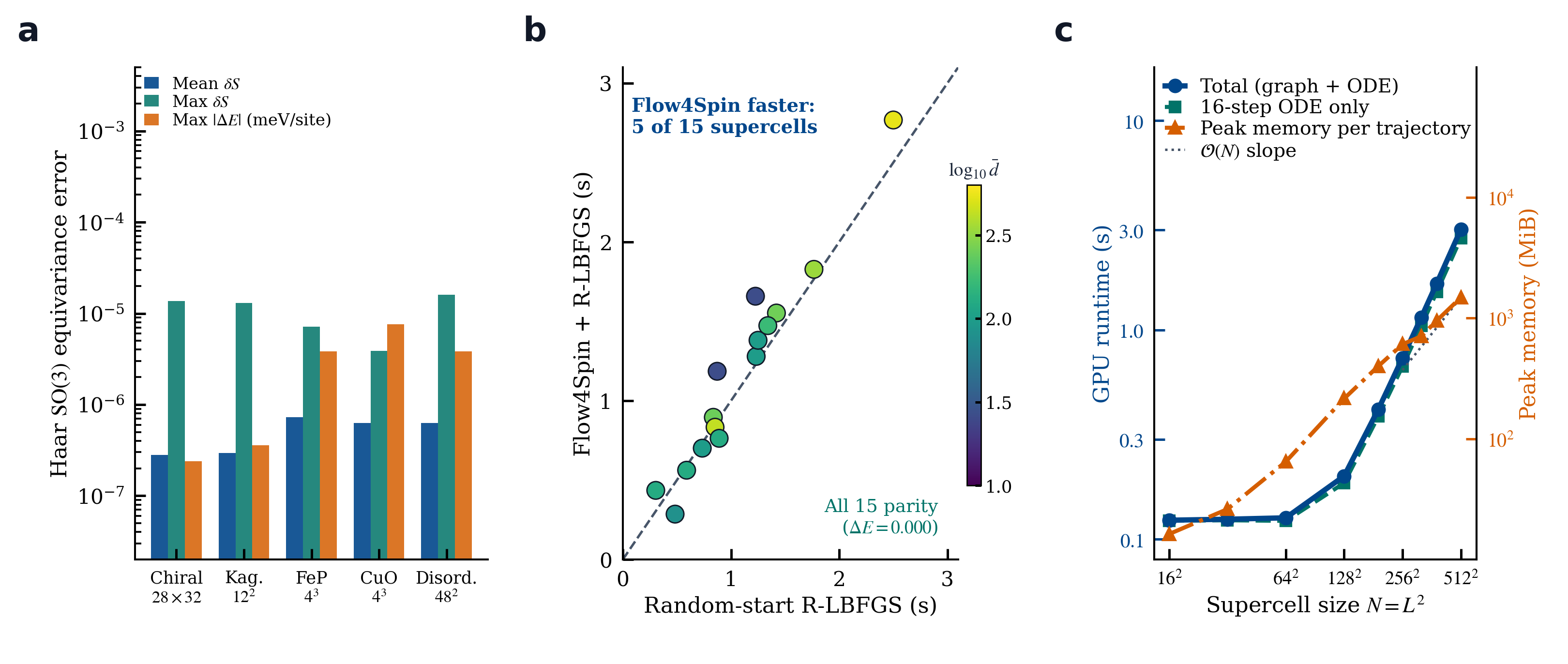}
\caption{\label{fig:s_so3_scale}Rotational equivariance, first-principles crystal timings, and mesoscopic scaling diagnostics. (a)~Haar-random global $\mathrm{SO}(3)$ equivariance errors of 16-step geodesic transport across five benchmark systems, reporting mean and maximum pointwise spin discrepancies $\delta S$ and maximum energy drift $\lvert\Delta E\rvert$. (b)~Wall-clock runtime comparison between Flow4Spin (Flow4Spin + R-LBFGS) and random-start quasi-Newton descent across all 15 periodic first-principles supercells, colored by $\log_{10}\bar{d}$. (c)~Linear scaling of GPU 16-step geodesic transport runtime (with and without graph construction) and per-trajectory peak memory from $16^2$ to $512^2$ spins.}
\end{figure}

To test rotational covariance numerically, we applied four Haar-random rotations $\mathbf{R} \in \mathrm{SO}(3)$ ($\mathbf{S}_0 \mapsto \mathbf{R}\mathbf{S}_0$, $\mathbf{J}_{ij} \mapsto \mathbf{R}\mathbf{J}_{ij}\mathbf{R}^\top$, $\mathbf{K}_i \mapsto \mathbf{R}\mathbf{K}_i\mathbf{R}^\top$, $\mathbf{B}_i \mapsto \mathbf{R}\mathbf{B}_i$) across five systems: Chiral 2D $28\times 32$, Kagome $12^2$, $\mathrm{FeP}$ $4^3$, $\mathrm{CuO}$ $4^3$, and pinning-disordered $48^2$ $\mathrm{Pd/Fe/Ir(111)}$ ($K=4$, 16 geodesic steps) [Figure~\ref{fig:s_so3_scale}(a)]. Mean pointwise spin discrepancies $\delta S$ lie within $2.812\times 10^{-7}$--$7.249\times 10^{-7}$, maximum spin errors stay $\le 1.601\times 10^{-5}$, and maximum terminal energy shifts stay $\lvert\Delta E\rvert \le 7.629\times 10^{-6}\ \mathrm{meV/site}$.

Across the first-principles crystals [Figure~\ref{fig:s_so3_scale}(b)], four smaller supercell checks ($\mathrm{BiFeO_3}$ $4^3$, $\mathrm{CrI_3}$ $8\times 8\times 1$, $\mathrm{FeO}$ $4^3$ with $\bar{d}=126$, and $\mathrm{bcc\ Fe}$ $4^3$ with $\bar{d}=127$; all $N=128$, yielding unrefined excess energies of $0.062, 0.001, 1.593,$ and $0.410\ \mathrm{meV/site}$) reproduce the per-site $L_{\mathrm{exact}}$ and $\mathrm{Gap}_{\mathrm{Flow}}$ values of the larger supercells in Table~\ref{tab:dft_main} of the main text. Across all 15 supercells, 16-step geodesic transport lands within $4.961\times 10^{-4}$--$1.593\ \mathrm{meV/site}$ of $L_{\mathrm{exact}}$ on 13 supercells ($4.696$ and $6.848\ \mathrm{meV/site}$ on $\mathrm{CuO}$ $4^3$ and $\mathrm{Mn_5Si_3}$ $3^3$). With quasi-Newton refinement, peak memory remains nearly independent of coordination at $0.509$--$0.740\ \mathrm{MiB/spin}$ ($0.567\ \mathrm{MiB/spin}$ at $\bar{d}=539$), and median energies match best energies to three decimal places on 14 of 15 supercells ($\mathrm{CrSBr}$ $6\times 6\times 2$ shows a $0.007\ \mathrm{meV/site}$ median offset). Two-stage solver runtimes span $0.286$--$2.768\ \mathrm{s}$, while host-side certification times $t_{\mathrm{cert}} = t_{\mathrm{SDP}} + t_{\mathrm{Bareiss}}$ range from $0.056\ \mathrm{s}$ ($\mathrm{SrMnO_3}$, $B=2$) to $4.176\ \mathrm{s}$ ($\mathrm{CuO}$, $B=8$) and $31.171\ \mathrm{s}$ ($\mathrm{Mn_5Si_3}$, $B=20$).

Beyond GPU parallel occupancy saturation ($N \approx 4\,096$), both 16-step geodesic transport runtime and per-trajectory peak memory scale linearly with spin count up to $512^2$ ($N = 262\,144$, $524\,288$ bonds) [Figure~\ref{fig:s_so3_scale}(c)]. At $512^2$, secant-refined Flow4Spin (80 secant steps) completes in $2.930\ \mathrm{s}$ ($3.222\ \mathrm{s}$ including graph construction; graph construction plus 16 geodesic steps takes $3.025\ \mathrm{s}$) using $1\,483.76\ \mathrm{MiB}$ ($5.796\ \mathrm{KiB/spin}$) of peak memory. Its converged energy ($-2.528\ \mathrm{meV/site}$) improves upon runtime-matched 16-restart 80-step secant descent ($-2.519\ \mathrm{meV/site}$) while trailing a single 1,320-step secant domain-wall coarsening trajectory ($-2.537\ \mathrm{meV/site}$). On additional two- and three-dimensional benchmarks accompanying Figure~\ref{fig:regime}(d) of the main text, Flow4Spin outperforms matched quasi-Newton descent on $48^2$ Bloch helices ($-2.266$ versus $-2.262\ \mathrm{meV/site}$) and $24^2$ Edwards--Anderson $\pm J$ spin glasses ($-1.558$ versus $-1.557\ \mathrm{meV/site}$), and reaches statistical parity with matched quasi-Newton descent on $16^3$ chiral helimagnets ($-3.263$ to $-3.264\ \mathrm{meV/site}$ across seeds, surpassing matched secant descent at $-3.256\ \mathrm{meV/site}$). On $24^3$ chiral helimagnets ($N=13\,824$), secant-refined Flow4Spin reaches $-3.266\ \mathrm{meV/site}$ versus $-3.261\ \mathrm{meV/site}$ for matched secant descent.

\FloatBarrier
\clearpage
\bibliographystyle{unsrtnat}
\bibliography{references}

\end{document}